\documentclass{article}
\usepackage[margin=1.25in]{geometry}
\usepackage{graphicx}
\usepackage{amssymb}
\usepackage{amsmath}
\usepackage{mathtools}
\usepackage[colorinlistoftodos]{todonotes}
\usepackage{amsthm}
\usepackage{xypic}
\usepackage{bbold}
\usepackage{dsfont}
\usepackage{hyperref}
\usepackage{comment}
\usepackage{subcaption}
\usepackage[normalem]{ulem}
\hypersetup{
  colorlinks=true,
  linkcolor=blue,
  citecolor=blue,
  urlcolor=blue
}

\usepackage{tikz}
\usepackage{authblk}
\usepackage{etoolbox}

\usetikzlibrary{arrows.meta}
 
\newcommand{\lcyan}{cyan!20}
\newcommand{\lpink}{pink!50}

\tikzset{
  num/.style={rounded corners=2pt, minimum size=1.35em, inner sep=0pt,
              font=\large},
  one/.style={num, fill=\lcyan},
  two/.style={num, fill=\lpink},
  arr/.style={-{Stealth[length=5pt]}, shorten >=2pt, shorten <=2pt},
}
 
\newcommand{\nstyle}[1]{\ifnum#1=1 one\else two\fi}

\newcommand{\nb}[1]{\tikz[baseline=(n.base)]\node[\nstyle{#1}] (n) {#1};}
 
\newcommand{\sq}[5]{%
  \begin{tikzpicture}[baseline=(c.base)]
    \node[\nstyle{#1}] (a) at (0,0)     {#1};
    \node[\nstyle{#2}] (b) at (1.6,0)   {#2};
    \node[\nstyle{#3}] (d) at (0,-1.6)  {#3};
    \node[\nstyle{#4}] (e) at (1.6,-1.6){#4};
    \draw[arr] (a) -- (b);
    \draw[arr] (d) -- (e);
    \draw[arr] (a) -- (d);
    \draw[arr] (b) -- (e);
    \node (c) at (0.8,-0.8) {$#5$};
  \end{tikzpicture}%
}

\numberwithin{equation}{section}

\newcommand{\Z}{\mathbb{Z}}
\newcommand{\C}{\mathbb{C}}

\newcommand{\fsl}{\mathfrak{sl}_2(\mathbb{C})}

\newcommand{\fg}{\mathfrak{g}}

\newcommand{\calD}{\mathcal{D}}

\newcommand{\cF}{\mathcal{F}}
\newcommand{\cG}{\mathcal{G}}
\newcommand{\id}{\mathds{1}}

\newcommand{\bD}{\overline{\Delta}}

\newcommand{\vot}{\otimes_{\cG^2,\textnormal{v}}}
\newcommand{\hot}{\otimes_{\cG^2,\textnormal{h}}}

\DeclareMathOperator{\Vect}{Vect}

\definecolor{darkgreen}{rgb}{0,0.5,0}
\definecolor{chgcolor}{rgb}{0.80,0.33,0.00}

\newcommand{\be}{\begin{equation}\begin{aligned}}
\newcommand{\ee}{\end{aligned}\end{equation}}

\newcommand{\hidefromtoc}{\addtocontents{toc}{\protect\setcounter{tocdepth}{1}}}
\newcommand{\showintoc}{\addtocontents{toc}{\protect\setcounter{tocdepth}{3}}}

\title{Arrow groupoid-graded Hopf algebras and  the \\ hidden symmetries of quiver gauge theories}
\author[1]{Raschid Abedin\thanks{\texttt{raschid.abedin@uni-hamburg.de}}}
\author[2]{Elli Pomoni\thanks{\texttt{elli.pomoni@desy.de}}}
\author[2]{Ana L. Retore\thanks{\texttt{ana.retore@desy.de}}}
\author[2]{Paul Ryan\thanks{\texttt{paul.ryan@desy.de}}}
\affil[1]{Fachbereich Mathematik, Universit\"at Hamburg, Bundesstra\ss e 55, 20146 Hamburg, Germany}
\affil[2]{Deutsches Elektronen-Synchrotron DESY, Notkestra\ss e 85, 22607 Hamburg, Germany}
\date{December 2026}
\makeatletter
\patchcmd{\@maketitle}{\newpage}{\newpage\noindent\hfill{\normalfont\texttt{DESY-26-197}}\par\vspace{-2\baselineskip}}{}{}
\makeatother
\begin{document}

\maketitle

\begin{abstract}

Motivated by the planar spectral problem of supersymmetric quiver gauge theories obtained as
abelian orbifolds of \(\mathcal{N} = 4\) super Yang-Mills theory, we study Hopf algebras graded
by the arrow groupoid \(\cG^2\) of a groupoid \(\cG\), in the sense of Ani\'c and Felder. These
are the natural symmetry algebras of the spin chains governing this spectral problem, whose
state spaces are \(\cG\)-graded vector spaces. Orbifolding breaks part of the symmetry algebra
of \(\mathcal{N} = 4\) super Yang-Mills theory, which is however recovered in the groupoid
graded setting. For an abelian group \(\Gamma\) acting on a finite set \(I\) and a
\((\Gamma \times \Gamma)\)-graded Hopf algebra \(A\), we construct a \(\cG^2\)-graded Hopf
algebra \(A_{\cG/\Gamma}\) for \(\cG = \Gamma \ltimes I\). For \(A = U(\fsl)\) and
\(\Gamma = \Z_2\) acting on \(I = \{1,2\}\), this gives a mathematical formulation of (a subalgebra of) the
symmetry algebra of the \(\Z_2\) orbifold spin chain, which was previously found on physical
grounds. We then study deformations of this Hopf algebra, aiming to describe the marginal
deformation of the gauge theory away from the orbifold point (where the two gauge couplings
coincide). The natural coassociative candidate turns out to describe a doubled XXZ spin chain
and not the gauge theory. We therefore propose a \(\cG^2\)-graded quasi-Hopf algebra, obtained
from \(U_\kappa(\fsl)_{\cG/\Gamma}\) by a twist, whose coproduct commutes with the two-site
Hamiltonian. It is the symmetry algebra of a twisted XXZ Hamiltonian which differs from the
spin chain Hamiltonian of the gauge theory by an explicit nilpotent operator. We regard this
as a first step towards the full symmetry algebra away from the orbifold point.
 
\end{abstract}

\newpage

\tableofcontents

\section{Introduction}\label{sec:introduction}

The spectral problem of a gauge theory, the determination of the scaling dimensions of its
local gauge invariant operators, is a fundamental problem in quantum field theory.
For \(\mathcal{N} = 4\) super Yang-Mills theory (SYM), the maximally supersymmetric
gauge theory in four dimensions, this problem turned out in the planar limit to be equivalent
to finding the spectrum of an integrable spin chain \cite{minahan_zarembo,beisert_review}: a
gauge invariant operator is identified with a state of the chain, and the dilatation operator,
which measures the scaling dimensions, with its Hamiltonian. In the simplest subsector, the
one-loop dilatation operator is the Hamiltonian of the Heisenberg XXX spin chain. This Hamiltonian commutes with the action of an \(SU(2)\) subgroup of the \(SU(4)\)
\(R\)-symmetry group of the theory, so that the spectrum is organized into
multiplets.\footnote{Throughout this paper we work with the complexified Lie algebra
\(\fsl = \mathfrak{su}(2) \otimes_{\mathbb{R}} \C\) of \(SU(2)\) and its universal enveloping
algebra \(U(\fsl)\), which have the same finite-dimensional representations as \(SU(2)\).}
Algebraically, the symmetry acts on the states of the chain through the coproduct of
\(U(\fsl)\).

It is a natural and long-standing question what remains of this picture in gauge theories with
less supersymmetry. The spectral problem of such a theory is still captured by a spin chain,
but it is far less clear which algebraic structures govern it. A natural class of examples are
the \(\mathcal{N} = 2\) superconformal quiver gauge theories obtained by orbifolding
\(\mathcal{N} = 4\) SYM \cite{kachru_silverstein,lawrence_nekrasov_vafa} and marginally
deforming away from the orbifold point. The simplest one is the \(\Z_2\) quiver theory with gauge group \(SU(N) \times SU(N)\), whose
gauge couplings \(g_1,g_2\) are coordinates on its conformal manifold, with the orbifold point
at \(g_1 = g_2\). Its one-loop spin chain was
derived in
\cite{gadde_pomoni_rastelli_veneziano,gadde_pomoni_rastelli_spin,liendo_pomoni_rastelli}; see
\cite{pomoni_review} for a review. 
Orbifolding reduces the symmetry of the theory: the \(SU(4)\) \(R\)-symmetry of
\(\mathcal{N} = 4\) SYM is broken to \(SU(2)_L \times SU(2)_R \times U(1)_r\), since the
broken generators would have to map bifundamental fields to adjoint ones. In particular, in a
sector built from both bifundamental and adjoint fields, the \(SU(2)\) symmetry, which would
organize the spectrum of the spin chain, is among the broken symmetries.

The spin chain of the \(\Z_2\) quiver theory has been studied extensively. At the orbifold
point \(g_1 = g_2\) the theory inherits the integrability of \(\mathcal{N} = 4\) SYM
\cite{beisert_roiban_orbifold}, while away from it the two-magnon \(S\)-matrix fails to
satisfy the Yang-Baxter equation \cite{gadde_pomoni_rastelli_spin}. Nevertheless, the spin
chain retains a considerable amount of structure. It is dynamical in the sense of Felder
\cite{felder_elliptic}, i.e.\ its parameters depend on the gauge group index, which changes
along the chain \cite{pomoni_rabe_zoubos}. Although the coordinate Bethe ansatz fails from
three magnons on, eigenstates with three and four magnons can be constructed by supplementing
it with long-range, position-dependent corrections, and the scattering coefficients together
with these corrections satisfy an infinite tower of Yang-Baxter equations, so that a
Yang-Baxter structure is restored
\cite{bozkurt_nieto_pomoni_I,bozkurt_nieto_kong_pomoni_II}. Moreover, the Hamiltonian is a sum
of generators of dynamical Temperley-Lieb algebras \cite{klabbers_pomoni_retore_ryan_zoubos}.
The corresponding spin chains for the other \(\mathcal{N} = 2\) ADE quivers have also been constructed
\cite{bath_zoubos}. Beyond \(\mathcal{N} = 2\), the planar one-loop dilatation operator has
recently been obtained for \(\mathcal{N} = 1\) quiver theories arising from abelian orbifolds
of \(\mathcal{N} = 4\) SYM, on their full conformal manifolds
\cite{mantegazza_pomoni_skrzypek}. In both cases, the resulting spin chains have not yet been
studied to the same extent as the one of the \(\Z_2\) quiver theory.

Most relevant for the present work is \cite{bertle_pomoni_zhang_zoubos_hidden}, where the fate
of the broken \(R\)-symmetry was studied. It was shown there that the broken generators can be
recovered if one allows them to change the gauge indices of the fields, that is, if one passes
from a Lie algebra to a Lie algebroid. On products of fields they act through a coproduct
which involves the \(\Z_2\)-element \(\gamma\) exchanging the two gauge groups; see
\eqref{eq:BPZZ_coproduct} below. 
Moreover, the marginal deformation away from the orbifold point was proposed
to be captured by a Drinfeld-type twist, which is not required to satisfy
the cocycle condition, so that the structure is expected to be of quasi-Hopf
type \cite{drinfeld_quasi_hopf}; compare
\cite{mansson_zoubos,dlamini_zoubos_quasi_hopf}.
This construction is explicit and
guided by physical intuition, but it is specified only through the action on the fundamental
representation and no representation-independent definition of the
symmetry algebra, of its coproduct or of the twist was given. In fact, it was stressed in \cite{bertle_pomoni_zhang_zoubos_hidden} that the twists found
there are not unique, and that different representations are expected to require different
twists.

The purpose of this paper is to provide a mathematical framework for these structures and to explore, within this framework, the possible deformations away from the orbifold point. We restrict ourselves to the simplest non-trivial case, namely the subsector built from one bifundamental and one adjoint scalar field (the XZ-sector), whose would-be symmetry algebra is \(\fsl\). The starting point is the observation that the state space of the spin chain is a groupoid-graded vector space: the letters of the chain are arrows of the quiver, a state of length \(L\) is a path of length \(L\), and the relevant tensor product is the one of vector spaces graded by a groupoid \(\cG\) \cite{brown_groupoids,weinstein_groupoids}, which only allows composable arrows. Symmetry generators which change gauge indices shift this grading in a controlled way: their degrees are commutative squares in \(\cG\), i.e.\ arrows of the arrow groupoid \(\cG^2\). The appropriate notion of symmetry algebra is therefore that of a \(\cG^2\)-graded Hopf algebra, introduced by Ani\'c and Felder \cite{Anic2026May} in order to describe the quantum groups behind restricted solid-on-solid models \cite{felder_ren}. These objects are algebras with respect to the vertical composition of squares and coalgebras with respect to the horizontal one, and they are closely related to Hopf algebroids, weak Hopf algebras, face algebras and double groupoids \cite{lu_hopf_algebroids,xu2001quantum,bohm_nill_szlachanyi,hayashi_face,andruskiewitsch_natale_double,andruskiewitsch_natale_tensor}.

Our first result is a general construction. Let \(\Gamma\) be an abelian group acting on a finite set \(I\) and let \(\cG = \Gamma \ltimes I\) be the action groupoid. To every \((\Gamma \times \Gamma)\)-graded Hopf algebra \(A\) we associate a \(\cG^2\)-graded Hopf algebra \(A_{\cG/\Gamma}\), whose coproduct is built from the coproduct of \(A\) and two coactions of \(\Gamma\); see Section \ref{sec:construction}. We also show that a universal \(R\)-matrix of \(A\) induces a universal \(R\)-matrix of \(A_{\cG/\Gamma}\) and discuss how the representation theory of \(A\) and \(A_{\cG/\Gamma}\) are related to each other.
For \(\Gamma = \Z_2 = \{e,\gamma\}\) acting on \(I = \{1,2\}\) and \(A = U(\fsl)\) with
standard generators \(E,F,H\) and the grading \(|E| = |F| = (e,\gamma)\), \(|H| = (e,e)\), we
 obtain an algebra whose coproduct reproduces the one of \cite{bertle_pomoni_zhang_zoubos_hidden} and whose fundamental representation is the space of letters of the spin chain (Section \ref{sec:R_symmetry_algebra}).

Away from the orbifold point, i.e.\ for \(\kappa = g_2/g_1 \neq 1\), the situation is more
involved. There is no flat deformation\footnote{We mean flat in the sense that the dimensions of the irreducible representations do not change in the limit \(\kappa \to 1\).} of the above-mentioned algebra under which the one-loop
Hamiltonian \(\mathcal{H}_{\kappa}\) is invariant, since \(\mathcal{H}_{\kappa}\) lifts the
degeneracies within \(\fsl\)-multiplets. In Section \ref{sec:deformations}, we investigate
which structure can take its place, in three steps. We first give a universal meaning to the
diagonal twist \(\kappa^{s/2} \otimes \kappa^{s/2}\) of
\cite{bertle_pomoni_zhang_zoubos_hidden} and compute its coassociator. As expected, it
describes the protected states only, and no twist of this diagonal type can describe all
states. Since the Hamiltonian is locally an XXZ Hamiltonian with parameter \(\kappa\) or
\(\kappa^{-1}\), depending on the gauge index, the natural next candidate is an algebra which couples \(U_\kappa(\fsl)\) and \(U_{\kappa^{-1}}(\fsl)\)
over the base \(\C(\kappa)^2\). It is coassociative and reproduces the two-site Hamiltonians,
but only with respect to a ``dynamical'' tensor product, which differs from the one of the
gauge theory. On longer chains it is essentially the symmetry of a doubled XXZ spin chain and not of
\(\mathcal{H}_\kappa\). This shows that, on the state space of the gauge theory,
coassociativity has to be given up. Our main proposal is therefore a quasi-triangular
\(\cG^2\)-graded quasi-Hopf algebra, obtained from
\(U_\kappa(\fsl)_{\cG/\Gamma}\) by a non-diagonal twist with the quasi-\(R\)-matrix on tensors
whose first index is \(2\). It acts on the states of the gauge theory, its coproduct commutes
with the two-site Hamiltonian at both gauge indices, and its universal \(R\)-matrix satisfies
the quasi-Yang-Baxter equation and has the two-site Hamiltonian as its braiding. For longer
chains we prove that
\be
    \mathcal{H}_{\kappa} = \mathcal{H}_T + D
\ee
holds, where \(\mathcal{H}_T\) is invariant under this quasi-Hopf algebra and
isospectral to the XXZ Hamiltonian, and \(D\) is nilpotent for chains of arbitrary length. The operator \(D\) is determined by a recursion in the length
and measures the failure of the Yang-Baxter equation for the twisted \(R\)-matrix. Hence
this quasi-Hopf algebra is also not yet the full symmetry of the theory away from the
orbifold point, but the nilpotent part \(D\) gives explicit control over what is missing. 

We expect the general construction to apply with minor changes to the \(\Z_K\) quiver theories, to the remaining sectors of the theory, where \(\fsl\) is replaced by \(\mathfrak{su}(4)\) and eventually by \(\mathfrak{psu}(2,2|4)\), and to closed spin chains. With further generalization we also expect the construction to apply to ADE quiver theories and theories with $\mathcal{N}=1$ supersymmetry.

The paper is organized as follows. In Section \ref{sec:physics} we review the gauge theory and its spin chain and provide a dictionary between the physical and the mathematical notation. Section \ref{sec:sl2} contains the background on \(U(\fsl)\) and \(U_\kappa(\fsl)\), and Section \ref{sec:background_groupoids} the background on groupoids and \(\cG^2\)-graded Hopf algebras. In Section \ref{ex:main_example} we present the general construction and define the symmetry algebra at the orbifold point, and Section \ref{sec:deformations} is devoted to the deformations away from the orbifold point. Throughout, vector spaces and algebras are defined over \(\C\) or over the field \(\C(\kappa)\) of rational functions in \(\kappa\), and products of algebra elements and of arrows are written in operator ordering, i.e.\ the right factor is applied first.

Some sections of this paper lean more towards physics and others more towards
mathematics. Sections \ref{sec:physics}, \ref{sec:sl2} and
\ref{sec:deformations} will be most familiar to readers with a physics
background, and Sections \ref{sec:background_groupoids} and
\ref{ex:main_example} to readers with a mathematics background. Readers
approaching from physics may find it helpful to start from the
paragraphs marked ``Example'' in Section \ref{sec:background_groupoids}
and to consult the general constructions of Section
\ref{sec:construction} as needed. Readers approaching from mathematics
may find it helpful to keep Table \ref{tab:dictionary} at hand while
reading Section \ref{sec:physics}.

\section{Physical motivation: the \(\Z_2\) quiver gauge theory and its spin chain}\label{sec:physics}
In this section we describe the physical system that motivates our constructions. We follow \cite{gadde_pomoni_rastelli_spin,pomoni_rabe_zoubos,bertle_pomoni_zhang_zoubos_hidden,klabbers_pomoni_retore_ryan_zoubos}, to which we refer for details. The reader who is only interested in the mathematical results may skip this section, take \eqref{eq:H_kappa_physics} as the definition of the Hamiltonian \(\mathcal{H}_{\kappa}\), and move directly to Section \ref{sec:sl2}.
For such a reader, the main take away of this section is a vector space \(W\)
with basis \(X_1,X_2,Z_1,Z_2\), graded by the arrows of a groupoid with
two objects \(\{1,2\}\), and a family of operators \(\mathcal{H}^{(L)}_\kappa\) on
\(W^{\otimes_\cG L}\) depending on a parameter \(\kappa\), whose spectral problem we aim to simplify using arrow groupoid-graded Hopf algebras.

\subsection{The marginally deformed \(\Z_2\) orbifold of \(\mathcal{N} = 4\) SYM}

\paragraph{$\mathcal{N}=4$ SYM and orbifolding.}
In \(\mathcal{N} = 1\) superspace, \(\mathcal{N} = 4\) SYM with gauge group \(SU(2N)\) consists of a vector multiplet \(V\) and three chiral multiplets \(X,Y,Z\), all in the adjoint representation. Its \(R\)-symmetry group is \(SU(4)\).

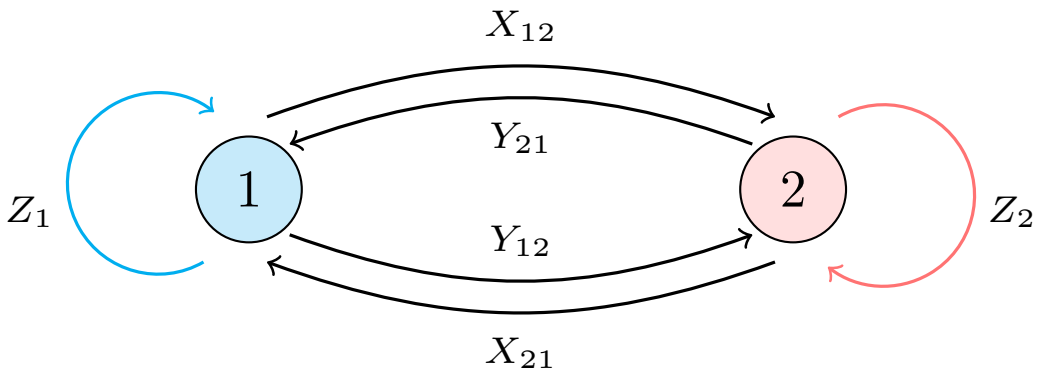
\begin{figure}
    \centering
    \begin{tikzpicture}[>=to,line width=0.6pt]
        \node[draw,circle,line width=0.4pt,fill=\lcyan,minimum size=7mm,inner sep=0pt] (a) at (0,0) {$1$};
        \node[draw,circle,line width=0.4pt,fill=\lpink,minimum size=7mm,inner sep=0pt] (b) at (3.6,0) {$2$};
        \draw[->] (0.12,0.48)  to[bend left=20]  node[above=1pt] {\scriptsize\(X_{12}\)} (3.48,0.48);
        \draw[->] (3.33,0.30)  to[bend right=20] node[below=1pt] {\scriptsize\(Y_{21}\)} (0.27,0.30);
        \draw[->] (0.27,-0.30) to[bend right=20] node[above=1pt] {\scriptsize\(Y_{12}\)} (3.33,-0.30);
        \draw[->] (3.48,-0.48) to[bend left=20]  node[below=1pt] {\scriptsize\(X_{21}\)} (0.12,-0.48);
        \draw[->,cyan]        (-0.30,-0.48) arc[start angle=-60,end angle=-308,radius=0.6];
        \draw[->,pink!60!red] (3.90,0.48)   arc[start angle=120,end angle=-128,radius=0.6];
        \node at (-1.45,-0.15) {\scriptsize\(Z_1\)};
        \node at (5.05,-0.15)  {\scriptsize\(Z_2\)};
    \end{tikzpicture}
    \caption{The quiver of the \(\Z_2\) orbifold theory. The nodes correspond to the two \(SU(N)\) gauge groups; a product of fields has a gauge invariant meaning only if it follows the arrows. Throughout the paper we use blue to graphically represent quantities associated to the gauge group \(SU(N)_1\) and pink for the gauge group \(SU(N)_2\).}
    \label{fig:quiver}
\end{figure}

Orbifolding is the simplest way to systematically reduce the amount of supersymmetry. 
The \(\Z_2\) orbifold \cite{kachru_silverstein,lawrence_nekrasov_vafa}, in particular, is obtained by keeping only the fields that satisfy
\be\label{eq:orbifold_projection}
    V=\tau^{-1}V\,\tau,\quad X=-\tau^{-1}X\,\tau,\quad Y=-\tau^{-1}Y\,\tau,\quad  Z=\tau^{-1}Z\,\tau,\quad \text{with} \quad \tau = \textnormal{diag}(\id_{N},-\id_{N}),
\ee
where \(\id_N\) is the \((N \times N)\)-identity matrix. The gauge group is broken to \(SU(N)_1 \times SU(N)_2\) and the surviving chiral fields, in terms of \((N \times N)\)-blocks, are
\be\label{eq:orbifold_fields}
    &X = \begin{pmatrix}
        0 & X_{12} \\ X_{21} & 0
    \end{pmatrix}, &&Y = \begin{pmatrix}
        0 & Y_{12} \\ Y_{21} & 0
    \end{pmatrix}, &&Z = \begin{pmatrix}
        Z_1 & 0 \\ 0 & Z_2
    \end{pmatrix}.
\ee
In other words, the orbifold keeps the \(\Z_2\)-invariant part of the
matrix-valued fields, where \(\Z_2\) acts by conjugation with \(\tau\),
combined with a sign on \(X\) and \(Y\).
Thus \(X_{12}\) and \(Y_{12}\) transform in the bifundamental representation of \(SU(N)_1 \times SU(N)_2\), while \(Z_i\) transforms in the adjoint representation of \(SU(N)_i\). The lowest components of these chiral multiplets are complex scalar fields, which we denote by the same letters. This field content is summarized by the quiver in Figure \ref{fig:quiver}: a field with indices \((ij)\) is an arrow from node \(i\) to node \(j\).
\paragraph{The marginal deformation.}
The resulting theory has \(\mathcal{N} = 2\) supersymmetry. Furthermore, it is superconformal, and it remains so if the two gauge couplings \(g_1\) and \(g_2\) are varied independently. This exactly marginal deformation is the one we are interested in. It enters the Lagrangian through the gauge couplings in the kinetic terms and through the superpotential 
\be\label{eq:superpotential}
    W = i\,g_1 \textnormal{tr}_1\left((Y_{12}X_{21} - X_{12}Y_{21})Z_1\right) + i\,g_2\textnormal{tr}_2\left((Y_{21}X_{12} - X_{21}Y_{12})Z_2\right),
\ee
where \(\textnormal{tr}_i\) denotes the trace over the indices of \(SU(N)_i\) (see \cite[Section 2]{bertle_pomoni_zhang_zoubos_hidden}). The one-loop Hamiltonian considered below depends, up to an overall normalization, on the couplings only through the ratio
\be
    \kappa \coloneqq \frac{g_2}{g_1}.
\ee
It has a \(\Z_2\)-symmetry \(\gamma\) exchanging the two nodes, which acts by swapping the indices \(1 \leftrightarrow 2\) on the fields and on the couplings by \(\kappa \leftrightarrow \kappa^{-1}\). The theory with \(\kappa = 1\), i.e.\ \(g_1=g_2\), is said to be at the
\emph{orbifold point} and inherits several properties of the mother theory, \(\mathcal{N} = 4\) SYM, including integrability. Additionally, in the limit \(\kappa \to 0\) one obtains \(\mathcal{N} = 2\) superconformal QCD \cite{gadde_pomoni_rastelli_veneziano,gadde_pomoni_rastelli_spin}.

Since \(X\) and \(Y\) now transform in a different representation of the gauge group than \(Z\), the \(R\)-symmetry is broken to \(SU(2)_L \times SU(2)_R \times U(1)_r \subset SU(4)\). In particular, the raising and lowering operators of the \(\mathfrak{su}(2) \subset \mathfrak{su}(4)\) which rotates \(X\) into \(Z\) are no longer symmetries in the usual sense.
In other words, these elements do not preserve
the \(\Z_2\)-invariant subspace, since they map a block-off-diagonal field to a
block-diagonal one.

\subsection{Spin chain states and the path groupoid}
\paragraph{Single-trace operators.}
Local gauge invariant operators are usually
linear combinations of products of traces. We work in the planar limit, i.e.\ \(N\to\infty\) with \(g_1^2N\) and
\(g_2^2N\) (and hence \(\kappa\)) fixed. In this case, the mixing
between single-trace and multi-trace operators is suppressed and it is enough to consider single-trace operators.
For our purposes, a single-trace operator is a cyclic word in the letters
\eqref{eq:orbifold_fields}, and the planar limit guarantees that the
dilatation operator maps words to words of the same length and acts only
on neighboring letters. In the scalar sector these are traces of products of the fields in \eqref{eq:orbifold_fields} and their conjugates. Following \cite{minahan_zarembo}, such an operator is interpreted as a state of a spin chain whose sites are the positions in the trace. The difference from \(\mathcal{N} = 4\) SYM is that not all sequences of fields are allowed: the gauge indices of neighboring fields have to be contracted, so that, for example,
\be
    \textnormal{tr}_1(X_{12}Z_2X_{21}X_{12}Z_2X_{21})
\ee
is a valid operator, while there is no gauge invariant operator containing the sequence \(X_{12}Z_2X_{12}\) or \(Z_1Z_2X_{21}\). In other words, the single-trace operators built from the fields in \eqref{eq:orbifold_fields} are in bijection with the closed paths in the quiver of Figure \ref{fig:quiver}, up to cyclic permutations. Therefore, the state space is not a tensor product of a single-site space, which is the origin of the algebraic subtleties discussed in this paper \cite{gadde_pomoni_rastelli_spin,pomoni_rabe_zoubos,bertle_pomoni_zhang_zoubos_hidden}.

\paragraph{Open chains and the XZ-sector.}
As in \cite{bertle_pomoni_zhang_zoubos_hidden,klabbers_pomoni_retore_ryan_zoubos}, we cut the traces open and consider \emph{open} chains.  Moreover, we restrict to the \emph{XZ-sector}, which consists of the words in the four letters \(X_{12},Z_1,X_{21},Z_2\) and which is closed under the action of the one-loop dilatation operator. This is the simplest sector in which the two letters transform differently under the gauge group. For instance, the admissible words of length two with first index \(1\) are
\be
    X_{12}X_{21},\quad X_{12}Z_2,\quad Z_1X_{12},\quad Z_1Z_1.
\ee

\paragraph{Groupoid description.}
The translation of the two preceding paragraphs into the mathematical language we use later in this paper is already easy to state. The nodes \(\{1,2\}\) of the quiver are the objects of the action groupoid \(\cG = \Z_2 \ltimes \{1,2\}\) of Section \ref{sec:R_symmetry_algebra}, which has exactly one arrow \((ij)\) from object $i$ to object $j$. The four letters \(X_{12},Z_1,X_{21},Z_2\) we use to build states in the open chain form a basis of a \(\cG\)-graded vector space \(W\). They have the degrees \((12),(11),(21),(22)\) respectively. Since the second index of a letter is determined by its first index and its type, we abbreviate
\be\label{eq:notation_dictionary_fields}
    &X_1 \coloneqq X_{12}, &&X_2 \coloneqq X_{21},
\ee
so that now the index of a letter is its \emph{source}. The admissible words of length \(L\) then form a basis of the \(L\)-fold \(\cG\)-graded tensor product \(W^{\otimes_{\cG} L}\). For example
\be
    X_{12}Z_2X_{21}Z_1 = X_1 \otimes_\cG Z_2 \otimes_\cG X_2 \otimes_\cG Z_1 \in \left(W^{\otimes_{\cG} 4}\right)_{(11)},
\ee
where $\left(W^{\otimes_{\cG} 4}\right)_{(st)}$ refers to the four-letter words with first index $s$ and final index $t$. In addition to the first index of a letter, we also refer to the first gauge index $s$ of a word as the source, and the final index $t$ as its target. Open chains with different sources do not mix under the Hamiltonian; they are exchanged by \(\gamma\) and $\kappa\rightarrow \kappa^{-1}$. 

\subsection{The one-loop Hamiltonian}
The scaling dimensions of the operators described above are the eigenvalues of the dilatation operator. At one loop and in the planar limit the latter acts on neighboring sites only, and its non-trivial part defines the Hamiltonian of the spin chain. In the XZ-sector, and after dividing by \(g_1g_2\) and by a numerical factor which is irrelevant for our purposes, the Hamiltonian acts on two neighboring sites as \cite{gadde_pomoni_rastelli_spin,pomoni_rabe_zoubos,bertle_pomoni_zhang_zoubos_hidden}
\be\label{eq:two_site_hamiltonians}
    &H_1 = \begin{pmatrix}
        0 & 0 & 0 & 0\\ 0 & \kappa & -1 & 0
        \\0 & -1 & \kappa^{-1} & 0
        \\0 & 0 & 0 & 0
    \end{pmatrix}, &&H_2 = \begin{pmatrix}
        0 & 0 & 0 & 0\\ 0 & \kappa^{-1} & -1 & 0
        \\0 & -1 & \kappa & 0
        \\0 & 0 & 0 & 0
    \end{pmatrix},
\ee
where \(H_1\) is written in the basis \((X_{1}X_{2},X_{1}Z_2,Z_1X_{1},Z_1Z_1)\) of words with source \(1\) and \(H_2\) in the basis \((X_{2}X_{1},X_{2}Z_1,Z_2X_{2},Z_2Z_2)\) of words with source \(2\). In the notation of Section \ref{sec:sl2} we have \(H_1 = -e_\kappa\) and \(H_2 = -e_{\kappa^{-1}}\). The Hamiltonian of the open chain of length \(L\) at coupling ratio \(\kappa\) is
\be\label{eq:H_kappa_physics}
    \mathcal{H}_{\kappa}^{(L)} = \sum_{j = 1}^{L-1} H_{a_j}^{(j,j+1)},
\ee
where \(a_j \in \{1,2\}\) is the first gauge index of the \(j\)-th site, i.e.\ the gauge index to the left of site \(j\). For \(\kappa = 1\), i.e. at the orbifold point, the Hamiltonian becomes two copies of the ferromagnetic XXX spin chain. This reflects the integrability of the orbifold theory \cite{beisert_roiban_orbifold}. In Section \ref{ex:main_example} we give a rigorous construction of the $R$-symmetry algebra $R_{\kappa=1}$ at the orbifold point.

\paragraph{Two-site spectrum and protected states.} We now examine the structure of the eigenstates of the Hamiltonian for two sites. The matrix $H_1$ has rank
one and it has a triplet and a singlet eigenspace. The triplet is made of the $\kappa$-symmetrized states 
\begin{equation}\label{eq:twositetriplet}
  \{X_1X_2,\kappa^{-1}X_1Z_2+Z_1X_1,Z_1Z_1\},
\end{equation}
which are annihilated by $H_1$. On the singlet state, given by
\begin{equation}\label{eq:twositesinglet}
  \kappa X_1Z_2-Z_1X_1,
\end{equation}
$H_1$ acts by multiplication with $\kappa+\kappa^{-1}$. 

For general $L$, the $\kappa$-symmetrized eigenstates of $\mathcal H_\kappa^{(L)}$ are \emph{protected} (or \emph{BPS}) \emph{states}, i.e. they have vanishing one-loop anomalous dimensions.
Mathematically, the protected states span the kernel of
\(\mathcal{H}^{(L)}_\kappa\). They are obtained from the symmetric tensors at the orbifold point by inserting suitable powers of $\kappa$ (see the procedure in \mbox{\cite{gadde_pomoni_rastelli_spin}}, \mbox{\cite[Section 8.1]{bertle_pomoni_zhang_zoubos_hidden}} and the first lines of Table \mbox{\ref{tab:short_multipletts}}).

\paragraph{Local XXZ structure.} The matrix \(-e_\kappa\) is the two-site Hamiltonian of the XXZ spin chain with the boundary terms that make it invariant under \(U_\kappa(\fsl)\) \cite{pasquier_saleur}, and \(e_\kappa\) is a generator of the Temperley-Lieb algebra \cite{temperley_lieb} with loop parameter \(-(\kappa + \kappa^{-1})\); we recall this in Section \ref{sec:sl2}. Hence \(\mathcal{H}_{\kappa}^{(L)}\) is locally an XXZ Hamiltonian. However, its deformation parameter is \(\kappa\) at sites with first index \(1\) and \(\kappa^{-1}\) at sites with first index \(2\), and the index changes whenever one passes a bifundamental field \(X\). The parameter thus depends on the state on which the Hamiltonian acts. This is the dynamical nature of the spin chain \cite{pomoni_rabe_zoubos}, and it has drastic consequences: the two-magnon \(S\)-matrix does not satisfy the standard Yang-Baxter equation \cite{gadde_pomoni_rastelli_spin}, the dispersion relation of \(Z\)-excitations in a background of \(X\)'s is naturally parametrized by elliptic functions \cite{pomoni_rabe_zoubos}, and the Temperley-Lieb relations satisfied by the summands of \eqref{eq:H_kappa_physics} become dynamical \cite{klabbers_pomoni_retore_ryan_zoubos}.

\paragraph{Splitting of multiplets.} At \(\kappa = 1\) the eigenspaces of the Hamiltonian are representations of \(\fsl\), up to the subtlety with the gauge indices discussed below. For \(\kappa \neq 1\) nearly all degeneracies within these multiplets are lifted. The simplest example occurs for \(L = 3\): the two states
\be\label{eq:splitting_example}
    &X_{1}X_{2}Z_1 - Z_1X_{1}X_{2}, && \kappa X_{1}Z_2Z_2 - (1-\kappa)Z_1X_{1}Z_2 - Z_1Z_1X_{1},
\ee
which form a doublet at the orbifold point, have different eigenvalues \(\kappa^{-1}\) and \(\kappa + \kappa^{-1} - 1\); see \cite[Eq.\ (4.10)]{klabbers_pomoni_retore_ryan_zoubos} and Table \ref{tab:short_multipletts}. This is in contrast to the XXZ spin chain, where the quantum group symmetry forces all members of a multiplet to have the same energy, and it shows that a symmetry algebra of \(\mathcal{H}_{\kappa}\), if it exists, cannot be a deformation of \(U(\fsl)\) in the naive sense. This is the reason why structures such as quasi-Hopf algebras enter in Section \ref{sec:deformations}.

\subsection{The hidden symmetry of the orbifold point and its twist}\label{sec:physics_hidden_symmetry}
\paragraph{Broken generators.}
At the orbifold point the Hamiltonian looks like the XXX Hamiltonian, but the would-be symmetry generators \(\sigma^\pm\) of \(\fsl\), which exchange \(X\) and \(Z\), do not act on the space of admissible words: replacing a single \(X_{1}\) by \(Z_1\) in a word changes the second index of this letter from \(2\) to \(1\), so that it no longer matches the first index of the following letter. The proposal of \cite[Section 3]{bertle_pomoni_zhang_zoubos_hidden} resolves this in two steps. Firstly, the broken generators act on a single letter by
\be
    &\sigma^-(X_{1}) = Z_1, &&\sigma^+(Z_1) = X_{1},
\ee
and similarly with the indices exchanged, i.e.\ they preserve the first index of a letter and flip the second. Secondly, in order to restore the matching of the indices, they also flip all gauge indices to the right of the letter on which they act, e.g.\
\be
    \cdots X_{1}X_{2}X_{1} \cdots \longmapsto \cdots Z_1X_{1}X_{2} \cdots.
\ee
Hence, the resulting word is again admissible.

\paragraph{The coproduct at the orbifold point.}
Algebraically, this is encoded in the coproduct \cite[Eqs.\ (3.9)--(3.13) and (3.18)]{bertle_pomoni_zhang_zoubos_hidden}
\be\label{eq:BPZZ_coproduct}
    &\Delta_\circ(\sigma^\pm) = 1 \otimes \sigma^\pm + \sigma^\pm \otimes \gamma, &&\Delta_\circ(\sigma^3) = 1 \otimes \sigma^3 + \sigma^3 \otimes 1, &&\Delta_\circ(\gamma) = \gamma \otimes \gamma,
\ee
where \(\gamma\) exchanges the gauge indices \(1 \leftrightarrow 2\). With this coproduct the generators satisfy the relations of \(\fsl\) on chains of arbitrary length, and the analogous construction for all generators of \(\mathfrak{su}(4)\) leaves the Lagrangian of the theory at the orbifold point invariant \cite{bertle_pomoni_zhang_zoubos_hidden}. In the language of the present paper, \eqref{eq:BPZZ_coproduct} is the coproduct \eqref{eq:coproduct_bpzz} of the \(\cG^2\)-graded Hopf algebra \(R_{\kappa = 1} = U(\fsl)_{\cG/\Gamma}\), under the identification \(E = \sigma^+\), \(F = \sigma^-\), \(H = \sigma^3\). The fact that the broken generators preserve the first index and flip the second is expressed by the grading \(|E| = |F| = (e,\gamma)\).

\paragraph{Twists away from the orbifold point.}
Away from the orbifold point, \cite{bertle_pomoni_zhang_zoubos_hidden} proposes to deform \eqref{eq:BPZZ_coproduct} by twists defined on tensor products of the fundamental representation. Let \(s\) be the operator which takes the value \(+1\) on letters with first index \(1\) and \(-1\) on letters with first index \(2\), so that \(s\gamma = -\gamma s\), and write \(\kappa^{s}\) for the corresponding multiplication by \(\kappa^{\pm 1}\). For protected states the appropriate twist and twisted coproduct are \cite[Eqs.\ (8.5)--(8.8)]{bertle_pomoni_zhang_zoubos_hidden}
\be\label{eq:BPZZ_BPS_coproduct}
    &\mathcal{F}_{\textnormal{BPS}} = \kappa^{s/2} \otimes \kappa^{s/2}, &&\Delta_{\textnormal{BPS},\kappa}(\sigma^\pm) = 1 \otimes \sigma^\pm + \sigma^\pm \otimes \gamma\kappa^{-s},
\ee
while the twist with \(\kappa\) replaced by \(\kappa^{-1}\) instead produces the two-site eigenvector \eqref{eq:twositesinglet} \cite[Eq.\ (5.1)]{bertle_pomoni_zhang_zoubos_hidden}. As emphasized in \cite{bertle_pomoni_zhang_zoubos_hidden}, these twists are defined on the fundamental representation only, they do not satisfy the cocycle condition, and they depend on the representation, so that neither of them is a symmetry of the full Hamiltonian \eqref{eq:H_kappa_physics}. We give them a universal meaning in Section \ref{sec:triv}, 
and use them as the starting point of Section \ref{sec:deformations}.

\subsection{Dictionary and summary}
The correspondence between the physical notions of this section and the mathematical objects of the following sections is summarized in Table \ref{tab:dictionary}.
\begin{table}
    \centering
    \renewcommand{\arraystretch}{1.25}
    \newlength{\firstcol}
    \settowidth{\firstcol}{gauge groups \(SU(N)_1\), \(SU(N)_2\) (nodes of the quiver)}
    \begin{tabular}{|p{\firstcol}|p{\dimexpr0.92\textwidth-\firstcol\relax}|}
        \hline
        Gauge theory / spin chain & This paper \\\hline
        gauge groups \(SU(N)_1\), \(SU(N)_2\) (nodes of the quiver) & objects \(I = \{1,2\}\) of \(\cG = \Gamma \ltimes I\)\\
        \(\Z_2\)-symmetry of the quiver & \(\Gamma = \Z_2 = \{e,\gamma\}\)\\
        letters \(X_{12},X_{21},Z_1,Z_2\) & basis \(X_1,X_2,Z_1,Z_2\) of \(W = (V_1)_I\)\\
        open spin chain states of length \(L\) & \(W^{\otimes_{\cG}L}\)\\
        first gauge index of a state & source\\
        broken generators \(\sigma^\pm_{XZ}\) of \cite{bertle_pomoni_zhang_zoubos_hidden} & \(E,F \in R_{\kappa = 1}\), of degree \((e,\gamma)\)\\
        coproduct \eqref{eq:BPZZ_coproduct} & \(\Delta_{\cG/\Gamma}\), Eq.\ \eqref{eq:coproduct_bpzz}\\
        the operator \(\kappa^{s}\) & Eq.\ \eqref{eq:kappas}\\
        the twist \(\mathcal{F}_{\textnormal{BPS}}\) and the coproduct \eqref{eq:BPZZ_BPS_coproduct} & \(\mathcal{F}\) and \(\Delta_{\mathcal{F}}\), Section \ref{sec:triv}\\
        protected (BPS) states (\(L = 2,3\)) & symmetric tensors in \(W^{\kappa,\otimes_{\cG}L}\), Table \ref{tab:short_multipletts_rep_deformed}\\
        one-loop Hamiltonian \eqref{eq:H_kappa_physics} & \(\mathcal{H}_{\kappa}^{(L)}\), Eq.\ \eqref{eq:H_kappa}\\\hline
    \end{tabular}
    \caption{Dictionary between the gauge theory of Section \ref{sec:physics} and the algebraic structures of Sections \ref{sec:sl2}--\ref{sec:deformations}.}
    \label{tab:dictionary}
\end{table}
From the physical point of view, the results of this paper can be summarized as follows. The algebra \(R_{\kappa = 1}\) of Section \ref{sec:R_symmetry_algebra} is a representation independent definition of the symmetry algebra found in \cite{bertle_pomoni_zhang_zoubos_hidden} at the orbifold point, including its coproduct, counit and antipode. 
Away from the orbifold point, the deformed representation \(W^\kappa\) and the source twist of Section \ref{sec:triv} reproduce the coproduct \eqref{eq:BPZZ_BPS_coproduct}, give a universal meaning to the twist \(\mathcal{F}_{\textnormal{BPS}}\), and account, as intended in \cite{bertle_pomoni_zhang_zoubos_hidden}, precisely for the protected states. The algebra \(R_\kappa^{\textnormal{dyn}}\) of Section \ref{sec:dyn} goes beyond diagonal twists and makes precise in which sense the spin chain is a ``dynamical'' combination of the XXZ spin chains with parameters \(\kappa\) and \(\kappa^{-1}\), but with a tensor product which is not the one of the gauge theory. Finally, the quasi-Hopf algebra \(R_\kappa^{\textnormal{quasi}}\) of Section \ref{sec:quasi} is, by construction, a symmetry of the two-site Hamiltonians \(H_1\) and \(H_2\) simultaneously, and its coassociator measures the failure of \(\mathcal{H}_{\kappa}^{(L)}\) to be an XXZ Hamiltonian for \(L \geq 3\). This failure is a nilpotent operator for all \(L\), which for \(L = 3\) is responsible for the splitting of the doublet \eqref{eq:splitting_example}. This operator is the part of the gauge theory away from the orbifold point which is not yet accounted for by the symmetry.

\section{Background 1: \(U(\fsl)\) and \(U_\kappa(\fsl)\)}\label{sec:sl2}
In this and the next section, we collect the mathematical background needed to give a rigorous description of the physics outlined in the last section. We start with the quantum group theoretic ingredients. As explained in Section \ref{sec:physics}, the Hamiltonian of the quiver spin chain is the one of the XXX spin chain at the orbifold point and is locally the one of an XXZ spin chain away from it, and the symmetry algebras of these two spin chains are the universal enveloping algebra \(U(\fsl)\) of the Lie algebra \(\fsl\) of traceless \((2\times 2)\)-matrices and its quantum deformation \(U_\kappa(\fsl)\).

We now state the basic facts about \(\fsl\) and \(U_\kappa(\fsl)\) which we will use in the rest of this work. In the process, we will fix the notations and conventions that will apply hereafter in the context of these algebras.

\subsection{The Lie algebra \(\fsl\) and the XXX spin chain}
\paragraph{The Lie algebra \(\fsl\) and its representations.}
Abstractly, we can think of \(\fsl\) as the Lie algebra with generators \(\{E,F,H\} \subset \fsl\) and relations 
    \be\label{eq:sl2_relations}
        &[H,E] = 2E, && [H,F] = -2F, && [E,F] = H. 
    \ee
    More concretely, \(\fsl\) acts faithfully on \(V_1 \coloneqq \C^2\) by matrix multiplication via \(\rho_1 \colon \fsl \to \textnormal{End}(V_1)\). Then, if we fix the standard basis
    \be
        X = \begin{pmatrix}
            1 \\ 0
        \end{pmatrix},&& Z = \begin{pmatrix}
            0 \\ 1
        \end{pmatrix},
    \ee
    we have 
    \be
    \rho_1(E) = \sigma^+ = \begin{pmatrix} 0 & 1 \\ 0 & 0 \end{pmatrix}, \qquad
    \rho_1(F) = \sigma^- = \begin{pmatrix} 0 & 0 \\ 1 & 0 \end{pmatrix}, \qquad
    \rho_1(H) = \sigma^3 = \begin{pmatrix} 1 & 0 \\ 0 & -1 \end{pmatrix}.
    \ee
    In the following, we write \(\rho_n \colon \fsl \to \textnormal{End}(V_n)\), \(n \in \mathbb{N}_0\), for the \((n+1)\)-dimensional irreducible representation of \(\fsl\) and recall that \(V_n = S^n V_1\) is the \(n\)-th symmetric power of \(V_1\). 
    If it is clear from the context on which space we are acting, we will drop \(\rho_n\) and e.g.\ identify \(\{E,F,H\}\) with \(\{\sigma^+,\sigma^-,\sigma^3\}\) when acting on \(V_1\).

    \paragraph{The universal enveloping algebra.}
    Recall that the representation theory of \(\fsl\) is, by construction, equivalent to the representation theory of its universal enveloping algebra \(U(\fsl)\). The latter is the unital associative algebra generated by \(\{E,F,H\}\) with relations \eqref{eq:sl2_relations}. It is a Hopf algebra with coproduct given by multiplicatively extending
    \be
        \Delta(x) = x \otimes 1 + 1\otimes x
    \ee
    for \(x \in \fsl\).
 
    \paragraph{The XXX spin chain.}
   The XXX spin chain is built on the fundamental representation $V_1$. To write down the Hamiltonian, consider the operator
    \be
        e = -\frac{1\otimes 1 - \sigma^3\otimes \sigma^3}{2} + \sigma^+ \otimes \sigma^- + \sigma^- \otimes \sigma^+ = -\begin{pmatrix}
            0 & 0 & 0 & 0\\ 0 & 1 & -1 & 0
            \\0 & -1 & 1 & 0
            \\0 & 0 & 0 & 0
        \end{pmatrix}
    \ee
    on \(V_1 \otimes V_1\). Here, the matrix is given with respect to the basis \((XX,XZ,ZX,ZZ)\), where here and in the following we use the notation \( vw\cdots\coloneqq v \otimes w \otimes \dots\) for \(v,w,\dots \in \{X,Z\}\). The Hamiltonian of the XXX spin chain is then given by
    \be
        \mathcal{H}_{\textnormal{XXX}}^{(L)} = -\sum_{j = 1}^{L-1} e^{(j,j+1)} \colon V_1^{\otimes L} \longrightarrow V_1^{\otimes L},
    \ee
    where for any operator $f$ acting on $V_1\otimes V_1$ we denote its embeddings into $V_1^{\otimes L}$ by $f^{(j,j+1)}$, with 
    \begin{equation}
f^{(j,j+1)} = \id^{\otimes (j-1)} \otimes f \otimes \id^{\otimes (L-j-1)}
    \end{equation}
for \(j = 1,\dots,L-1\).

    \paragraph{Symmetry and multiplets.}
    A consequence of the above construction is that \(\mathcal{H}_{\textnormal{XXX}}^{(L)}\) is symmetric under \(\fsl\). More precisely, it is easy to see that 
    \be
        \relax [\Delta(x),e] = 0
    \ee
    for all \(x \in \fsl\) and this implies 
    \be\label{eq:H_XXX_invariance}
        \relax [\Delta^{(L)}(x),\mathcal{H}_{\textnormal{XXX}}^{(L)}] = 0
    \ee
    for all \(x \in \fsl\) and \(L = 2,3,\dots\) by coassociativity of \(\Delta\). Here, 
    \be
        \Delta^{(L)}(x) = (\Delta \otimes \id^{\otimes (L-2)})(\Delta \otimes \id^{\otimes (L-3)}) \dots \Delta(x).
    \ee
    
    A consequence of \eqref{eq:H_XXX_invariance} is that eigenspaces of \(\mathcal{H}_{\textnormal{XXX}}^{(L)}\) are subrepresentations of \(\fsl\), so studying the decomposition of \(V_1^{\otimes L}\) into irreducible subrepresentations becomes relevant to solving the spectral problem of \(\mathcal{H}^{(L)}_{\textnormal{XXX}}\). This decomposition can be done in a closed fashion using Schur-Weyl duality. For our purposes, it will be convenient to keep the decomposition for \(L = 2,3\) in mind, which is given in Table \ref{tab:short_multipletts_sl2}.
    \begin{table}
    \centering
    \begin{tabular}{|c|c|c|}
        \hline
         \(L\) & \(d\) & Basis \\\hline 
         2 & 3 & \(\begin{array}{c}XX\\XZ+ZX\\ZZ
         \end{array}\) \\ \hline 
         2 & 1 & \(XZ- ZX\) \\
         \hline
         3 & 4 & \(\begin{array}{c} 
         XXX
         \\ XXZ + XZX + ZXX
         \\ XZZ + ZXZ + ZZX
         \\ ZZZ
         \end{array}\)
         \\ \hline 3 & 2 & \(\begin{array}{c}
              XXZ - XZX
              \\ ZXZ - ZZX
         \end{array}\) 
         \\ \hline 3& 2& \(\begin{array}{c}
              XZX - ZXX
              \\ XZZ - ZXZ
         \end{array}\) 
         \\\hline 
    \end{tabular}
    \caption{Decomposition of \(V_1^{\otimes L}\) for \(L = 2,3\) into irreducible subrepresentations of \(\fsl\) of dimension \(d\).}
    \label{tab:short_multipletts_sl2}
    \end{table}

\subsection{The Hopf algebra \(U_\kappa(\fsl)\) and the XXZ spin chain}\label{sec:XXZ}
    \paragraph{The Hopf algebra \(U_\kappa(\fsl)\).}
    The Hopf algebra \(U(\fsl)\) has a natural deformation \(U_{\kappa}(\fsl)\),\footnote{We denote the deformation parameter by $\kappa$ instead of the more familiar $q$ to be more consistent with the physics conventions.} which is the Hopf algebra over the base field \(\C(\kappa)\) generated by \(E,F,K,K^{-1}\) with relations 
    \be \label{eq:Uqsl2_relations}
        & KEK^{-1} = \kappa^2 E,
        \\&KFK^{-1} = \kappa^{-2} F,
        \\&[E,F] = \frac{K - K^{-1}}{\kappa - \kappa^{-1}}
    \ee
    and coproduct 
     \be\label{eq:coproduct}
        &\Delta(E) = E \otimes K + 1 \otimes E,
        \\&\Delta(F) = F \otimes 1 + K^{-1} \otimes F,
        \\&\Delta(K) = K \otimes K.
    \ee
    Here, we used the coproduct convention of e.g.\ \cite{chari_pressley}; see \cite[Section 6, Eq. (21) \& (23)]{chari_pressley}.
    Let us explicitly point out that in the context of \(U_\kappa(\fsl)\), we use the tensor product over the base field \(\C(\kappa)\), not \(\C\). We can think of \(K\) as \(\kappa^H\) and recover e.g.\ the first two relations of \eqref{eq:Uqsl2_relations} from the first two of \eqref{eq:sl2_relations}, so only the third relation is deformed. The essential deformation, which is responsible for the symmetry of the XXZ spin chain below, is the one of the coproduct \eqref{eq:coproduct}.

    \paragraph{Representations.}
    Similarly to \(\fsl\), \(U_\kappa(\fsl)\) has an (up to isomorphism) unique irreducible representation of dimension \((n+1)\) on which \(K\) has eigenvalues in \(\{\kappa^{k}\}_{k \in \Z}\), which we will also denote by \(V_n\). We think of this as the same representation as of \(\fsl\) but with a deformed action. 
    For example, for the fundamental representation \(V_1\), for which we recall that we chose the basis \((X,Z)\), the action is given by: 
    \be
        &E X = \sigma^+ X = 0, &&F X = \sigma^- X = Z, 
        \\&E Z = \sigma^+ Z = X, &&F Z = \sigma^- Z = 0, 
        \\& K X = \kappa^{\sigma^3} X = \kappa X, &&K Z = \kappa^{\sigma^3} Z = \kappa^{-1}Z.
    \ee

    \paragraph{The XXZ spin chain.}
    We can again define a spin chain on the Hilbert space \(V_1^{\otimes L}\), this time referred to as the XXZ spin chain. To write down the Hamiltonian, consider now the operator 
    \be
        e_\kappa& =-\frac{\kappa+\kappa^{-1}}{4}(1 \otimes 1-\sigma^3\otimes \sigma^3)+\sigma^+\otimes \sigma^-+\sigma^-\otimes \sigma^+ 
        \\&-\frac{\kappa-\kappa^{-1}}{4}\left(\sigma^3\otimes 1-1\otimes \sigma^3\right) = -\begin{pmatrix}
            0 & 0 & 0 & 0\\ 0 & \kappa & -1 & 0
            \\0 & -1 & \kappa^{-1} & 0
            \\0 & 0 & 0 & 0
        \end{pmatrix}
    \ee
    on \(V_1 \otimes V_1\). The Hamiltonian of the XXZ spin chain is then
    \be
        \mathcal{H}_{\textnormal{XXZ}}^{(L)} = -\sum_{j = 1}^{L-1} e_{\kappa}^{(j,j+1)} \colon V_1^{\otimes L} \longrightarrow V_1^{\otimes L}.
    \ee
    \paragraph{Symmetry and multiplets.}
    As before, we have
    \be
        [\Delta(x),e_\kappa] = 0\implies [\Delta^{(L)}(x),\mathcal{H}_{\textnormal{XXZ}}^{(L)}] = 0,
    \ee
    so one is again interested in the decomposition of \(V_1^{\otimes L}\) into irreducible subrepresentations. This can again be done in a closed manner using quantum Schur-Weyl duality. For later use, we will again give the decomposition for \(L = 2,3\) in Table \ref{tab:short_multipletts_Uqsl2}.
    \begin{table}
    \centering
    \begin{tabular}{|c|c|c|}
        \hline
         \(L\) & \(d\) & Basis \\\hline 
         2 & 3 & \(\begin{array}{c}XX\\\kappa^{-1} XZ+ZX\\ZZ
         \end{array}\) \\ \hline 
         2 & 1 & \(\kappa XZ- ZX\) \\
         \hline
         3 & 4 & \(\begin{array}{c} 
         XXX
         \\ \kappa^{-1} XXZ + XZX + \kappa ZXX
         \\ \kappa^{-1} XZZ + ZXZ + \kappa ZZX
         \\ ZZZ
         \end{array}\)
         \\ \hline 3 & 2 & \(\begin{array}{c}
              \kappa XXZ - XZX
              \\ \kappa ZXZ - ZZX
         \end{array}\) 
         \\ \hline 3& 2& \(\begin{array}{c}
              \kappa XZX - ZXX
              \\ \kappa XZZ - ZXZ
         \end{array}\) 
         \\\hline 
    \end{tabular}
    \caption{Decomposition of \(V_1^{\otimes L}\) for \(L = 2,3\) into irreducible subrepresentations of \(U_\kappa(\fsl)\) of dimension \(d\).}
    \label{tab:short_multipletts_Uqsl2}
    \end{table}
    
    The multiplets in Table \ref{tab:short_multipletts_Uqsl2} have the same dimensions as those of \(\fsl\) in Table \ref{tab:short_multipletts_sl2}, but their basis vectors are no longer symmetric or antisymmetric: they acquire powers of \(\kappa\). Let us show explicitly where these come from. For \(L = 2\), the middle vector of the three-dimensional multiplet is obtained by applying the raising operator \(\Delta(E) = E \otimes K + 1 \otimes E\) to \(ZZ\), which produces
    \be
        &(\sigma^+  \otimes \kappa^{\sigma^3}  + 1 \otimes \sigma^+)ZZ = \kappa^{-1}XZ + ZX\,,
    \ee
    where the factor \(\kappa^{-1}\) arises from \(K\) acting on the second \(Z\). Similarly, the one-dimensional subrepresentation has to be annihilated by \(\Delta(E)\), which fixes it to be \(\kappa XZ - ZX\) instead of \(XZ - ZX\), since
    \be
        &(\sigma^+  \otimes \kappa^{\sigma^3}  +  1\otimes \sigma^+)(\kappa XZ - ZX) = \kappa XX - \kappa XX = 0\,. 
    \ee
    At \(\kappa = 1\) both vectors reduce to the ones of Table \ref{tab:short_multipletts_sl2}.

    \subsection{The universal \(R\)-matrix and the bar-coproduct}
    \paragraph{Quasi-triangularity.}
    The Hopf algebra \(U_\kappa(\fsl)\) is quasi-triangular, which means there exists a (completed) tensor \(R\), called the universal \(R\)-matrix, such that 
    \be
        R\Delta(x)R^{-1} = \Delta^{\textnormal{op}}(x)
    \ee
    for all \(x \in U_\kappa(\fsl)\). Here, \(\Delta^{\textnormal{op}}\) is the opposite coproduct, i.e.\ the coproduct \eqref{eq:coproduct} with the two tensor factors interchanged. For example,
    \be
        \Delta^{\textnormal{op}}(E) = K \otimes E + E \otimes 1.
    \ee
    The tensor \(R\) is explicitly given by
    \be
    R = \kappa^{H \otimes H/2}\sum_{n=0}^{\infty} \kappa^{\frac{n(n-1)}{2}} \frac{(\kappa - \kappa^{-1})^n}{[n]_\kappa!}  E^n \otimes F^n = \mathcal{K} \Theta,
    \ee
    where \(H = \textnormal{log}_\kappa(K)\), \([n]_\kappa = (\kappa^n-\kappa^{-n})/(\kappa-\kappa^{-1})\), \([n]_\kappa! = [1]_\kappa\cdots[n]_\kappa\), \(\mathcal{K} = \kappa^{H \otimes H/2}\), and \(\Theta = \mathcal{K}^{-1}R\) is the so-called quasi-\(R\)-matrix \cite[Chapter 4]{lusztig_book}; see \cite[Proposition 6.4.8]{chari_pressley} and \cite{kassel_book}. 

    Since \(\Delta^{\textnormal{op}}\) is again a coassociative coproduct for \(U_\kappa(\fsl)\), \(R\) should satisfy some consistency conditions with higher coproducts. These are given by
    \be
        &(\Delta \otimes \id)R = R^{(13)}R^{(23)},
        \\&(\id \otimes \Delta)R = R^{(13)}R^{(12)},
        \\&R^{(12)}R^{(13)}R^{(23)} = R^{(23)}R^{(13)}R^{(12)}.
    \ee
    The last equation is known as the Yang-Baxter equation.

    \paragraph{The bar-coproduct.}
    The remaining content of this subsection is less standard in the physics literature, but will be essential in Section \ref{sec:quasi}. Namely, the XXZ Hamiltonian with parameter \(\kappa^{-1}\), which appears in the quiver spin chain at the second gauge index, is not invariant under the usual coproduct of \(U_\kappa(\fsl)\). However, it is invariant under a  different coproduct of \(U_\kappa(\fsl)\), the so-called bar-coproduct, which turns out to be twist equivalent to the original one. 

    We are now going to explain this in more detail. The bar-coproduct \(\bD\) of \(U_{\kappa}(\fsl)\) is defined by: 
    \be
        &\bD(E) = E \otimes K^{-1} + 1 \otimes E,
        \\&\bD(F) = F \otimes 1 + K \otimes F,
        \\&\bD(K) = K \otimes K.
    \ee
    This coproduct arises by conjugating \(\Delta\) with the semi-linear involution of \(U_{\kappa}(\fsl)\) defined by 
    \be
        E,F,K,\kappa \stackrel{\overline{(\cdot)}}\longmapsto E,F,K^{-1},\kappa^{-1}
    \ee
    i.e.\ \(\bD(x) = \overline{\Delta(\overline{x})}\).

    As mentioned above, the main advantage of this coproduct for our purpose is the fact that 
    \be
        \relax [\bD(x),e_{\kappa^{-1}}] = 0
    \ee
    holds for all \(x \in U_{\kappa}(\fsl)\). Therefore, it can be viewed as the quantum symmetry of the XXZ spin chain with inverted quantum parameter \(\kappa^{-1}\).

    \paragraph{Twists relating \(\bD\), \(\Delta\) and \(\Delta^{\textnormal{op}}\).}
    The coproduct \(\bD\) is twist-equivalent to \(\Delta\) and \(\Delta^{\textnormal{op}}\) using the quasi-\(R\)-matrix \(\Theta\) and the Cartan twist \(\mathcal{K}^{-1}\) respectively:
    \be
        \bD(x) = \Theta \Delta(x) \Theta^{-1} = \mathcal{K}^{-1}\Delta^{\textnormal{op}}(x)\mathcal{K}.
    \ee
    Indeed, this is an easy consequence of 
    \be
        &\mathcal{K}(E \otimes 1)\mathcal{K}^{-1} = E \otimes K,
        \\&\mathcal{K}(F \otimes 1)\mathcal{K}^{-1} = F \otimes K^{-1}
    \ee
    and the resulting identities.

    Observe that \(\mathcal{K}\) is a twist, since it is easy to see that 
    \be
        &(\Delta \otimes \id)\mathcal{K} = \mathcal{K}^{(13)}\mathcal{K}^{(23)},
        \\&(\id \otimes \Delta)\mathcal{K} = \mathcal{K}^{(13)}\mathcal{K}^{(12)},
        \\&  \mathcal{K}^{(23)}(\id \otimes \Delta)\mathcal{K} = \mathcal{K}^{(12)}(\Delta \otimes \id)\mathcal{K}
    \ee
    holds.
    
    On the other hand, \(\Theta\) satisfies only
    \be
        &(\Delta \otimes \id)\Theta = \Theta^{\prime,(13)} \Theta^{(23)},
        \\&(\id \otimes \Delta)\Theta = \Theta^{\prime\prime,(13)} \Theta^{(12)}
    \ee
    for 
    \be
        &\Theta^{\prime,(13)} = \mathcal{K}^{-1,(23)}\Theta^{(13)} \mathcal{K}^{(23)},
        \\&\Theta^{\prime\prime,(13)} = \mathcal{K}^{-1,(12)}\Theta^{(13)} \mathcal{K}^{(12)}.
    \ee
    Nevertheless, the Yang-Baxter equation, together with the fact that \(\Theta^{(12)}\) and \(\Theta^{(23)}\) commute with \(\mathcal{K}^{(13)}\mathcal{K}^{(23)}\) and \(\mathcal{K}^{(13)}\mathcal{K}^{(12)}\) respectively, since \(\Theta\) has weight zero, implies that 
    \be\label{eq:Theta_cocycle}
        \Theta^{(23)}(\id \otimes \Delta)\Theta = \Theta^{(12)}(\Delta \otimes \id)\Theta
    \ee
    holds. Therefore, \(\Theta\) is also a twist, which is consistent with the coassociativity of \(\bD\). Let us note that \eqref{eq:Theta_cocycle} can also be written as
    \be
        \Theta^{(12)}\Theta^{\prime,(13)} \Theta^{(23)} = \Theta^{(23)}\Theta^{\prime\prime,(13)} \Theta^{(12)}.
    \ee
    This concludes our review of \(U(\fsl)\), \(U_\kappa(\fsl)\) and the corresponding XXX and XXZ spin chains. In the next section, we switch our focus to groupoids.

\section{Background 2: Groupoids}\label{sec:background_groupoids}
The central notion of this section is that of a groupoid, which we review in Section \ref{sec:groupoids}. The nodes \(1,2\) of the quiver, which label the gauge groups \(SU(N)_1\) and \(SU(N)_2\), are the objects of a groupoid, and the fields, which carry a pair of gauge indices, are elements of a vector space graded by its arrows. The tensor product of such groupoid-graded vector spaces only allows products of fields whose gauge indices are contracted, so that it describes precisely the open spin chain states.

Operators which map a field to a field with different gauge indices, such as the broken \(R\)-symmetry generators, are now in general not simply graded by the groupoid itself, but by a double groupoid that describes these transitions of gauge indices. 
This double groupoid is called the arrow groupoid and the \(R\)-symmetry algebra will turn out to be a Hopf algebra graded by this arrow groupoid in the sense of \cite{Anic2026May}. We will give an overview of arrow groupoids in Section \ref{sec:arrow_groupoids}.

The arrow groupoid-graded Hopf algebras underlying the physics will all be built from the algebras \(U(\fsl)\) and \(U_\kappa(\fsl)\) of Section \ref{sec:sl2}, as we explain in Sections \ref{ex:main_example} and \ref{sec:deformations}.

\subsection{Groupoids}\label{sec:groupoids}
A groupoid is a small category \(\cG\) in which all morphisms, also called arrows here, are invertible. 
More precisely, we have a set of objects \(\textnormal{Ob}(\cG)\) and a set of arrows \(\textnormal{Ar}(\cG)\) between objects, i.e.\ morphisms \(x \stackrel{f}\longrightarrow x'\) between pairs of objects \(x,x' \in \textnormal{Ob}(\cG)\). If \(x, x'\) are understood, we also simply write \(f = x \stackrel{f}\longrightarrow x'\) and we define the source map \(s\) and target map \(t\) by \(s(f) = x\) and \(t(f) = x'\). 

These objects and arrows are now supposed to satisfy the following axioms:
\begin{enumerate}
    \item For all \(f,g \in \textnormal{Ar}(\cG)\) with \(s(g) = t(f)\), there exists a composition \(g\circ f \in \textnormal{Ar}(\cG)\) with \(s(g\circ f) = s(f)\) and \(t(g\circ f) = t(g)\) and this operation is associative in the sense that for any \(h \in \textnormal{Ar}(\cG)\) with \(s(h) = t(g)\) we have
    \begin{equation}
        (h\circ g)\circ f = h\circ (g \circ f).        
    \end{equation}

    \item For all \(x \in \textnormal{Ob}(\cG)\) there exists an identity arrow \(x \stackrel{1_x}\longrightarrow x \in \textnormal{Ar}(\cG)\) such that for all arrows \(f,g \in \textnormal{Ar}(\cG)\) such that \(t(f) = x = s(g)\) we have \(1_x \circ f = f\) and \(g\circ 1_x = g\).

    \item For every \(x \stackrel{f}\longrightarrow x' \in \textnormal{Ar}(\cG)\) there exists \(x' \stackrel{f^{-1}}\longrightarrow x\in \textnormal{Ar}(\cG)\) such that \(f\circ f^{-1} = 1_{x'}\) and \(f^{-1}\circ f = 1_{x}\).
\end{enumerate}

\hidefromtoc
\paragraph{Algebras associated to groupoids.}
There are two algebras associated to a groupoid \(\cG\). 
\begin{itemize}
    \item The groupoid algebra \(\C\cG \coloneqq \bigoplus_{\alpha \in \textnormal{Ar}(\cG)} \C \alpha\) is the algebra with distinguished basis given by the arrows of \(\cG\) and multiplication uniquely determined by the fact that \(\alpha \beta = \alpha \circ \beta\) holds in \(\C \cG\) if \(s(\alpha) = t(\beta)\) and \(\alpha \beta = 0\) if \(s(\alpha) \neq t(\beta)\).
    
    \item The algebra of functions \(\mathbb{C}^\cG = \{\textnormal{Ar}(\cG) \longrightarrow \mathbb{C}\} = \prod_{\alpha \in \textnormal{Ar}(\cG)} \mathbb{C} 1_\alpha\) on the groupoid  \(\cG\), where \(1_\alpha\) is the function that is \(1\) on \(\alpha \in \textnormal{Ar}(\cG)\) and \(0\) otherwise.
\end{itemize}
If the groupoid is finite, these two algebras can be upgraded to weak Hopf algebras \cite{bohm_nill_szlachanyi} and in particular, to Hopf algebroids over \(\C^{\textnormal{Ob}(\cG)}\), by introducing the coproducts:
\begin{itemize}
    \item \(\Delta \colon \C\cG \longrightarrow \C\cG \otimes \C\cG\), \(\alpha \longmapsto \alpha \otimes \alpha\);
    \item \(\Delta \colon \C^\cG \longrightarrow \C^\cG \otimes \C^\cG\), \(1_\alpha \longmapsto \sum_{\alpha = \gamma \circ \beta} 1_\beta \otimes 1_\gamma\).
\end{itemize}
The corresponding counits and antipodes are induced by the identity arrows and inverse arrows of the groupoid. In this finite groupoid case, these two weak Hopf algebras are naturally dual to each other
\begin{equation}
    (\C \cG)^* \cong \C^{\cG}\,,\quad \alpha \leftrightarrow 1_\alpha
\end{equation}
in the sense that the assignment
\be
    \langle \alpha, 1_\beta \rangle = \delta_{\alpha\beta} \,,\qquad \alpha,\beta \in \textnormal{Ar}(\cG)
\ee
defines a non-degenerate weak Hopf pairing \(\C\cG \times \C^\cG \to \C\).
Here, in order to match the ordering of multiplication of \(\C\cG\) with the ordering of tensor factors of the comultiplication of \(\C^\cG\) correctly, the pairing on e.g.\ two tensor factors is taken to be
\be
    \langle a \otimes b, x \otimes y\rangle = \langle a,y\rangle\langle b,x\rangle
\ee
for \(a,b \in \C\cG\) and \(x,y\in \C^\cG\).

\paragraph{Representations of groupoids.}
A representation of a groupoid \(\cG\) is a functor from \(\cG\) to the category \(\textnormal{Vect}\) of vector spaces. More explicitly, such a representation is a graded vector space \(V = \bigoplus_{x \in \textnormal{Ob}(\cG)} V_x\) such that for every \(f \in \textnormal{Ar}(\cG)\), we associate an isomorphism \(V_{s(f)} \longrightarrow V_{t(f)}\) and two such isomorphisms are compatible with the composition inside \(\cG\). 

For two representations \(V\) and \(W\) of \(\cG\), a morphism \(V \to W\) is a graded linear map \(V \to W\) compatible with the isomorphisms induced by the arrows of \(\cG\). Furthermore, the object-wise tensor product
\begin{equation}
    V \otimes_{\textnormal{Ob}(\cG)} W \coloneqq \bigoplus_{x \in \textnormal{Ob}(\cG)} V_x \otimes W_x    
\end{equation}
is again a representation of \(\cG\). 

In summary, we obtain a monoidal category \((\textnormal{Rep}(\cG),\otimes_{\textnormal{Ob}(\cG)})\) of representations of the groupoid \(\cG\). This monoidal category coincides with the monoidal category of (left-)modules over the groupoid algebra \(\C \cG\). In particular, \(\otimes_{\textnormal{Ob}(\cG)}\) can be understood as a bimodule tensor product with respect to the source-target maps of \(\C\cG\) understood as Hopf algebroid.

\paragraph{Groupoid-graded vector spaces.}
We will now discuss the notion which describes the fields of the gauge theory, namely groupoid-graded vector spaces. Indeed, the space spanned by the letters of the spin chain is graded by the arrows of the groupoid, and the tensor product introduced for these below will only keep those products of letters whose gauge indices can be contracted.

In general, a vector space \(V\) is graded by a groupoid \(\cG\) if it comes equipped with a decomposition
\begin{equation}
    V = \bigoplus_{f \in \textnormal{Ar}(\cG)}V_f.    
\end{equation}
A morphism between such \(\cG\)-graded vector spaces is simply a graded linear map. For two \(\cG\)-graded vector spaces \(V\) and \(W\), one defines a tensor product
\begin{equation}
    V \otimes_{\cG} W \coloneqq \bigoplus_{f \in \textnormal{Ar}(\cG)} \left(\bigoplus_{f = f_2\circ f_1} V_{f_1} \otimes W_{f_2}\right),
\end{equation}
which is, by construction, again \(\cG\)-graded.

The resulting monoidal category \((\Vect_\cG,\otimes_{\cG})\) of vector spaces graded by \(\cG\) coincides with the monoidal category of modules over the function algebra \(\C^{\cG}\) on the groupoid \(\cG\). In particular, \(\otimes_{\cG}\) can be understood as a bimodule tensor product with respect to the source and target maps of \(\C^\cG\) viewed as a Hopf algebroid.

\paragraph{Duality of groupoid-graded vector spaces.}
\showintoc

The category of vector spaces graded by a groupoid \(\cG\) has a tensor unit given by the groupoid-graded vector space
\begin{equation}
    \C_\cG \coloneqq \bigoplus_{x \in \textnormal{Ob}(\cG)} \C_{ 1_x} \cong \C^{\textnormal{Ob}(\cG)},
\end{equation}
which has a one-dimensional vector space in each identity degree \(1_x \in \textnormal{Ar}(\cG)\) for \(x \in \textnormal{Ob}(\cG)\). 

Furthermore, \(\Vect_\cG\)
admits duals for objects satisfying a suitable finiteness condition. Namely, for \(V \in \Vect_{\cG}\), the graded dual \(V^* = \bigoplus_{f \in \textnormal{Ar}(\cG)} (V^*)_f\) with grading given by
\begin{equation}
    (V^*)_f \coloneqq (V_{f^{-1}})^*
\end{equation}
for any \(f \in \textnormal{Ar}(\cG)\) is again in \(\Vect_\cG\). One can now define natural left and right evaluation maps
\begin{equation}
    \textnormal{ev}_V^{\textnormal{left}} \colon V^* \otimes_{\cG} V \longrightarrow \C_{\cG}\,,\qquad  \textnormal{ev}_V^{\textnormal{right}} \colon V \otimes_{\cG} V^* \longrightarrow \C_{\cG}.  
\end{equation}
Furthermore, if for every \(x \in \textnormal{Ob}(\cG)\) the spaces \(\bigoplus_{s(f) = x} V_f\) and \(\bigoplus_{t(f) = x} V_f\) are finite-dimensional, we can also define left and right coevaluation maps
\begin{equation}
    \textnormal{coev}_V^{\textnormal{left}} \colon \C_{\cG} \longrightarrow V \otimes_{\cG} V^* \,,\qquad  \textnormal{coev}_V^{\textnormal{right}} \colon \C_{\cG} \longrightarrow V^* \otimes_{\cG} V.
\end{equation}
Let us remark that the grading of the dual space inverts the arrow, since
\begin{equation}
    V_{f_1} \otimes V^*_{f_2} \longrightarrow \C_{1_x}
\end{equation}
only makes sense if \(s(f_1) = x\), \(f_2 = f_1^{-1}\), and \(V^*_{f_2} = V^*_{f_1^{-1}} = (V_{f_1})^*\).

\paragraph{Example: the path groupoid of the \(\Z_2\)-quiver theory.}
In \cite{bertle_pomoni_zhang_zoubos_hidden}, the open spin chain states of the \(\Z_2\) quiver theory are organized into a \emph{path groupoid}. Its objects are the two nodes \(\{1,2\}\) of the quiver in Figure \ref{fig:quiver}, its arrows are the admissible words of arbitrary length, i.e.\ the paths in the quiver, and two words are composed by concatenation if the last index of the first word coincides with the first index of the second one. Strictly speaking, this is a category rather than a groupoid. Indeed, concatenation never shortens a word, so that no word can serve as a unit or have an inverse; for example, the unit \(Z_1\) and the inverse \(X_{1} \mapsto X_{2}\) proposed in \cite{bertle_pomoni_zhang_zoubos_hidden} satisfy \(Z_1X_{1} \neq X_{1}\) and \(X_{1}X_{2} \neq Z_1\).

Let us explain how the language of this section separates the two roles which are combined in the path groupoid. The groupoid is \(\cG = \Z_2 \ltimes \{1,2\}\), which has one arrow \((ij)\) between any two nodes and only records the gauge indices, and the letters span the \(\cG\)-graded vector space \(W\) of Section \ref{sec:physics}, i.e.\ \(X_{1},X_{2},Z_1,Z_2\) have degrees \((12),(21),(11),(22)\) respectively. The words then span the \(\cG\)-graded vector space
\be\label{eq:path_algebra}
    T_\cG(W) \coloneqq \bigoplus_{L \geq 0} W^{\otimes_\cG L}\,,\qquad W^{\otimes_\cG 0} \coloneqq \C_\cG\,,
\ee
whose components \(T_\cG(W)_{(ij)}\) are, up to the empty words, the spaces \(\mathcal{W}_{ij}\) of \cite{bertle_pomoni_zhang_zoubos_hidden}. The multiplication of \cite{bertle_pomoni_zhang_zoubos_hidden}, which concatenates \(w_1 \in \mathcal{W}_{ij}\) and \(w_2 \in \mathcal{W}_{k\ell}\) if \(j = k\) and gives zero otherwise, is precisely the groupoid-graded tensor product, since
\be
    T_\cG(W) \otimes T_\cG(W) \longrightarrow  T_\cG(W)
\ee
is zero on \(T_\cG(W)_{(ij)} \otimes T_\cG(W)_{(kl)}\) for \(j \neq k\). Hence the path groupoid is the tensor algebra of \(W\) in \((\Vect_\cG,\otimes_\cG)\), which is nothing but the path algebra of the quiver. Its units are the two empty words \(1_{(11)},1_{(22)}\) spanning the tensor unit \(\C_\cG\), rather than \(Z_1\) and \(Z_2\). Finally, the inverse of \cite{bertle_pomoni_zhang_zoubos_hidden} sends a letter of degree \((ij)\) to one of degree \((ji)\). In the present language, this inversion of degrees is the grading \((W^*)_{(ji)} = (W_{(ij)})^*\) of the dual of Section \ref{sec:groupoids}, and the evaluation \(W \otimes_\cG W^* \to \C_\cG\) is the contraction of the gauge indices.

\subsection{Arrow groupoid}\label{sec:arrow_groupoids}
As mentioned before, fields will turn out to form \(\cG\)-graded vector spaces for a groupoid \(\cG\). We now want to discuss the structure which will describe the symmetry generators acting on them, in particular the ones which change the gauge indices.
These will turn out to be \(\cG^2\)-graded Hopf algebras in the sense of \cite{Anic2026May}, where \(\cG^2\) is the so-called arrow groupoid of \(\cG\). 

The groupoid \(\cG^2\) is the groupoid whose objects are the arrows of \(\cG\) and whose morphisms \(\alpha \in \textnormal{Ar}(\cG^2)\) between \(x_1 \stackrel{h_1}\longrightarrow x_2,y_1 \stackrel{h_2}\longrightarrow y_2 \in \textnormal{Ar}(\cG)\) are pairs \(x_1 \stackrel{v_1}\longrightarrow y_1,x_2 \stackrel{v_2}\longrightarrow y_2\) such that \(v_2h_1v_1^{-1} = h_2\), or, as commutative diagram:
\begin{equation}
    \vcenter{\xymatrix{x_1 \ar[r]^{h_1}\ar[d]_{v_1} \ar@{}[dr]|\alpha& x_2 \ar[d]^{v_2}\\ y_1 \ar[r]_{h_2} & y_2}}.
\end{equation}
The multiplication is then given by vertical composition of squares:
\begin{equation}
    \begin{split}
        \left(\vcenter{\xymatrix{y_1 \ar[r]^{h_2}\ar[d]_{v_1'} \ar@{}[dr]|\beta& y_2 \ar[d]^{v_2'}\\ z_1 \ar[r]_{h_3} & z_2}}\right)\circ_{\textnormal{v}}\left(\vcenter{\xymatrix{x_1 \ar[r]^{h_1}\ar[d]_{v_1} \ar@{}[dr]|\alpha& x_2 \ar[d]^{v_2}\\ y_1 \ar[r]_{h_2} & y_2}}\right) &\coloneqq \vcenter{\xymatrix{x_1 \ar[r]^{h_1}\ar[d]_{v_1} \ar@{}[dr]|\alpha& x_2 \ar[d]^{v_2}\\ y_1 \ar[r]|{h_2}\ar[d]_{v_1'} \ar@{}[dr]|\beta& y_2 \ar[d]^{v_2'}\\ z_1 \ar[r]_{h_3} & z_2}} \\&\eqqcolon \vcenter{\xymatrix{x_1 \ar[r]^{h_1}\ar[d]_{v_1'v_1} \ar@{}[dr]| {\beta\circ_{\textnormal{v}}\alpha}& x_2 \ar[d]^{v_2'v_2}\\ z_1 \ar[r]_{h_3}& z_2}}. 
    \end{split}
\end{equation}
\hidefromtoc
\paragraph{Horizontal multiplication.}
\showintoc
The arrows in \(\cG^2\) also admit a horizontal multiplication:
\begin{equation}
    \begin{split}\left(\vcenter{\xymatrix{x_2 \ar[r]^{h_1'}\ar[d]_{v_2}\ar@{}[dr]| {\beta}& x_3 \ar[d]^{v_3}\\ y_2 \ar[r]_{h_2'} & y_3}}\right) \circ_{\textnormal{h}}\left(\vcenter{\xymatrix{x_1 \ar[r]^{h_1}\ar[d]_{v_1}\ar@{}[dr]| {\alpha}& x_2 \ar[d]^{v_2}\\ y_1 \ar[r]_{h_2} & y_2}}\right)&\coloneqq \vcenter{\xymatrix{x_1 \ar[r]^{h_1}\ar[d]_{v_1}\ar@{}[dr]| {\alpha}& x_2 \ar[d]|{v_2} \ar[r]^{h_1'}\ar@{}[dr]| {\beta}& x_3 \ar[d]^{v_3}\\y_1 \ar[r]_{h_2} & y_2 \ar[r]_{h_2'} & y_3}} 
    \\&\eqqcolon \vcenter{\xymatrix{x_1 \ar[r]^{h_1'h_1}\ar[d]_{v_1}\ar@{}[dr]| {\beta\circ_{\textnormal{h}}\alpha}& x_3 \ar[d]^{v_3}\\ y_1 \ar[r]_{h_2'h_2}& y_3}}
    \end{split}
\end{equation}
This defines a second groupoid structure on \(\cG^2\).
Their composition satisfies a simple compatibility relation coming from the fact that the order of composition in a \((2 \times 2)\)-array of squares does not matter, i.e.\ for all \(\alpha,\beta,\gamma,\delta \in \textnormal{Ar}(\cG^2)\) the identity 
\begin{equation}\label{eq:hv_compatibility}
    (\delta \circ_{\textnormal{h}} \gamma) \circ_{\textnormal{v}} (\beta \circ_{\textnormal{h}} \alpha) = (\delta \circ_{\textnormal{v}} \beta) \circ_{\textnormal{h}} (\gamma \circ_{\textnormal{v}} \alpha) 
\end{equation}
holds whenever all expressions are defined. Pictorially, this can be understood via the equality of diagrams: 
\begin{equation}
    \vcenter{\xymatrix{x_1 \ar[r]^{h_1}\ar[d]_{v_1}\ar@{}[rd]|\alpha& x_2 \ar[d]|{v_2} \ar[r]^{h_1'}\ar@{}[rd]|\beta& x_3 \ar[d]^{v_3}\\y_1 \ar[r]|{h_2}\ar[d]_{v_1'}\ar@{}[rd]|\gamma & y_2 \ar[r]|{h_2'}\ar[d]|{v_2'} \ar@{}[rd]|\delta& y_3\ar[d]^{v_3'} \\ z_1 \ar[r]_{h_3} & z_2 \ar[r]_{h_3'} & z_3}} = \vcenter{\xymatrix{x_1 \ar[r]^{h_1'h_1}\ar[d]_{v_1'v_1}& x_3 \ar[d]^{v_3'v_3}\\ z_1 \ar[r]_{h_3'h_3}& z_3}}.
\end{equation}
A structure of this kind, two groupoid structures related by \eqref{eq:hv_compatibility}, is called a double groupoid. In particular, \(\cG^2\) is naturally a double groupoid.

\hidefromtoc
\paragraph{The subspaces \(\C_{\cG^2,\mathrm{v}}\) and \(\C_{\cG^2,\mathrm{h}}\).}
\showintoc
The arrow groupoid algebra \(\C\cG^2\) (formed with respect to the vertical composition) contains two natural graded subspaces \(\C_{\cG^2,\mathrm{v}}\) and \(\C_{\cG^2,\mathrm{h}}\), namely the spans of the squares
\begin{equation}\label{eq:1f_fx}
    \vcenter{\xymatrix{x \ar[r]^{f}\ar[d]_{1_{x}} \ar@{}[dr]|{1_{f}}& y \ar[d]^{1_{y}}\\ x \ar[r]_{f} & y}}\,\quad \textnormal{ and }\quad \vcenter{\xymatrix{x \ar[r]^{1_x}\ar[d]_{f} \ar@{}[dr]|{f_x}& x \ar[d]^{f}\\ y \ar[r]_{1_{y}} & y}}
\end{equation}
for \(f \in \textnormal{Ar}(\cG)\), respectively. That is, \(\C_{\cG^2,\mathrm{v}}\) is spanned by the squares \(1_f\) with trivial vertical edges and \(\C_{\cG^2,\mathrm{h}}\) is spanned by the squares \(f_x\) with trivial horizontal edges.

Both subspaces are closed under both compositions of squares. With respect to the vertical composition, the \(1_f\) are pairwise orthogonal idempotents, while \(g_y \circ_{\textnormal{v}} f_x = (g \circ f)_x\) holds. Therefore, \(\C_{\cG^2,\mathrm{h}} \cong \C\cG\) and, if \(\cG\) is finite also \(\C_{\cG^2,\mathrm{v}} \cong \C^\cG\), as subalgebras of \(\C\cG^2\) with respect to the vertical multiplication. For the  horizontal composition the roles are exchanged.

The algebra of functions \(\C^{\textnormal{Ob}(\cG)}\) on the objects \(\textnormal{Ob}(\cG)\) of \(\cG\) lives inside \(\C\cG^2\) as the intersection \(\C^{\textnormal{Ob}(\cG)} \cong \C_{\cG^2,\mathrm{h}} \cap \C_{\cG^2,\mathrm{v}} \subseteq \C\cG^2\). More explicitly, as the span of
\begin{equation}
    \vcenter{\xymatrix{x \ar[r]^{1_x}\ar[d]_{1_{x}} \ar@{}[dr]|{1_{x}}& x \ar[d]^{1_{x}}\\ x \ar[r]_{1_x} & x}},
\end{equation}
for all objects \(x \in \textnormal{Ob}(\cG)\),
where we wrote \(1_{1_x} = 1_x\) by abuse of notation. In particular, \(\C^{\textnormal{Ob}(\cG)} \subseteq \C\cG^2\) is a subalgebra with respect to both multiplications on \(\C\cG^2\).

\hidefromtoc
\paragraph{Arrow groupoid-graded vector spaces.}
\showintoc
As a consequence of the two groupoid structures of \(\cG^2\), the category of \(\cG^2\)-graded vector spaces has two tensor products \(\otimes_{\cG^2,\textnormal{h}}\) and \(\otimes_{\cG^2,\textnormal{v}}\), defined for \(M,N \in \Vect_{\cG^2}\) and \(\omega \in \textnormal{Ar}(\cG^2)\) by
\begin{equation}\label{eq:definition_hv_tensor_products}
    (M \otimes_{\cG^2,\textnormal{h}} N)_\omega = \bigoplus_{\omega = \beta \circ_{\textnormal{h}} \alpha} M_\alpha \otimes N_\beta\,,\qquad (M \otimes_{\cG^2,\textnormal{v}} N)_\omega = \bigoplus_{\omega = \alpha \circ_{\textnormal{v}} \beta} M_\alpha \otimes N_\beta.
\end{equation}
In the horizontal tensor product the first factor sits to the left of the second, while in the vertical tensor product the first factor sits below the second. The two tensor products are related by the interchange map
\begin{equation}\label{eq:compatibility_of_horizontal_vertical_tensor_product}
    \xymatrix{(M_1 \otimes_{\cG^2,\textnormal{h}} N_1) \otimes_{\cG^2,\textnormal{v}} (M_2 \otimes_{\cG^2,\textnormal{h}} N_2)\ar[d]^{C^{M_1,N_1}_{M_2,N_2}} 
    \\(M_1 \otimes_{\cG^2,\textnormal{v}} M_2) \otimes_{\cG^2,\textnormal{h}} (N_1 \otimes_{\cG^2,\textnormal{v}} N_2),}
\end{equation}
which is the identity on those summands for which the four degrees fit into a \((2\times 2)\)-array as in \eqref{eq:hv_compatibility}, in which case the summand occurs on both sides, and zero on all other summands. In general, \(C\) is therefore neither injective nor surjective.
Physically, \(C\) says that applying two generators in succession to a
two-site state is the same as applying them site by site, provided the
gauge indices in the middle match, and otherwise the result is zero.
Let us also note that the spaces  \(\C_{\cG^2,\mathrm{v}}\) and \(\C_{\cG^2,\mathrm{h}}\), spanned by the respective squares in \eqref{eq:1f_fx}, are precisely the tensor units of the tensor products \(\otimes_{\cG^2,\textnormal{v}}\) and \(\otimes_{\cG^2,\textnormal{h}}\) in the  respective monoidal categories of \(\cG^2\)-graded vector spaces.

\hidefromtoc
\paragraph{Representations of arrow groupoids.}
\showintoc
The representations of the arrow groupoid \(\cG^2\) with its vertical multiplication are naturally \(\cG\)-graded vector spaces. However, the natural tensor product as \(\cG^2\)-representations would be the one viewing the arrows of \(\cG\) merely as objects of \(\cG^2\), not the one following the arrows. This can now be fixed by potentially passing to appropriate subgroupoids, using the additional horizontal concatenation. 

Roughly speaking, we want to introduce a new coproduct through the assignment 
\be
    \alpha \mapsto \sum_{\alpha = \alpha_2 \circ_{\textnormal{h}} \alpha_1} \alpha_1 \otimes_{\cG^2,\textnormal{h}} \alpha_2.
\ee
However, this might fail to be an algebra homomorphism, since in a horizontal decomposition of a square the middle vertical arrow is arbitrary and this can lead to an overcounting of terms. 

To rectify this, we can consider any double subgroupoid \(\mathcal{D} \subseteq \cG^2\) which is vacant in the sense of \cite{andruskiewitsch_natale_double}.
More precisely, let \(\mathcal{D}\) be a groupoid with the same objects as \(\cG^2\) and such that \(\textnormal{Ar}(\calD) \subseteq \textnormal{Ar}(\cG^2)\) is a set of squares which contains all the squares \(1_f\) and \(f_x\) from \eqref{eq:1f_fx}, is closed under \(\circ_{\textnormal{v}}\), \(\circ_{\textnormal{h}}\), and the corresponding inversions, and has the property that for all \(h,v \in \textnormal{Ar}(\cG)\) with \(s(h) = s(v)\) there is exactly one square in \(\calD\) with upper edge \(h\) and left edge \(v\).
In spin chain terms, vacancy means that the action of a generator on a
site is fixed once we know which letter sits there (the upper edge) and
how the gauge index to its left has been changed (the left edge). 

On the subalgebra \(\C\calD \subseteq \C\cG^2\) we define the coproduct
\begin{equation}
    \Delta_\calD(\alpha) = \sum_{\substack{\alpha = \alpha_2 \circ_{\textnormal{h}} \alpha_1\\ \alpha_1,\alpha_2 \in \textnormal{Ar}(\calD)}} {\alpha_1} \otimes_{\cG^2,\textnormal{h}} {\alpha_2}\,,\qquad \alpha \in \textnormal{Ar}(\calD).
\end{equation}
By vacancy, the summands are in bijection with the factorizations \(h = h''h'\) of the upper edge \(h\) of \(\alpha\).
This coproduct naturally acts on groupoid-graded tensor products \(M \otimes_\cG N\) for two \(\C\mathcal{D}\)-modules \(M\) and \(N\), which we note are automatically \(\cG\)-graded, since \(\C^{\cG} \cong \C_{\cG^2,\textnormal{v}} \subseteq \C\mathcal{D}\). Indeed, writing \(s_{\textnormal{v}}(\alpha) \in \textnormal{Ar}(\cG)\) for the upper edge of \(\alpha\),
\begin{equation}
    ({\alpha} \otimes_{\cG^2,\textnormal{h}} {\alpha'})(v\otimes_\cG w) = \begin{cases}
        {\alpha}v \otimes_\cG {\alpha'}w, & \textnormal{if } v \in M_{s_{\textnormal{v}}(\alpha)} \textnormal{ and } w \in N_{s_{\textnormal{v}}(\alpha')},\\ 0, & \textnormal{otherwise}
    \end{cases}
\end{equation}
is well-defined for homogeneous \(v,w\) and both sides have the same arrow grading.

We still have 
\begin{equation}
    \begin{split}\Delta_\calD(\alpha)\Delta_\calD(\beta) &= \sum_{\substack{\alpha = \alpha_2 \circ_{\textnormal{h}} \alpha_1\\ \alpha_1,\alpha_2 \in \textnormal{Ar}(\calD)}}\sum_{\substack{\beta = \beta_2 \circ_{\textnormal{h}} \beta_1\\ \beta_1,\beta_2 \in \textnormal{Ar}(\calD)}} (\alpha_1 \circ_{\textnormal{v}} \beta_1) \otimes_{\cG^2,\textnormal{h}} (\alpha_2 \circ_{\textnormal{v}} \beta_2) 
    \\&=\sum_{\substack{\alpha \circ_{\textnormal{v}}\beta = \omega_2 \circ_{\textnormal{h}} \omega_1\\ \omega_1,\omega_2 \in \textnormal{Ar}(\calD)}}{\omega_1} \otimes_{\cG^2,\textnormal{h}} {\omega_2} = \Delta_\calD(\alpha \circ_{\textnormal{v}} \beta)
    \end{split}
\end{equation}
using the compatibility \eqref{eq:hv_compatibility} and the fact that, by vacancy, every horizontal decomposition of \(\alpha \circ_{\textnormal{v}} \beta\) inside \(\calD\) arises from exactly one pair of decompositions of \(\alpha\) and \(\beta\) (all decompositions being taken inside \(\calD\)). Therefore, with respect to this coproduct, representations of \(\C\calD\) use the groupoid-graded tensor product, instead of the object graded one, as would be standard for a groupoid algebra. 
The \(\cG^2\)-graded Hopf algebras mimic this structure.

\hidefromtoc
\paragraph{\(\cG^2\)-graded bialgebras.}
\showintoc
We can now define the algebraic structure underlying the symmetry algebra, namely \(\cG^2\)-graded Hopf algebras in the sense of \cite{Anic2026May}. These are \(\cG^2\)-graded bialgebras that admit an antipode, where a \(\cG^2\)-graded bialgebra is to the groupoid-graded tensor product what an ordinary bialgebra is to the ordinary tensor product: the product, which uses the vertical composition of squares, is the composition of symmetry transformations, and the coproduct, which uses the horizontal composition, encodes how a symmetry transformation acts on a product of fields. Since the horizontal composition requires the squares to share a vertical edge, the action on a tensor factor depends on how the gauge index to its left has been changed. This will be the origin of the element \(\gamma\) in the coproduct \eqref{eq:BPZZ_coproduct} of \cite{bertle_pomoni_zhang_zoubos_hidden} in the explicit construction of \(\cG^2\)-graded Hopf algebras in Section \ref{sec:construction} below.

Formally, a \(\cG^2\)-graded bialgebra 
\be
    A = (A,\nabla,1,\Delta,\epsilon)
\ee
consists of a \(\cG^2\)-graded vector space \(A\) equipped with:
\begin{itemize}
    \item A vertical multiplication \(\nabla \colon A \otimes_{\cG^2,\textnormal{v}} A \to A\) and a unit \(1 \colon \C_{\cG^2,\mathrm{v}} \to A\) such that \((A,\nabla,1)\) is a unital associative graded algebra in the monoidal category \((\textnormal{Vect}_{\cG^2},\otimes_{\cG^2,\textnormal{v}})\).
    \item A horizontal comultiplication \(\Delta \colon A \to A \otimes_{\cG^2,\textnormal{h}} A\) and a counit \(\epsilon \colon A \to \C_{\cG^2,\mathrm{h}}\) such that \((A,\Delta,\epsilon)\) is a counital coassociative graded coalgebra in the monoidal category \((\textnormal{Vect}_{\cG^2},\otimes_{\cG^2,\textnormal{h}})\).
    \item \(\Delta(a)\Delta(b) = \Delta(ab)\) holds for all \(a,b \in A\), where on the LHS we use \eqref{eq:compatibility_of_horizontal_vertical_tensor_product} to define a vertical multiplication on \(A \otimes_{\cG^2,\textnormal{h}} A\) through the right-down arrow in the commutative diagram
    \be
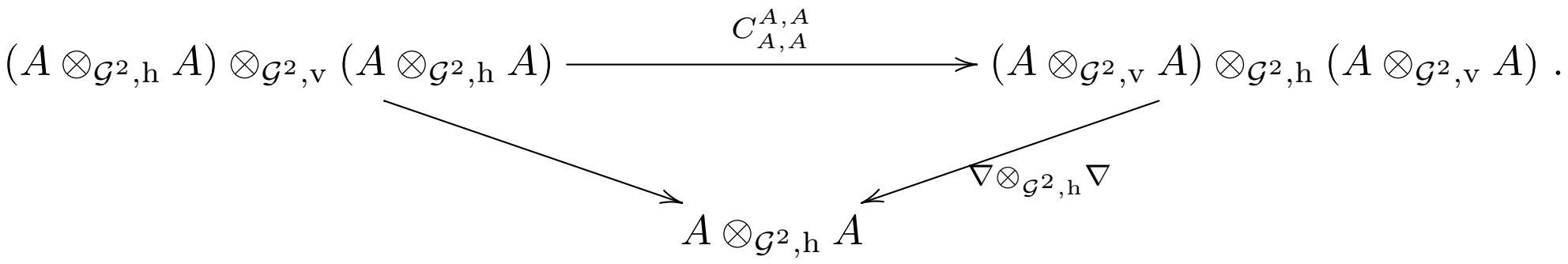
\label{eq:horizontal_tensor_multiplication}
        \xymatrix{(A \otimes_{\cG^2,\textnormal{h}} A) \otimes_{\cG^2,\textnormal{v}} (A \otimes_{\cG^2,\textnormal{h}} A) \ar[dr]\ar[rr]^-{C^{A,A}_{A,A}}&&  (A \otimes_{\cG^2,\textnormal{v}} A) \otimes_{\cG^2,\textnormal{h}} (A \otimes_{\cG^2,\textnormal{v}} A) \ar[ld]^-{\nabla \otimes_{\cG^2,\textnormal{h}} \nabla}\\
        &A \otimes_{\cG^2,\textnormal{h}} A&}.
    \ee
    More precisely, this means that \(\Delta(a)\Delta(b) = \Delta(ab)\) can be expressed as
    \be
        \Delta(\nabla(a\otimes_{\cG^2,\textnormal{v}}b)) = (\nabla \otimes_{\cG^2,\textnormal{h}} \nabla)\left(\textnormal{C}^{A,A}_{A,A}\left(\Delta(a) \otimes_{\cG^2,\textnormal{v}} \Delta(b)\right)\right)
    \ee
    or, equivalently, via the commutative diagram
    \be
        
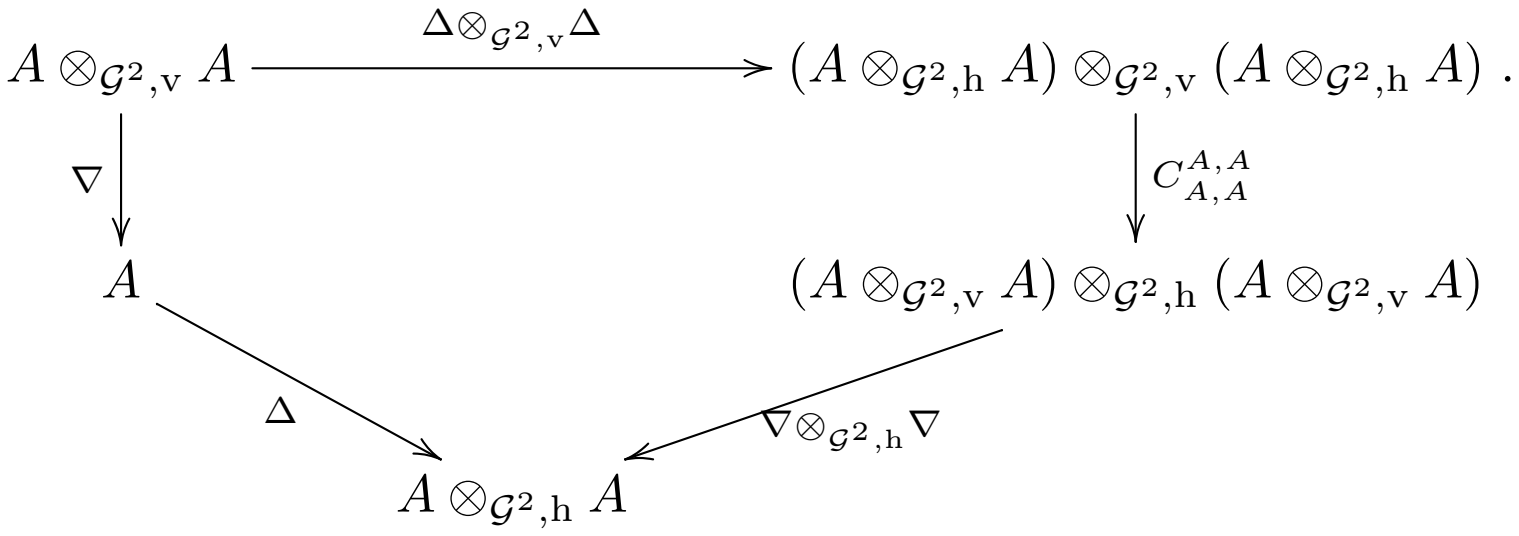
\xymatrix{A \otimes_{\cG^2,\textnormal{v}} A \ar[rr]^-{\Delta \otimes_{\cG^2,\textnormal{v}} \Delta}\ar[d]_-{\nabla}&& (A \otimes_{\cG^2,\textnormal{h}} A) \otimes_{\cG^2,\textnormal{v}} (A \otimes_{\cG^2,\textnormal{h}} A) \ar[d]^-{C^{A,A}_{A,A}} 
        \\A \ar[dr]_-{\Delta} && (A \otimes_{\cG^2,\textnormal{v}} A) \otimes_{\cG^2,\textnormal{h}} (A \otimes_{\cG^2,\textnormal{v}} A)\ar[dl]^-{\nabla  \otimes_{\cG^2,\textnormal{h}} \nabla}\\ & A \otimes_{\cG^2,\textnormal{h}} A &}.
    \ee
    \item \(\epsilon\) is an algebra homomorphism and \(1\) is a coalgebra homomorphism. Furthermore,
    \(\epsilon \circ 1 \colon \C_{\cG^2,\mathrm{v}} \longrightarrow \C_{\cG^2,\mathrm{h}}\) is the projection onto the subspace \(\C^{\textnormal{Ob}(\cG)} = \C_{\cG^2,\mathrm{h}} \cap \C_{\cG^2,\mathrm{v}}\).
\end{itemize}
If \(\cG\) is finite, we can understand \(A\) as a bialgebroid over \(\C^{\textnormal{Ob}(\cG)}\) in the sense of \cite{xu2001quantum} with source and target maps \(s,t \colon \C^{\textnormal{Ob}(\cG)} \to A\) given by
\be\label{eq:source_target_maps}
    &s(1_x) = \sum_{f \in \textnormal{Ar}(\cG), s(f) = x} 1_f,
    \\&t(1_x) = \sum_{f \in \textnormal{Ar}(\cG), t(f) = x} 1_f,
\ee  
where \(1_f\) is understood as the image of \(1_f \in \C_{\cG^2,\mathrm{v}}\) from \eqref{eq:1f_fx} under the unit map. 

\paragraph{Example: the \(R\)-symmetry algebroid of the \(\Z_2\)-quiver theory.}
In \cite{bertle_pomoni_zhang_zoubos_hidden}, the unbroken and broken generators of the XZ-sector are organized into an \emph{\(R\)-symmetry groupoid} or, at the infinitesimal level, an \emph{\(R\)-symmetry algebroid}, which acts on the path groupoid of the Example at the end of Section \ref{sec:groupoids}. For a single site, its objects are the four letters \(X_{1},X_{2},Z_1,Z_2\), and its arrows are generated by \(\gamma\) and by \(\sigma^\pm_{(i)},\sigma^3_{(i)}\) for \(i \in \{1,2\}\), where \(i\) is the first index of the letter on which the generator acts. For example, \(\sigma^-_{(1)}\) is an arrow from \(X_{1}\) to \(Z_1\). It is remarked in \cite{bertle_pomoni_zhang_zoubos_hidden} that the arrows of the path groupoid are the objects of the \(R\)-symmetry groupoid, and that the vertical and horizontal compositions of the two seem to form a double category. In the language of this section, this structure is the arrow groupoid \(\cG^2\) of \(\cG = \Z_2 \ltimes \{1,2\}\) together with its two compositions \(\circ_{\textnormal{v}}\) and \(\circ_{\textnormal{h}}\).

Since \(\cG\) has exactly one arrow between any two objects, a square in \(\cG^2\) is determined by its four corners. Hence we draw a square by the gauge indices at its corners, colored blue for \(1\) and pink for \(2\) as in Figure \ref{fig:quiver}, and label it by the corresponding generator. A generator acting on a letter is assigned the square whose upper edge is the degree of the letter and whose lower edge is the degree of the result. For example, on \(X_{1}\) we have
\be\label{eq:BPZZ_squares}
    \sigma^-_{(1)}\colon \raisebox{-0.5\height}{\scalebox{0.6}{\sq{1}{2}{1}{1}{\sigma^-}}}\,,\qquad
    \sigma^3_{(1)}\colon\ \raisebox{-0.5\height}{\scalebox{0.6}{\sq{1}{2}{1}{2}{\sigma^3}}}\,,\qquad
    \gamma\colon\ \raisebox{-0.5\height}{\scalebox{0.6}{\sq{1}{2}{2}{1}{\gamma}}}\,,
\ee
since \(\sigma^-(X_{1}) = Z_1\), \(\sigma^3(X_{1}) = X_{1}\) and \(\gamma(X_{1}) = X_{2}\). The left and right edges record how the first and the second gauge index are changed. Hence the broken generators, which preserve the first index and flip the second, have a trivial left edge and a non-trivial right edge, while \(\gamma\) flips both indices and the unbroken generators flip neither. This corresponds to the \((\Z_2 \times \Z_2)\)-grading \(|\sigma^\pm| = (e,\gamma)\), \(|\sigma^3| = (e,e)\), \(|\gamma| = (\gamma,\gamma)\) which we will use in Section \ref{sec:R_symmetry_algebra}.

Both compositions of \(\cG^2\) have a meaning in \cite{bertle_pomoni_zhang_zoubos_hidden}. The vertical composition is the composition of symmetry transformations acting on the same letter. It is only defined if the lower edge of the first square is the upper edge of the second one, which is the statement of \cite{bertle_pomoni_zhang_zoubos_hidden} that generators of different gauge sectors cannot be composed. For example, both sides of the relation \(\gamma \circ \sigma^-_{(1)} = \sigma^-_{(2)} \circ \gamma\) of \cite{bertle_pomoni_zhang_zoubos_hidden} map \(X_{1}\) to \(Z_2\) and have the same degree,
\be
    \raisebox{-0.5\height}{\scalebox{0.6}{\sq{1}{1}{2}{2}{\gamma}}} \circ_{\textnormal{v}} \raisebox{-0.5\height}{\scalebox{0.6}{\sq{1}{2}{1}{1}{\sigma^-}}}
    = \raisebox{-0.5\height}{\scalebox{0.6}{\sq{1}{2}{2}{2}{}}}
    = \raisebox{-0.5\height}{\scalebox{0.6}{\sq{2}{1}{2}{2}{\sigma^-}}} \circ_{\textnormal{v}} \raisebox{-0.5\height}{\scalebox{0.6}{\sq{1}{2}{2}{1}{\gamma}}}\,,
\ee
so that the relation is homogeneous. The horizontal composition describes the action on words, and it explains the appearance of \(\gamma\) in the coproduct \eqref{eq:BPZZ_coproduct}. Indeed, on the word \(X_{1}X_{2}\) we have
\be
    \sigma^-(X_{1}X_{2}) = X_{1}\,\sigma^-(X_{2}) + \sigma^-(X_{1})\,\gamma(X_{2}) = X_{1}Z_2 + Z_1X_{1}\,,
\ee
in agreement with \cite{bertle_pomoni_zhang_zoubos_hidden}. The square of \(\sigma^-\) acting on \(X_{1}\) has the non-trivial right edge \(2 \to 1\), so the square acting on the next letter must have the same left edge, and for a letter on which no generator acts this is the square of \(\gamma\). Hence both terms lie in the same degree,
\be
    \raisebox{-0.5\height}{\scalebox{0.6}{\sq{2}{1}{2}{2}{\sigma^-}}} \circ_{\textnormal{h}} \raisebox{-0.5\height}{\scalebox{0.6}{\sq{1}{2}{1}{2}{1}}}
    = \raisebox{-0.5\height}{\scalebox{0.6}{\sq{1}{1}{1}{2}{}}}
    = \raisebox{-0.5\height}{\scalebox{0.6}{\sq{2}{1}{1}{2}{\gamma}}} \circ_{\textnormal{h}} \raisebox{-0.5\height}{\scalebox{0.6}{\sq{1}{2}{1}{1}{\sigma^-}}}\,,
\ee
which is the degree of \(\sigma^-\) acting on a word of degree \((11)\). Note that, as for the path groupoid, the arrows of the \(R\)-symmetry groupoid are not invertible, since e.g.\ \(\sigma^+(X_{1}) = 0\). The precise statement is that the generators span an algebra graded by \(\cG^2\), namely the \(\cG^2\)-graded Hopf algebra \(R_{\kappa = 1}\) of Section \ref{sec:R_symmetry_algebra}, whose product uses the vertical and whose coproduct uses the horizontal composition.

\hidefromtoc
\paragraph{\(\cG^2\)-graded Hopf algebras.}
\showintoc
A \(\cG^2\)-graded bialgebra \(A = (A,\nabla,1,\Delta,\epsilon)\) is called a \(\cG^2\)-graded Hopf algebra if it admits an antipode \(S \colon A \to A\). That is, \(S\) is a bijective algebra anti-homomorphism such that for an element \(a \in A\) of degree \(\alpha \in \textnormal{Ar}(\cG^2)\), \(S(a)\) is of degree \(\iota(\alpha)\), for 
\begin{equation}
    \iota \left(\vcenter{\xymatrix{x_1 \ar[r]^{h_{1}}\ar[d]_{v_1}\ar@{}[dr]|{\alpha}& x_2 \ar[d]^{v_2}\\ y_1 \ar[r]_{h_2}& y_2}}\right) = \vcenter{\xymatrix{y_2 \ar[r]^{h_{2}^{-1}}\ar[d]_{v_2^{-1}}\ar@{}[dr]|{\iota(\alpha)}& y_1 \ar[d]^{v_1^{-1}}\\ x_2 \ar[r]_{h_1^{-1}}& x_1}},
\end{equation}
and one has that the diagram
\be\label{eq:antipode_diagram}
    \xymatrix{A \otimes_{\cG^2,\textnormal{h}} A \ar[rr]^{p (S \otimes 1) i} && A\otimes_{\cG^2,\textnormal{v}} A \ar[d]^{\nabla}\\ A \ar[u]^{\Delta} \ar[d]_{\epsilon} && A \\ \C_{\cG^2,\mathrm{h}} \ar[dr]_{\pi_s}&& \C_{\cG^2,\mathrm{v}}\ar[u]_{1}\\ &\C^{\textnormal{Ob}(\cG)}\ar[ur]_{t}}
\ee
as well as the diagram obtained from it by replacing \((p(S \otimes 1)i,\pi_s,t)\) with \((p(1\otimes S)i,\pi_t,s)\) commute. Here, we utilized the following objects and notations:
\begin{itemize}
    \item The tensor units \(\C_{\cG^2,\mathrm{v}},\C_{\cG^2,\mathrm{h}}\) of \(\vot\) and \(\hot\) respectively, and the space of functions \(\C^{\textnormal{Ob}(\cG)} = \bigoplus_{x \in \textnormal{Ob}(\cG)} \C 1_x\) on \(\textnormal{Ob}(\cG)\);
    \item The canonical injection and projection 
    \be
    A \otimes_{\cG^2,\textnormal{h}} A \stackrel{i}\longrightarrow A \otimes A \stackrel{p}\longrightarrow A \vot A
    \ee
    into and from the usual non-graded tensor product \(\otimes\);
    \item The projection maps \(\pi_s,\pi_t \colon \C_{\cG^2,\mathrm{h}} \to \C^{\textnormal{Ob}(\cG)}\) which are defined on the basis \eqref{eq:1f_fx} by \(\pi_s(f_x) = 1_{s(f)}\) and \(\pi_t(f_x) = 1_{t(f)}\).
\end{itemize}
Explicitly, the two conditions read
\be\label{eq:antipode_axiom}
    &\nabla\, p (S \otimes \id) i\, \Delta = 1 \circ t \circ \pi_s \circ \epsilon,
    &&\nabla\, p (\id \otimes S) i\, \Delta = 1 \circ s \circ \pi_t \circ \epsilon.
\ee
This notion of antipode can be understood as applying the antipode axiom only on appropriately graded elements, where a comparison is reasonable. 

In the physics context, the antipode is what allows the
symmetry to act on conjugate fields, i.e.\ on dual representations. It
plays no role for the Hamiltonian below.

\hidefromtoc
\paragraph{Twisting \(\cG^2\)-graded Hopf algebras and \(\cG^2\)-graded quasi-Hopf algebras.}
\showintoc
The theory of twisting Hopf algebras and quasi-Hopf algebras from \cite{drinfeld_quasi_hopf} can be naturally extended to \(\cG^2\)-graded Hopf algebras. We can essentially simply utilize the theory of dynamical twists from \cite{xu2001quantum} by understanding our \(\cG^2\)-graded Hopf algebras as Hopf algebroids over \(\C^{\textnormal{Ob}(\cG)}\) and dropping the cocycle condition for these twists.

More precisely, if \(A\) is a \(\cG^2\)-graded Hopf algebra for a groupoid \(\cG\), we consider a horizontal tensor 
\be
    T \in A \otimes_{\cG^2,\textnormal{h}} A
\ee
that is normalized by the counit as \((\epsilon \hot \id)T = 1 = (\id \hot \epsilon)T\).
Using the multiplication on \(A \otimes_{\cG^2,\textnormal{h}} A\) from \eqref{eq:horizontal_tensor_multiplication}, and assuming that \(T\) is invertible with respect to said multiplication, we can consider 
\be
    \Delta_T(a) \coloneqq T \Delta(a) T^{-1}
\ee
for all \(a \in A\). This defines a new map
\be
    \Delta_T \colon A \to A \otimes_{\cG^2,\textnormal{h}} A
\ee
satisfying \(\Delta_T(ab) = \Delta_T(a) \Delta_T(b)\) for all \(a, b \in A\). Since \(T\) was normalized by the counit, the old counit \(\epsilon\) of \(A\) still satisfies \((\epsilon \hot \id)\Delta_T = \id = (\id \hot \epsilon)\Delta_T\).

In general, this new coproduct will not be coassociative, but it will satisfy 
\be
    \Phi(\Delta_T \otimes_{\cG^2,\textnormal{h}} \id)\Delta_T(a)\Phi^{-1} =  (\id \hot \Delta_T)\Delta_T(a)
\ee
for 
\be
    \Phi = T^{(23)}(\id \hot \Delta)(T)( T^{(12)}(\Delta \hot \id)(T))^{-1}.
\ee
Here, we make sense of multiplications in \(A \hot A \hot A\) similarly to \eqref{eq:horizontal_tensor_multiplication} using higher tensor product versions of \eqref{eq:compatibility_of_horizontal_vertical_tensor_product}. Using \(\Phi\), we can now identify arbitrary parenthesization of coproducts as well using further higher tensor versions of \eqref{eq:compatibility_of_horizontal_vertical_tensor_product} and \eqref{eq:horizontal_tensor_multiplication}.

Let us remark that now the antipode \(S\) of \(A\) still provides an antipode for the twisted coproduct in the quasi-Hopf sense, adapted to our \(\cG^2\)-graded setup. In particular, supplementing with the additional elements 
\be
    &\alpha \coloneqq \nabla (p (S \otimes \id) i)T 
    \\&
    \beta \coloneqq \nabla (p (\id \otimes S) i) T
\ee
then \((S,\alpha,\beta)\) is a antipode in the quasi-Hopf sense. However, we will not go into details here, since this will not be relevant for us.

\section{The \(R\)-symmetry algebra at the orbifold point}\label{ex:main_example}
In this section, we combine the two ingredients of Sections \ref{sec:sl2} and \ref{sec:background_groupoids}. We first specialize our discussion of groupoids to those which arise from orbifolds, namely action groupoids \(\Gamma \ltimes I\), since these turn out to have a lot of additional structure. In the \(\Z_2\) quiver theory one has for example that \(\Gamma = \Z_2\) is the group that exchanges the two gauge groups with indices \(I = \{1,2\}\). We then present a general construction which turns an ordinary Hopf algebra, equipped with a \((\Gamma \times \Gamma)\)-grading that records how its generators change the source and target gauge indices, into a \((\Gamma \ltimes I)^2\)-graded Hopf algebra. Applied to \(U(\fsl)\), this construction yields the symmetry algebra of \cite{bertle_pomoni_zhang_zoubos_hidden} at the orbifold point, including its coproduct on spin chains of arbitrary length.

\subsection{Action groupoids}
If a group \(\Gamma\) acts on a set \(I\) via \(\Gamma \times I \longrightarrow I\), we can form the action groupoid \(\Gamma \ltimes I\) whose objects are \(I\) and arrows \(x \longrightarrow y\) are given by group elements \(g \in \Gamma\) such that \(g \cdot x = y\). 
Consequently, \(\textnormal{Ob}(\Gamma \ltimes I) = I\) and \(\textnormal{Ar}(\Gamma \ltimes I) = \Gamma \times I\) as sets, where the groupoid multiplication is given by
\be
    (g_2,x_2)(g_1,x_1) = (g_2g_1,x_1) 
\ee
for \(g_1,g_2 \in \Gamma\), \(x_1 \in I\), and \(x_2 = g_1 x_1\). In the following, we will simply write 
\begin{equation}\label{eq:notation_arrows_in_action_groupoid}
    g_x \coloneqq (g,x) \in \Gamma\times I = \textnormal{Ar}(\Gamma \ltimes I)    
\end{equation}
for the arrow associated to \(g \in \Gamma\) starting at \(x \in I\). If the source \(x\) of \(g_x\) is understood, e.g.\ if we depict it in a diagram, we drop the index so as not to overload the notation.

The action groupoid \(\Gamma \ltimes I\) inherits a \(\Gamma\)-action via 
\begin{equation}\label{eq:Gamma_action_on_action_groupoid}
    h\cdot g_x = (hgh^{-1})_{hx}\,,\qquad g,h \in \Gamma, x \in I,  
\end{equation}
or, as a diagram:
\begin{equation}\label{eq:Gaction_in_action_groupoid}
    h \cdot \left(\xymatrix{x \ar[r]^{g}&y}\right) = \xymatrix{hx \ar[r]^{hgh^{-1}}&hy}.
\end{equation}
Furthermore, there is a natural degree map
\begin{equation}\label{eq:definition_degree_map_action_groupoid}
    |\cdot| \colon \textnormal{Ar}(\Gamma \ltimes I) \longrightarrow \Gamma \,,\qquad g_x \longmapsto g,
\end{equation}
which is clearly a map of groupoids if we consider \(\Gamma\) to be a groupoid over a single point.

\hidefromtoc
\paragraph{Action groupoid-graded vector spaces.}
The vector spaces that are graded by an action groupoid \(\cG = \Gamma \ltimes I\) inherit significant additional structure: 

\begin{enumerate}
    \item We have a forgetful functor 
    \begin{equation}\label{eq:action_groupoid_graded_to_group_graded}
    (\cdot)_{\Gamma\textnormal{-gr}}\colon\Vect_\cG \longrightarrow \Vect_\Gamma\,,\qquad M = \bigoplus_{g_x \in \textnormal{Ar}(\cG)} M_{g_x} \longmapsto M_{\Gamma\textnormal{-gr}} = \bigoplus_{g \in \Gamma} \left(\bigoplus_{x \in I} M_{g_x}\right).
    \end{equation}
    As a consequence, we have a group degree function \(|\cdot|\) on the set of homogeneous elements of any \(\cG\)-graded vector space. Furthermore, this induces a \(\Gamma\)-grading 
    \begin{equation}\label{eq:category_group_grading}
        \Vect_{\cG} = \bigoplus_{g \in \Gamma}\Vect_{\cG,g}
    \end{equation}
    of the whole category into the homogeneous spaces graded by a single group element.

    \item The \(\Gamma\)-action on \(\cG\) induces a \(\Gamma\)-action on \(\Vect_\cG\) by regrading:
    \begin{equation}\label{eq:group_action_category}
    (h\cdot M)_{g_x} = M_{h^{-1}\cdot g_x}\,,\qquad M = \bigoplus_{g_x \in \textnormal{Ar}(\cG)} M_{g_x}, 
    \end{equation}
    which we can think of as the push-forward action induced by the action of \(h \in \Gamma\) from \eqref{eq:Gamma_action_on_action_groupoid} on \(\cG\). 
    In particular, note that
    \begin{equation}
        \Vect_{\cG,g} \stackrel{h\cdot}\longrightarrow \Vect_{\cG,h gh^{-1}}  
    \end{equation}
    holds for all \(g,h \in \Gamma\). 
    
    \item The \(\Gamma\)-action is monoidal, i.e.\
    \begin{equation}
        h\cdot (M \otimes_{\cG} N) = (h\cdot M) \otimes_{\cG} (h\cdot N)
    \end{equation}
    holds for all \(M,N \in \Vect_\cG\) and \(h \in \Gamma\).
\end{enumerate}
In particular, we can deduce that \(\Vect_\cG\) is a \(\Gamma\)-crossed tensor category in the sense of \cite{Galindo2024Sep}.

An important role will be played by the category
\begin{equation}
    \Vect_{\cG/\Gamma} \coloneqq \{(M,\{\phi_h\}_{h \in \Gamma}) \mid M \in \Vect_\cG, \phi_h \colon h\cdot M \stackrel{\cong}{\longrightarrow} M, \phi_{gh} = \phi_g \circ (g\cdot \phi_h) \}
\end{equation}
of \(\Gamma\)-equivariant \(\cG\)-graded vector spaces, i.e.\ those that come equipped with identifications of \(g\)- and \((h \cdot g)\)-degrees. For such an \((M,\{\phi_h\}_{h \in \Gamma})\) and elements \(v \in M_g\) and \(h \in \Gamma\), we write \(h(v) = \phi_h(v) \in M_{h\cdot g}\) for the image of \(v\) under this equivariantization.

For the quiver gauge theory we are interested in, such an equivariant structure is the statement that the
two nodes carry the same field content, i.e.\ \(\gamma\) maps \(X_{1}\) to
\(X_{2}\) and \(Z_1\) to \(Z_2\).

\paragraph{Symmetric structure.}\label{sec:symmetric_structure}
Let \(\Gamma\) be an abelian group acting on a set \(I\) and \(\cG = \Gamma \ltimes I\). Then \(\Vect_{\cG/\Gamma}\) is a symmetric monoidal category with respect to the maps
    \begin{equation}
        \beta_{M,N} \colon M \otimes_\cG N \longrightarrow N \otimes_\cG M
    \end{equation}
    for any \(M,N \in \Vect_{\cG/\Gamma}\), which are defined by 
    \begin{equation}\label{eq:symmetric_structure}
        \beta_{M,N}(v \otimes_\cG w) = |v|^{-1}(w) \otimes_\cG |w|(v)
    \end{equation}
    for any homogeneous \(v\in M\) and \(w \in N\).
    Physically, \(\beta\) is the permutation of two neighbouring fields. For instance, One
    cannot simply swap \(X_{1}Z_2\) into \(Z_2X_{1}\), which is not
    admissible. Instead the gauge indices have to be relabelled, giving
    \(Z_1X_{1}\). At the orbifold point the two-site Hamiltonian is simply
    \(1 - \beta\).
    
    To make sense of this, first note that, if \(s(v) = x\), we have
    \begin{equation}
        \xymatrix{x \ar[r]^-{v} &|v|x \ar[r]^-{w}& |w||v|x}
    \end{equation}
    and consequently
    \begin{equation}
        \xymatrix{x = |v|^{-1}|v|x \ar[rr]^-{|v|^{-1}(w)} &&|v|^{-1}|w||v|x = |w|x \ar[rr]^-{|w|(v)}&& |w||v|x}.
    \end{equation}
    Therefore, \(v \otimes_\cG w\) and \(\beta_{M,N}(v\otimes_\cG w)\) have the same degree.

    Now for the hexagon identity, note that 
    \begin{equation}
        v_1 \otimes_\cG v_2 \otimes_\cG v_3 \longmapsto |v_1|^{-1}(v_2) \otimes_\cG |v_1|^{-1}(v_3) \otimes_\cG |v_2||v_3|(v_1) 
    \end{equation}
    arises through both possible paths \(M_1 \otimes_\cG M_2 \otimes_\cG M_3 \longrightarrow M_2 \otimes_\cG M_3 \otimes_\cG M_1\) for any \(M_1,M_2,M_3 \in \textnormal{Vect}_{\cG/\Gamma}\). Similarly, one proves that the two paths that identify \(M_1 \otimes_\cG M_2 \otimes_\cG M_3 \longrightarrow M_3 \otimes_\cG M_1 \otimes_\cG M_2\) coincide. 

    Finally, we have that 
    \begin{equation}
        \begin{split}
             \beta_{N,M}(\beta_{M,N}(v\otimes_\cG w)) &= \beta_{N,M}(|v|^{-1}(w) \otimes_\cG |w|(v))
             \\&= |w|^{-1}(|w|(v)) \otimes_\cG |v|(|v|^{-1}(w)) = v \otimes_\cG w,
        \end{split} 
    \end{equation}
    since the group action by conjugation does not change the degree of an arrow by virtue of the commutativity of \(\Gamma\).

We can also ``trivialize'' the braiding by passing into a source graded picture. Namely, if we write
\begin{equation}
    M \otimes_{\cG,s} N \coloneqq \bigoplus_{x \in I}\left(\bigoplus_{g,h \in \Gamma}M_{g_x} \otimes (g^{-1}\cdot N)_{h_{x}} \right)
\end{equation}
for the source oriented object graded tensor product, the braiding looks trivial: 
\begin{equation}
    M \otimes_{\cG,s} N \longrightarrow N \otimes_{\cG,s} M\,,\qquad v \otimes_{\cG,s} w = v \otimes_\cG |v|(w) \longmapsto w \otimes_{\cG} |w|(v) = w \otimes_{\cG,s} v,
\end{equation}
where \(v, w\) are graded by arrows starting at the same source.

Let us also note that this braiding is in fact ``dynamical'': while on a triple tensor product \(M_1 \otimes_{\cG} M_2 \otimes_{\cG} M_3\) in \(\textnormal{Vect}_{\cG/\Gamma}\) the expressions \(\beta^{(12)}\) and \(\beta^{(23)}\) are unambiguous since \(\beta\) preserves source and target, the expression \(\beta^{(13)}\) needs extra care. Indeed, one has to put
    \begin{equation}
        \beta^{(13)}(v_1 \otimes_\cG v_2 \otimes_\cG v_3) = (|v_1||v_2|)^{-1}(v_3) \otimes_\cG |v_3||v_1|^{-1}(v_2) \otimes_\cG |v_2||v_3|(v_1)    
    \end{equation}
    for homogeneous \(v_1 \in M_1,v_2 \in M_2,v_3 \in M_3\) in order to obtain a well-defined element of the triple tensor product \(M_3 \otimes_{\cG} M_2 \otimes_{\cG} M_1\). This is also the common value of \(\beta^{(12)}\beta^{(23)}\beta^{(12)}\) and \(\beta^{(23)}\beta^{(12)}\beta^{(23)}\).

\paragraph{Functorial construction of \((\Gamma \ltimes I)\)-graded vector spaces.}
For a group \(\Gamma\) acting on a finite set \(I\), we can construct objects of \(\textnormal{Vect}_{\cG}\) for \(\cG = \Gamma \ltimes I\) from \(\Gamma\)-graded vector spaces, i.e.\ objects of \(\textnormal{Vect}_\Gamma\). Indeed, to a \(\Gamma\)-graded vector space \(M= \bigoplus_{g \in \Gamma} M_g\) we simply associate
\begin{equation}
    M_I \coloneqq \bigoplus_{g_x \in \textnormal{Ar}(\cG)} M_{g} = \bigoplus_{x \in I}\bigoplus_{g \in \Gamma} M_g.
\end{equation}
This defines a functor
\(\textnormal{Vect}_{\Gamma} \longrightarrow \textnormal{Vect}_{\cG}\) which is left-adjoint to the forgetful functor 
\(\textnormal{Vect}_{\cG} \longrightarrow \textnormal{Vect}_\Gamma\), \(N \mapsto N_{\Gamma\textnormal{-gr}}\), from \eqref{eq:action_groupoid_graded_to_group_graded}:
\begin{equation}
    \begin{split}
        \textnormal{Hom}_{\textnormal{Vect}_{\cG}}(M_I,N) &= \prod_{g_x \in \textnormal{Ar}(\cG)} \textnormal{Hom}(M_g,N_{g_x}) = \prod_{g \in \Gamma}\bigoplus_{x \in I}\textnormal{Hom}(M_{g},N_{g_x})
        \\&=\textnormal{Hom}_{\textnormal{Vect}_{\Gamma}}(M,N_{\Gamma\textnormal{-gr}}).
    \end{split} 
\end{equation}
Observe that we used the finiteness of \(I\) here to avoid infinite products in \(I\).

If \(\Gamma\) is additionally abelian, \(M_I\) is naturally \(\Gamma\)-equivariant: for any \(g,h \in \Gamma\) and \(x \in I\), we have \(h \cdot g_x = g_{hx}\) since \(\Gamma\) is abelian, so \(M_{g_x} = M_g = M_{h\cdot g_x}\) by definition and we can take \(\phi_{h} \colon M_{g_x} \to M_{h \cdot g_x}\) to be the identity. Therefore, the above functor enhances to a functor 
\begin{equation}\label{eq:functor_construction_groupoid_graded}
    (\cdot)_I\colon \Vect_\Gamma \longrightarrow \Vect_{\cG/\Gamma}.
\end{equation}
Let us further note that for the tensor product \(M \otimes_\Gamma N\) of \(M,N \in \Vect_\Gamma\) and a fixed \(g \in \Gamma\), we have that
\begin{equation}
    \begin{split}
        ((M \otimes_\Gamma N)_g)_I &= \bigoplus_{x \in I}\bigoplus_{g = g_2g_1} (M_{g_1} \otimes N_{g_2}) 
        \\&= \bigoplus_{x \in I}\bigoplus_{g = g_2g_1}(M_{I,g_{1,x}} \otimes N_{I,g_{2,g_1x}}) \\&= \bigoplus_{x \in I} (M_I \otimes_{\cG} N_I)_{g_x}   
    \end{split} 
\end{equation}
holds. So the functor \eqref{eq:functor_construction_groupoid_graded} is actually monoidal.

Furthermore, the functor \eqref{eq:functor_construction_groupoid_graded} is clearly exact and faithful. Moreover, if \(\Gamma\) acts transitively on \(I\), it maps simple objects to simple objects. Indeed, a subobject of \(M_I\) in \(\Vect_{\cG/\Gamma}\) is of the form \(\bigoplus_{x \in I} N_x\) for some \(\Gamma\)-graded subspaces \(N_x \subseteq M\). Now equivariance together with transitivity forces \(N_x\) to be independent of \(x \in I\). The same argument applies to the modules over the algebras constructed in Section \ref{sec:construction} below.

For a graded vector space of the form \(M_I\), we have several nice simplifications of the given datum. For instance, for a vector \(m \in M_g\), one has a uniquely given \(m_x \in M_{g_x}\).
Therefore, knowing the \(\Gamma\)-degree of vectors in \(M\), we can give a vector in \(M_I\) by only adding the source datum. In order to clarify arguments through diagrams, we will also use the notation
\begin{equation}
    m_{x} = \left(x \stackrel{m}\longrightarrow |m|x\right),  
\end{equation}
i.e.\ we drop the index for \(m\) since the grading is clear from the arrow.

\paragraph{Arrow groupoid of an action groupoid.}
\showintoc
Let us consider again a group \(\Gamma\) that acts on a set \(I\) and let \(\cG = \Gamma \ltimes I\). 
Then the arrow groupoid \(\cG^2\) for both its vertical and its horizontal concatenation is an action groupoid of the form 
\begin{equation}\label{eq:arrow_action_groupoid_is_action}
    \cG^2 \cong (\Gamma \times \Gamma) \ltimes \textnormal{Ar}(\Gamma \ltimes I) 
\end{equation}
where the \((\Gamma \times \Gamma)\)-action on \(\textnormal{Ar}(\Gamma \ltimes I) = \Gamma \times I\), which we also read as left-right action, is defined by
\begin{equation}
(v_1,v_2) \cdot \left(\xymatrix{x \ar[r]^{f}&  y}\right) \coloneqq v_1\left(\xymatrix{x \ar[r]^{f}&  y}\right)v_2  \coloneqq \xymatrix{v_1 x \ar[r]^{v_2fv_1^{-1}}& v_2 y}.
\end{equation}
In the vertical reading, this induces a vertical \((\Gamma \times \Gamma)\)-action on \(\cG^2\), given by 
\begin{equation}
    \begin{split}
        &(v_1',v_2') \cdot_{\textnormal{v}} \left(\vcenter{{\xymatrix{x_1 \ar[d]_{v_1}\ar[r]^{h_1}\ar@{}[dr]|\alpha & x_2\ar[d]^{v_2}\\ y_1 \ar[r]_{h_2}& y_2}}}\right) = v_1'\cdot_{\textnormal{v}}\left(\vcenter{{\xymatrix{x_1 \ar[d]_{v_1}\ar[r]^{h_1}\ar@{}[dr]|\alpha & x_2\ar[d]^{v_2}\\ y_1 \ar[r]_{h_2}& y_2}}}\right)\cdot_{\textnormal{v}} v_2'
         \\&= \vcenter{{\xymatrix{v_1' x_1 \ar[d]_{v_1'v_1v_1^{\prime,-1}}\ar[rr]^{v_2'h_1v_1^{\prime,-1}} \ar@{}[drr]|{v_1'\cdot_{\textnormal{v}}\alpha \cdot_{\textnormal{v}} v_2'}&& v_2' x_2\ar[d]^{v_2'v_2v_2^{\prime,-1}}\\ v_1'y_1 \ar[rr]_{v_2'h_2v_1^{\prime,-1}}&& v_2'y_2}}}. 
    \end{split}
\end{equation}
In the horizontal reading, we obtain a second, horizontal action:
\begin{equation}
    \begin{split}
        &(h_1',h_2') \cdot_{\textnormal{h}} \left(\vcenter{{\xymatrix{x_1 \ar[d]_{v_1}\ar[r]^{h_1}\ar@{}[dr]|\alpha & x_2\ar[d]^{v_2}\\ y_1 \ar[r]_{h_2}& y_2}}}\right) = h_1'\cdot_{\textnormal{h}}\left(\vcenter{{\xymatrix{x_1 \ar[d]_{v_1}\ar[r]^{h_1}\ar@{}[dr]|\alpha & x_2\ar[d]^{v_2}\\ y_1 \ar[r]_{h_2}& y_2}}}\right)\cdot_{\textnormal{h}} h_2'
         \\&= \vcenter{{\xymatrix{h_1' x_1 \ar[d]_{h_2'v_1h_1^{\prime,-1}}\ar[rr]^{h_1'h_1h_1^{\prime,-1}} \ar@{}[drr]|{h_1'\cdot_{\textnormal{h}}\alpha\cdot_{\textnormal{h}} h_2'}&& h_1' x_2\ar[d]^{h_2'v_2h_1^{\prime,-1}}\\ h_2'y_1 \ar[rr]_{h_2'h_2h_2^{\prime,-1}}&& h_2'y_2}}} .
    \end{split}
\end{equation}

Note that for a \((\Gamma \times \Gamma)\)-graded vector space \(M\), we now obtain a \(\cG^2\)-graded vector space \(M_\cG\). In this space, we use the notation
\begin{equation}
    m_{h_{x}} = \vcenter{\xymatrix{x \ar[r]^{h}\ar[d]_{v} \ar@{}[dr]|{m} &x'\ar[d]^{v'}\\y \ar[r]_{h'}& y'}}
\end{equation}
for the element with source \(h_{x} = (h,x) \in \Gamma \times I = \textnormal{Ar}(\cG)\) associated to \(m \in M\) with grade \(|m| = (v,v')\). In particular, since the grade is implicitly given by the square, we do not repeat the index of \(m\) inside the commutative square.

\subsection{Constructing \((\Gamma\ltimes I)^2\)-graded Hopf algebras}\label{sec:construction}
This subsection contains the main general construction of the paper. Namely, for an abelian group \(\Gamma\) acting on a finite set \(I\) and a \((\Gamma \times \Gamma)\)-graded Hopf algebra \(A\), we construct a \((\Gamma \ltimes I)^2\)-graded Hopf algebra \(A_{\cG/\Gamma}\).
In physical terms, the input \(A\) is the symmetry algebra before orbifolding, the input \(\Gamma\) is the orbifold group, and the input \(I\) is the set of gauge indices. The \((\Gamma \times \Gamma)\)-grading contains the information on how each generator changes the two gauge indices of a field, namely a generator of degree \((g_1,g_2) \in \Gamma \times \Gamma\) changes the first index by \(g_1\) and the second one by \(g_2\). The output \(A_{\cG/\Gamma}\) contains one copy of each generator for each arrow in \(\cG\), together with the group \(\Gamma\) itself, and its coproduct inserts precisely those elements of \(\Gamma\) which are needed in order to keep the gauge indices of neighboring fields contracted.

Now into more detail, let us write \(\cG = \Gamma \ltimes I\) for the action groupoid associated to the abelian group \(\Gamma\) acting on a finite set \(I\). 
Recall that for the \((\Gamma \times \Gamma)\)-graded Hopf algebra 
\be
    A = (A,\nabla,1,\Delta,\epsilon,S),
\ee
one in particular has that 
\begin{itemize}
    \item \(|a_1a_2| = |a_1||a_2|\) and \(|a_{(1)}||a_{(2)}| = |a|\) holds for all homogeneous \(a,a_1,a_2 \in A\), where we wrote \(\Delta(a) = \sum_{(a)} a_{(1)} \otimes a_{(2)}\);
    \item \(|1| = (e,e)\) and \(\epsilon(a) = 0\) if \(a\) is homogeneous and not of degree \((e,e) \in \Gamma \times \Gamma\);
    \item The antipode is graded, i.e.\ \(|S(a)| = |a|\) holds for all homogeneous \(a \in A\).
\end{itemize}
Let us note that the construction given in this section could be generalized to non-trivial actions of a potentially non-abelian group on appropriately braided Hopf algebras; however, this will not be necessary for our purposes and we will stay in this simpler setup for the sake of clarity.

\hidefromtoc
\paragraph{The algebra structure.}
By virtue of \eqref{eq:arrow_action_groupoid_is_action},  \(\cG^2 = (\Gamma \times \Gamma) \ltimes \textnormal{Ar}(\cG)\). Therefore, we obtain a functor
\be
    (\cdot)_{\cG} \coloneqq (\cdot)_{\textnormal{Ar}(\cG)} \colon \textnormal{Vect}_{\Gamma \times \Gamma} \to \Vect_{\cG^2}
\ee
from \eqref{eq:functor_construction_groupoid_graded}. Now \(A_{\cG}\) is naturally a vertically graded associative algebra, since \((\cdot)_{\cG}\) is monoidal for \(\otimes_{\cG^2,\textnormal{v}}\). Furthermore, it is unital with the unit map
\be 
    1_{\cG/\Gamma} \colon \C_{\cG^2,\mathrm{v}} \longrightarrow A_{\cG}
\ee
defined by mapping \(1_f \in \C_{\cG^2,\mathrm{v}}\) for \(f \in \textnormal{Ar}(\cG)\) to the unit of the copy of \(A\) with source \(f\).

Consider \(\C \Gamma\) itself as a \((\Gamma\times \Gamma)\)-graded algebra with \(|g| = (g,g)\).
Then
\((\C \Gamma)_{\cG}\) acts on \(A_{\cG}\) by conjugation
\begin{equation}
    \vcenter{\xymatrix{vx_1 \ar[r]^{h_{1}}\ar[d]_{v^{-1}} \ar@{}[dr]|{v^{-1}}& vx_2 \ar[d]^{v^{-1}}
    \\x_1 \ar[r]|{h_1}\ar[d]_{v_1} \ar@{}[dr]|{a}& x_2 \ar[d]^{v_2}\\ y_1 \ar[r]|{h_2}\ar[d]_{v} \ar@{}[dr]|{v}& y_2 \ar[d]^{v}\\ vy_1 \ar[r]_{h_2} & vy_2}} = \vcenter{{\xymatrix{v x_1 \ar[d]_{v_1}\ar[r]^{h_1} \ar@{}[dr]|{a}&v x_2\ar[d]^{v_2}\\ vy_1 \ar[r]_{h_2}& vy_2}}}  
\end{equation}
and therefore, we obtain the unital \(\cG^2\)-graded associative algebra 
\begin{equation}
    A_{\cG/\Gamma} \coloneqq (\C \Gamma)_{\cG} \ltimes_{\cG^2,\textnormal{v}} A_{\cG}.
\end{equation}
Its unit is again denoted by \(1_{\cG/\Gamma}\).

\paragraph{Left and right coaction of \(\Gamma\).}
This associative algebra admits a natural left and right coaction
\be
    &\rho_{\textnormal{right}} \colon A_{\cG/\Gamma} \longrightarrow A_{\cG/\Gamma} \otimes_{\cG^2,\textnormal{h}} (\C \Gamma)_{\cG} 
    \\&\rho_{\textnormal{left}} \colon A_{\cG/\Gamma} \longrightarrow (\C \Gamma)_{\cG} \otimes_{\cG^2,\textnormal{h}} A_{\cG/\Gamma} 
\ee
defined by 
\begin{equation}
    \vcenter{\xymatrix{x_1 \ar[r]^{h_{1}}\ar[d]_{v_1}\ar@{}[dr]|{a}& x_2 \ar[d]^{v_2}\\ y_1 \ar[r]_{h_2}& y_2}} \stackrel{\rho_{\textnormal{right}}}\longmapsto\sum_{h_1''h_1' = h_1}\vcenter{\xymatrix{x_1 \ar[r]^{h_1'}\ar[d]_{v_1}\ar@{}[rd]|{a}& x \ar[d]|{v_2} \ar[r]^{h_1''}\ar@{}[rd]|{v_2}& x_2 \ar[d]^{v_2}\\y_1 \ar[r]_{h_2'} & y \ar[r]_{h_2''}& y_2}}
\end{equation}
and similarly 
\begin{equation}
    \vcenter{\xymatrix{x_1 \ar[r]^{h_{1}}\ar[d]_{v_1}\ar@{}[dr]|{a}& x_2 \ar[d]^{v_2}\\ y_1 \ar[r]_{h_2}& y_2}} \stackrel{\rho_{\textnormal{left}}}\longmapsto\sum_{h_1''h_1' = h_1}\vcenter{\xymatrix{x_1 \ar[r]^{h_1'}\ar[d]_{v_1}\ar@{}[rd]|{v_1}& x \ar[d]|{v_1} \ar[r]^{h_1''}\ar@{}[rd]|{a}& x_2 \ar[d]^{v_2}\\y_1 \ar[r]_{h_2'} & y \ar[r]_{h_2''}& y_2}}.
\end{equation}
Here, \(h_2''h_2' = h_2\) is the factorization of the lower edge determined by the squares.
In words, \(\rho_{\textnormal{right}}\) records how a generator has
changed the gauge index on its right and passes this information on to
the next site as a group element. This is the origin of the flip of all
gauge indices to the right in Section \ref{sec:physics_hidden_symmetry}. These maps are directly seen to be multiplicative. Furthermore, \(\rho_{\textnormal{right}}(a)\) commutes with \(\rho_{\textnormal{left}}(b)\) for all \(a,b \in A_{\cG/\Gamma}\).

Here and in the following, horizontal concatenation indicates horizontal tensor products while vertical concatenation indicates multiplication inside \(A_{\cG/\Gamma}\). Let us remark that, in accordance with the multiplication ordering inside \(\cG^2\), the upper squares will correspond to the right factors of a product.

\paragraph{The coalgebra structure.}
We define a \(\otimes_{\cG^2,\textnormal{h}}\)-coproduct on \(A_{\cG/\Gamma}\) using the coproduct \(\Delta\) of \(A\) via
\begin{equation}\label{eq:coproduct_coaction}
    \begin{split}
        &\Delta_{\cG/\Gamma}(g_f) = \rho_{\textnormal{right}}(g_f) = \rho_{\textnormal{left}}(g_f) = \sum_{f = f_2f_1} g_{f_1} \otimes_{\cG^2,\textnormal{h}} g_{f_2}\\
        &\Delta_{\cG/\Gamma}(a_f) = \sum_{(a)} \rho_{\textnormal{left}}(a_{(2),f'})\rho_{\textnormal{right}}(a_{(1),f})
    \end{split}
\end{equation}
for \(f \in \textnormal{Ar}(\cG)\), \(g \in \Gamma\), and \(a \in A\) with \(\Delta(a) = \sum_{(a)}a_{(1)} \otimes a_{(2)}\), where \(f' \in \textnormal{Ar}(\cG)\) is the target arrow of \(a_{(1),f}\), so that the product is defined.
Pictorially, it is given by 
\begin{equation}
    \begin{split}
    &\vcenter{\xymatrix{x_1 \ar[r]^{h_{1}}\ar[d]_{v_1}\ar@{}[dr]|{\Delta_{\cG/\Gamma}(a)}& x_2 \ar[d]^{v_2}\\ y_1 \ar[r]_{h_2}& y_2}} 
    =\sum_{(a),h_1''h_1' = h_1}\vcenter{\xymatrix{x_1 \ar[r]^{h_1'}\ar[d]_{v_1'}\ar@{}[rd]|{a_{(1)}}& x \ar[d]|{v_2'} \ar[r]^{h_1''}\ar@{}[rd]|{v'_{2}}& x_2 \ar[d]^{v_2'}\\z_1 \ar[r]|{h_2'}\ar[d]_{v_1''}\ar@{}[rd]|{v''_{1}} & z_2 \ar[r]|{h_1''}\ar[d]|{v_1''} \ar@{}[rd]|{a_{(2)}}& z_3\ar[d]^{v_2''} \\ y_1 \ar[r]_{h_2'} & y \ar[r]_{h_2''} & y_2}}
    \\&=\sum_{(a),h_1''h_1' = h_1}\vcenter{\xymatrix{x_1 \ar[rr]^{h_1'}\ar[d]_{v_1}\ar@{}[rrd]|{v_1''a_{(1)}}&& x \ar[d]|{v_1''v_2'} \ar[rr]^{h_1''}\ar@{}[rrd]|{a_{(2)}v'_{2}}&& x_2 \ar[d]^{v_2}\\y_1 \ar[rr]_{h_2'} && y \ar[rr]_{h_2''}&& y_2}},
    \end{split}
\end{equation}
where we used \((v_1,v_2) = (v_1''v_1',v_2''v_2')\) for \(|a_{(1)}| = (v_1',v_2')\) and \(|a_{(2)}| = (v_1'',v_2'')\). Since \(\Delta\), \(\rho_{\textnormal{right}}\), and \(\rho_{\textnormal{left}}\) are all multiplicative, so is \(\Delta_{\cG/\Gamma}\).

Furthermore, \(\Delta_{\cG/\Gamma}\) is coassociative since
\begin{equation}\label{eq:coassociativity}
    \begin{split}
    \vcenter{\xymatrix{x_1 \ar[rr]^{h_{1}}\ar[d]_{v_1}\ar@{}[drr]|{(\Delta_{\cG/\Gamma} \otimes 1)\Delta_{\cG/\Gamma}(a)}&& x_2 \ar[d]^{v_2}\\ y_1 \ar[rr]_{h_2}&& y_2}} 
    &=\sum_{(a),h_1'''h_1''h_1' = h_1}\vcenter{\xymatrix{x_1 \ar[r]^{h_1'}\ar[d]_{v_1'}\ar@{}[rd]|{a_{(1)}}& x\ar[r]^{h_1''} \ar[d]|{v_2'} \ar@{}[rd]|{v'_{2}} & x' \ar[d]|{v_2'} \ar[r]^{h_1'''}\ar@{}[rd]|{v'_{2}}& x_2 \ar[d]^{v_2'}\\ w_1 \ar[r]|{h_2'} \ar[d]_{v_1''}\ar@{}[rd]|{v_{1}''}& w_2 \ar[r]|{h_1''}\ar[d]|{ v_1''}\ar@{}[rd]|{a_{(2)}} & w_3 \ar[r]|{h_1'''}\ar@{}[rd]|{ v_{2}''}\ar[d]|{v_{2}''} & w_4\ar[d]^{v_{2}''}
    \\ z_1 \ar[r]|{h_2'}\ar[d]_{v_1'''}\ar@{}[rd]|{v'''_{1}} & z_2\ar[r]|{h_2''} \ar[d]|{v_1'''} \ar@{}[dr]|{v_{1}'''}&z_3 \ar[r]|{h_1'''}\ar[d]|{v_1'''} \ar@{}[rd]|{a_{(3)}}& z_4\ar[d]^{v_2'''} \\ y_1 \ar[r]_{h_2'} & y \ar[r]_{h_2''} & y' \ar[r]_{h_2'''} & y_2}}
    \\&= \vcenter{\xymatrix{x_1 \ar[rr]^{h_{1}}\ar[d]_{v_1}\ar@{}[drr]|{(1 \otimes \Delta_{\cG/\Gamma})\Delta_{\cG/\Gamma}(a)}&& x_2 \ar[d]^{v_2}\\ y_1 \ar[rr]_{h_2}&& y_2}},
    \end{split}
\end{equation}
holds, where \((v_1,v_2) = (v_1'''v_1''v_1',v_2'''v_2''v_2')\) for \(|a_{(1)}| = (v_1',v_2')\), \(|a_{(2)}| = (v_1'',v_2'')\), and \(|a_{(3)}| = (v_1''',v_2''')\).

The counit 
\be
    \epsilon_{\cG/\Gamma} \colon A_{\cG/\Gamma} \to \C_{\cG^2,\mathrm{h}}
\ee
is defined by 
\be
    \epsilon_{\cG/\Gamma}\left(\vcenter{\xymatrix{x \ar[r]^{1_x}\ar[d]_{v}\ar@{}[dr]|{va}& x \ar[d]^{v}\\ y \ar[r]_{1_y}& y}}\right) =\vcenter{\xymatrix{x \ar[r]^{1_x}\ar[d]_{v}\ar@{}[dr]|{\epsilon(a)v}& x \ar[d]^{v}\\ y \ar[r]_{1_y}& y}}  
\ee 
for \(a \in A\) of degree \((e,e)\) and \(v \in \Gamma\) and is zero on all other degrees. 
Then indeed we have
\be
    \vcenter{\xymatrix{x_1 \ar[rrr]^{h_{1}}\ar[d]_{v_1}\ar@{}[drrr]|{(\epsilon_{\cG/\Gamma} \hot 1)\Delta_{\cG/\Gamma}(a)}&&& x_2 \ar[d]^{v_2}\\ y_1 \ar[rrr]_{h_2}&&& y_2}} &=\sum_{(a)}\vcenter{\xymatrix{x_1 \ar[rr]^{1_{x_1}}\ar[d]_{v_1}\ar@{}[rrd]|{v_1\epsilon(a_{(1)})}&& x_1 \ar[d]|{v_1} 
    \ar[rr]^{h_1}\ar@{}[rrd]|{a_{(2)}}&& x_2 \ar[d]^{v_2}
    \\y_1 \ar[rr]_{1_{y_1}} && y_1 \ar[rr]_{h_2}&& y_2}}
    \\&= \vcenter{\xymatrix{x_1 \ar[r]^{h_{1}}\ar[d]_{v_1}\ar@{}[dr]|{a}& x_2 \ar[d]^{v_2}\\ y_1 \ar[r]_{h_2}& y_2}}.
\ee
Here, we used that \(0 \neq \epsilon(a_{(1)})\in \C\) only if \(|a_{(1)}| = (e,e)\), which implies \(|a_{(2)}| = (v_1,v_2)\) and the fact that \(\C_{\cG^2,\mathrm{h}}\), which is the subspace of \((\C\Gamma)_{\cG}\) spanned by the group elements with source an identity arrow, is the tensor unit for \(\hot\).
The multiplicativity of \(\epsilon_{\cG/\Gamma}\) is straightforward. Furthermore, \(\epsilon_{\cG/\Gamma} \circ 1_{\cG/\Gamma}\colon \C_{\cG^2,\mathrm{v}}\longrightarrow\C_{\cG^2,\mathrm{h}}\) is the projection onto \(\C^{\textnormal{Ob}(\cG)} = \C_{\cG^2,\mathrm{h}} \cap \C_{\cG^2,\mathrm{v}}\).

\paragraph{The antipode.}
We define 
\be
    S_{\cG/\Gamma}\left(\vcenter{\xymatrix{x \ar[r]^-{h_{1}}\ar[d]_-{v_1}\ar@{}[dr]|{a}& h_1x \ar[d]^-{v_2}\\ v_1x \ar[r]_-{h_2}& h_2v_1x = v_2h_1x}}\right) \coloneqq \vcenter{\xymatrix{h_2v_1x = v_2h_1x \ar[rr]^-{h_{2}^{-1}}\ar[d]_-{v_2^{-1}}\ar@{}[drr]|{v_2^{-1}S(a)v_1^{-1}}&& v_1x \ar[d]^-{v_1^{-1}}\\ h_1x \ar[rr]_-{h_1^{-1}}&& x}}
\ee
for \(a \in A\) homogeneous of degree \((v_1,v_2)\) and any \((h_1,h_2) \in \Gamma \times \Gamma\) satisfying \(h_2v_1 = v_2 h_1\), using the fact that \(S(a)\) is of the same degree as \(a\). Furthermore, we put
\be
    S_{\cG/\Gamma}\left(\vcenter{\xymatrix{x \ar[r]^{h}\ar[d]_-{v} \ar@{}[dr]|{v}& hx \ar[d]^{v}\\ vx \ar[r]_-{h} & vhx}}\right) = \vcenter{\xymatrix{vhx \ar[rr]^-{h^{-1}}\ar[d]_{v^{-1}} \ar@{}[drr]|{v^{-1}}&& vx \ar[d]^{v^{-1}}\\ hx \ar[rr]_-{h^{-1}} && x}}
\ee
for all \(v \in \Gamma\). Combined we obtain an algebra anti-isomorphism
\be
    S_{\cG/\Gamma} \colon A_{\cG/\Gamma} \longrightarrow A_{\cG/\Gamma}
\ee
which maps elements of degree \(\alpha \in \textnormal{Ar}(\cG^2)\) to elements of the totally inverted square \(\iota(\alpha)\) as degree. We will now show that this is the antipode for \(A_{\cG/\Gamma}\), i.e.\ that \eqref{eq:antipode_axiom} holds.

By definition of the projection \(p\) and of \(S_{\cG/\Gamma}\), the expression \(\nabla_{\cG/\Gamma}\, p(S_{\cG/\Gamma} \otimes 1)i\,\Delta_{\cG/\Gamma}(a)\) can only be non-zero if the target arrow of \(a\) is an identity arrow. Consider therefore \(a \in A\) of degree \((v_1,v_2)\) put at any arrow of degree \(v_2^{-1}v_1\). Then 
\be
    \vcenter{\xymatrix{x_1 \ar[r]^{v_2^{-1}v_1}\ar[d]_{v_1}\ar@{}[dr]|{\Delta_{\cG/\Gamma}(a)}& x_2 \ar[d]^{v_2}\\ y \ar[r]_{1_y}& y}}=\sum_{(a),\,v_2^{-1}v_1 = h_1'h_1}\vcenter{\xymatrix{x_1 \ar[rr]^{h_1}\ar[d]_{v_1}\ar@{}[rrd]|{v_1'' a_{(1)}}&& x \ar[d]|{v_1''v_2'} \ar[rr]^{h_1'}\ar@{}[rrd]|{a_{(2)}v_2'}&& x_2 \ar[d]^{v_2}\\y \ar[rr]_-{h_2} && y' \ar[rr]_-{h_2^{-1}}&& y}},
\ee
and consequently:
\be\label{eq:calc_antipode}
    &\nabla_{\cG/\Gamma}\, p(S_{\cG/\Gamma} \otimes 1)i\,\Delta_{\cG/\Gamma}(a) = \sum_{(a),\,v_2^{-1}v_1 = h_1'h_1}
        \vcenter{\xymatrix{x \ar[rrr]^{h_1'}\ar[d]_{v_1''v_2'}\ar@{}[drrr]|{a_{(2)}v_2'} &&& x_2 \ar[d]^{v_2}\\ y' \ar[rrr]|-{h_2^{-1}} \ar@{}[drrr]|{v_2^{\prime,-1}S(a_{(1)})v_1^{\prime,-1}v_1^{\prime\prime,-1}}\ar[d]_{(v_1''v_2')^{-1}} &&& y \ar[d]^{v_1^{-1}}\\ x \ar[rrr]_{h_1^{-1}}&&& x_1}}
        \\&=\sum_{(a),\,v_2^{-1}v_1 = h_1'h_1}\vcenter{\xymatrix{x \ar[rr]^{h_1'}\ar[d]_{1_{x}}\ar@{}[drr]|{v_1^{-1}S(a_{(1)})a_{(2)}} && x_2 \ar[d]^{v_1^{-1}v_2}\\ x \ar[rr]_{h_1^{-1}}&& x_1}}
        =\sum_{(a),\,v_2^{-1}v_1 = h_1'h_1}\vcenter{\xymatrix{x \ar[rr]^{h_1'}\ar[d]_{1_{x}}\ar@{}[drr]|{v_1^{-1}\epsilon(a)} && x_2 \ar[d]^{v_1^{-1}v_2}\\ x \ar[rr]_{h_1^{-1}}&& x_1}}.
\ee
Since \(\epsilon(a) \neq 0\) only if \(|a| = (e,e)\), we can assume that \(v_1 = e = v_2\) and consequently \(h_1' = h_1^{-1}\). Then the last expression in \eqref{eq:calc_antipode} coincides precisely with the image of \(\epsilon_{\cG/\Gamma}(a_{1_{x_1}}) = \epsilon(a)1_{x_1}\) under \(1_{\cG/\Gamma}\circ t \circ \pi_s\). The compatibility with multiplication by group elements \(v \in \Gamma\) is immediate from the definition of \(S_{\cG/\Gamma}(v)\), and this proves the first identity in \eqref{eq:antipode_axiom}. Similarly, we can deduce the \((1 \otimes S_{\cG/\Gamma})\)-identity.

\paragraph{Compatibility with quasi-triangular structure.}
For the application to spin chains it will become important that the construction in Section \ref{sec:construction} is compatible with \(R\)-matrices. We will use this in Section \ref{sec:quasi}, where the \(R\)-matrix of \(U_\kappa(\fsl)\) gives rise to a braiding of the arrow groupoid-graded Hopf algebra \(U_{\kappa}(\fsl)_{\cG/\Gamma}\) which will be directly related to the Hamiltonian under consideration.

Using the same notations as in Section \ref{sec:construction}, we define the opposite coproduct of \(A_{\cG/\Gamma}\) by
\begin{equation}\label{eq:groupoid_opposite_coproduct}
    \Delta_{\cG/\Gamma}^{\textnormal{op}} = \beta_{\textnormal{h}}\circ \Delta_{\cG/\Gamma},
\end{equation}
where \(\beta_\textnormal{h} = \beta_{A,A,\textnormal{h}} \colon A \hot A \to A \hot A\) is the horizontal braiding inside \(\Vect_{\cG^2/(\Gamma \times \Gamma)}\) induced by the interpretation of \(\cG^2\) as a horizontal action groupoid; see Eq.\ \eqref{eq:symmetric_structure}.
More explicitly, this gives
\begin{equation}
    \begin{split}
    \vcenter{\xymatrix{x_1 \ar[r]^{h_{1}}\ar[d]_{v_1}\ar@{}[dr]|{\Delta^{\textnormal{op}}_{\cG/\Gamma}(a)}& x_2 \ar[d]^{v_2}\\ y_1 \ar[r]_{h_2}& y_2}} 
    &=\sum_{(a),h_1'h_1'' = h_1}\vcenter{\xymatrix{x_1 \ar[r]^{h_1''}\ar[d]_{v_1'}\ar@{}[rd]|{v_1'}& x' \ar[d]|{v_1'} \ar[r]^{h_1'}\ar@{}[rd]|{a_{(1)}}& x_2 \ar[d]^{v_2'}\\z_1 \ar[r]|{h_1''}\ar[d]_{v_1''}\ar@{}[rd]|{a_{(2)}} & z_2' \ar[r]|{h_2'}\ar[d]|{v_2''} \ar@{}[rd]|{v_2''}& z_3\ar[d]^{v_2''} \\ y_1 \ar[r]_{h_2''} & y' \ar[r]_{h_2'} & y_2}}
    \\&=\sum_{(a),h_1'h_1'' = h_1}\vcenter{\xymatrix{x_1 \ar[r]^{h_1''}\ar[d]_{v_1''}\ar@{}[rd]|{a_{(2)}}& x' \ar[d]|{v_2''} \ar[r]^{h_1'}\ar@{}[rd]|{v''_{2}}& x_2 \ar[d]^{v_2''}\\z_1' \ar[r]|{h_2''}\ar[d]_{v_1'}\ar@{}[rd]|{v'_{1}} & z_2'' \ar[r]|{h_1'}\ar[d]|{v_1'} \ar@{}[rd]|{a_{(1)}}& z_3'\ar[d]^{v_2'} \\ y_1 \ar[r]_{h_2''} & y'' \ar[r]_{h_2'} & y_2}}
    \\&= \sum_{(a)}\rho_{\textnormal{left}}(a_{(1),f'})\rho_{\textnormal{right}}(a_{(2),f}).
    \end{split}
\end{equation}
Here, as in \eqref{eq:coproduct_coaction}, \(f = h_{1,x_1}\) and \(f' = h_{2,z_1'}''h_{1,z_2''}'\) is the target arrow degree of \(a_{(2),f}\).
By construction, it
has the property that 
\begin{equation}
    \Delta_{\cG/\Gamma}(a_f) \beta_{M,N} (v \otimes_\cG w) = \beta_{M,N} (\Delta^{\textnormal{op}}_{\cG/\Gamma}(a_f) (v \otimes_\cG w))
\end{equation}
holds for all \(a \in A, f\in \textnormal{Ar}(\cG)\) as well as \(v \in M,w \in N\), where \(M\) and \(N\) are \(A_{\cG/\Gamma}\)-modules, which we note are automatically \(\cG\)-graded.

Let us assume now that the \((\Gamma \times \Gamma)\)-graded Hopf algebra \(A\) is additionally quasi-triangular with an \(R\)-matrix \(R  = \sum_{(R)} R_{(1)} \otimes R_{(2)} \in A \otimes A\) (or a completed tensor product) of total degree \((e,e) \in \Gamma \times \Gamma\), i.e.\ \(|R_{(1)}||R_{(2)}| = (e,e)\) for all summands. Then we can define a quasi-triangular structure 
\begin{equation}
    R_{\cG/\Gamma} \coloneqq \sum_{(R)}\rho_{\textnormal{right}}(R_{(1)})\rho_{\textnormal{left}}(R_{(2)}) \in A_{\cG/\Gamma} \otimes_{\cG^2,\textnormal{h}} A_{\cG/\Gamma},
\end{equation}
where the positions of the components are summed over all arrows for which the product is defined.

Indeed, since \(\rho_{\textnormal{right}}\) and \(\rho_{\textnormal{left}}\) are multiplicative and their images commute, we have 
\begin{equation}
    \begin{split}
    R_{\cG/\Gamma}\Delta_{\cG/\Gamma}(a_f) &= \sum_{(R),(a)}\rho_{\textnormal{left}}(R_{(2)}a_{(2),f'}) \rho_{\textnormal{right}}(R_{(1)}a_{(1),f})
    \\&= \sum_{(R),(a)}\rho_{\textnormal{left}}(a_{(1),f'}R_{(2)}) \rho_{\textnormal{right}}(a_{(2),f}R_{(1)})
    \\&= \Delta_{\cG/\Gamma}^{\textnormal{op}}(a_f) R_{\cG/\Gamma},
    \end{split}
\end{equation}
where \(a \in A\) and \(f \in \textnormal{Ar}(\cG)\). Furthermore, the conditions
\be
    &(\Delta_{\cG/\Gamma} \hot \id)R_{\cG/\Gamma} = R_{\cG/\Gamma}^{(13)}R_{\cG/\Gamma}^{(23)},
    \\&(\id \hot \Delta_{\cG/\Gamma})R_{\cG/\Gamma} = R_{\cG/\Gamma}^{(13)}R_{\cG/\Gamma}^{(12)}
\ee
are easily seen now using a similar calculation as \eqref{eq:coassociativity}. Here, we stress that the superscripts are the tensor component embeddings with respect to the horizontal tensor product \(\hot\). Consequently, we have 
\be
    R_{\cG/\Gamma}^{(12)}R_{\cG/\Gamma}^{(13)}R_{\cG/\Gamma}^{(23)} = R_{\cG/\Gamma}^{(23)}R_{\cG/\Gamma}^{(13)}R_{\cG/\Gamma}^{(12)}.
\ee

\paragraph{Representation theory.}
It is natural to assume that there is a close relation between the representation theory of \(A\) and of \(A_{\cG/\Gamma}\). In this section, we want to make this relation precise.  

We say that an \(A\)-module \(M\) is \(\Gamma\)-graded if it is a \(\Gamma\)-graded vector space with an \(A\)-module structure such that additionally
\be
    |am| = v_2 h v_1^{-1}
\ee
holds for any homogeneous elements \(a \in A\) and \(m \in M\) of degrees \(|a| = (v_1,v_2)\) and \(|m| = h\). We denote the category of such modules by \(A\)-Mod\(_{\Gamma\textnormal{-gr}}\). Furthermore, let \((\Gamma,A)\)-Mod\(_{\Gamma\textnormal{-gr}}\) be the category of \(\Gamma\)-graded \(A\)-modules with an additional graded \(\Gamma\)-action that commutes with the \(A\)-action. We could alternatively think of the latter as graded \((\C\Gamma \otimes A)\)-modules. Keep in mind that we can choose this additional \(\Gamma\)-action to be trivial, so the latter category includes the former.

It is easy to see that for any \(M\in (\Gamma,A)\)-Mod\(_{\Gamma\textnormal{-gr}}\), the \(\cG\)-graded vector space \(M_{I}\) is naturally an \(A_{\cG/\Gamma}\)-module. This defines a functor 
\be
    (\Gamma,A)\textnormal{-Mod}_{\Gamma\textnormal{-gr}} \longrightarrow A_{\cG/\Gamma}\textnormal{-Mod}.
\ee
This is an adjoint to the natural forgetful functor going the other way. 

As for groupoid-graded vector spaces this functor is exact and faithful. Moreover, if \(\Gamma\) acts transitively on \(I\), it maps a simple object \(M\) to a simple object. Indeed, a subobject of \(M_I\) in \(A_{\cG/\Gamma}\textnormal{-Mod}\) is of the form \(\bigoplus_{x \in I} N_x\) for some \(\Gamma\)-graded subspaces \(N_x \subseteq M\). Now equivariance, the fact that our abelian group acts on simple objects by characters, and the transitivity of the \(\Gamma\)-action on \(I\) again force \(N = N_x\) to be independent of \(x \in I\). Then the construction of \(A_{\cG/\Gamma}\) from \(A\) implies that \(N\) is an \(A\)-submodule of \(M\), hence trivial. As a consequence, the representation theory of \(A_{\cG/\Gamma}\) looks like the \(\Gamma\)-graded representation theory of \(\C\Gamma \otimes A\) put over each object \(x \in I\) as source with a potential additional \(\Gamma\)-action.

\paragraph{Example: the braided universal enveloping algebra.}
\showintoc
Let us now start with a \((\Gamma \times \Gamma)\)-graded Lie algebra \(\fg\), where we again assume that \(\Gamma\) is abelian. Then the universal enveloping algebra \(U(\fg)\) is also naturally \((\Gamma \times \Gamma)\)-graded, since the tensor algebra is and the ideal generated by the elements \(x \otimes y - y \otimes x - [x,y]\) for homogeneous \(x,y \in \fg\) is homogeneous.
Therefore, we can apply the method outlined above to construct a \(\cG^2\)-graded Hopf algebra 
\begin{equation}
    U(\fg)_{\cG/\Gamma} = (\C \Gamma)_{\cG} \ltimes_{\cG^2,\textnormal{v}} U(\fg)_{\cG}.
\end{equation}

There is a more intrinsic way to describe this algebra. Namely, consider first the \(\cG^2\)-graded vector space
\(\fg_{\cG}\). This space is naturally a braided Lie algebra in the category \(\textnormal{Vect}_{\cG^2/(\Gamma \times \Gamma)}\), where \(\cG^2 \cong (\Gamma\times\Gamma)\ltimes \textnormal{Ar}(\cG)\) is considered with its vertical composition.
Indeed, we have a well-defined bracket 
\be
    \fg_{\cG} \otimes_{\cG^2,\textnormal{v}} \fg_{\cG} \longrightarrow \fg_{\cG}
\ee
defined for \(x,y \in \fg\) placed at degrees \(\alpha_1,\alpha_2 \in \textnormal{Ar}(\cG^2)\) such that \(\alpha_1 \circ_{\textnormal{v}} \alpha_2\) is defined by \([x,y]\) placed at degree \(\alpha_1\circ_{\textnormal{v}}\alpha_2\). Observe that indeed \([\,,] \circ \beta_{\fg_{\cG},\fg_{\cG}} = -[\,,]\) for the symmetric braiding \(\beta\) of this category, and the braided Jacobi identity holds. Therefore, we have an associated associative algebra, the braided universal enveloping algebra \(U_{\textnormal{br}}(\fg_{\cG})\). The universal property of the objects involved implies that
\begin{equation}
    U_{\textnormal{br}}(\fg_{\cG}) \cong U(\fg)_{\cG}.
\end{equation}
For us the RHS is the more important description, since there we see the double groupoid structure that provided the horizontal coproduct and thus the action on groupoid-graded vector spaces.

    \subsection{The \(R\)-symmetry algebra}\label{sec:R_symmetry_algebra}
    We now apply the construction to the setup of the \(\Z_2\) quiver theory of Section \ref{sec:physics}. More precisely, we consider the group action of \(\Gamma = \Z_2 = \{e,\gamma\}\) on \(I = \{1,2\}\) and put
    \be
        \cG = \Gamma \ltimes I. 
    \ee
    It has objects \(\textnormal{Ob}(\cG) = I = \{1,2\}\) and arrows 
    \be
    \textnormal{Ar}(\cG) = \{(11) = \nb{1} \stackrel{e}\longrightarrow \nb{1},\,(12) = \nb{1} \stackrel{\gamma}\longrightarrow \nb{2},\,(21) = \nb{2} \stackrel{\gamma}\longrightarrow \nb{1},\,(22) = \nb{2} \stackrel{e}\longrightarrow \nb{2}\}.
    \ee
    Furthermore, consider \(\fg = \fsl\) with its generators \(\{E,F,H\} \subset \fg\); see Section \ref{sec:sl2}.
    Let us define a \((\Gamma \times \Gamma)\)-grading on \(\fg\) by 
    \be
        &|E| = (e,\gamma) = |F|, && |H| = (e,e).
    \ee
    Then we can define
    \be
        R_{\kappa = 1} \coloneqq U(\fg)_{\cG/\Gamma}.
    \ee
    In this section, we will argue that this is the \(R\)-symmetry algebra of the orbifold theory in the XZ-sector at the orbifold point \(\kappa = 1\); see Section \ref{sec:physics_hidden_symmetry}.
    
    This algebra is generated by one copy of \(\{1,\gamma,E,F,H\}\) for every arrow in the set \(\textnormal{Ar}(\cG) = \{(11),(22),(12),(21)\}\). A complete list is given as follows:
     \begin{equation}
    \scalebox{0.7}{$
    \begin{array}{ccccc}
    \sq{1}{1}{1}{1}{1}\;,\quad & \sq{1}{1}{2}{2}{\gamma}\;,\quad & \sq{1}{1}{1}{1}{H}\;,\quad & \sq{1}{1}{1}{2}{E}\;,\quad & \sq{1}{1}{1}{2}{F}\;,\quad \\ \noalign{\vskip 14pt}
    \sq{1}{2}{1}{2}{1}\;,\quad & \sq{1}{2}{2}{1}{\gamma}\;,\quad & \sq{1}{2}{1}{2}{H}\;,\quad & \sq{1}{2}{1}{1}{E}\;,\quad & \sq{1}{2}{1}{1}{F}\;,\quad \\ \noalign{\vskip 14pt}
    \sq{2}{1}{2}{1}{1}\;,\quad & \sq{2}{1}{1}{2}{\gamma}\;,\quad & \sq{2}{1}{2}{1}{H}\;,\quad & \sq{2}{1}{2}{2}{E}\;,\quad & \sq{2}{1}{2}{2}{F}\;,\quad \\ \noalign{\vskip 14pt}
    \sq{2}{2}{2}{2}{1}\;,\quad & \sq{2}{2}{1}{1}{\gamma}\;,\quad & \sq{2}{2}{2}{2}{H}\;,\quad & \sq{2}{2}{2}{1}{E}\;,\quad & \sq{2}{2}{2}{1}{F}\;.\quad
    \end{array}
    $}
    \end{equation}
    Here, the numbers at the corners of a square are the corresponding objects of \(\cG\) and we write \(a_{(ij)}\) for the copy of the generator \(a\) whose degree has upper edge \((ij)\). We use the abbreviations 
    \be
        &a_{[1]} = a_{(11)} + a_{(12)}, && a_{[2]} = a_{(21)} + a_{(22)}, && a = a_{[1]} + a_{[2]}
    \ee
    for the source averaged and totally averaged elements associated to a generator \(a \in \{1,\gamma,E,F,H\}\).
    
    The coproduct is completely captured by reading off the graded components of \begin{equation}\label{eq:coproduct_bpzz}
        \begin{split}
            &\Delta_{\cG/\Gamma}(1) = 1 \otimes_{\cG^2,\textnormal{h}} 1 
            \\&
            \Delta_{\cG/\Gamma}(\gamma) = \gamma \otimes_{\cG^2,\textnormal{h}} \gamma
            \\& \Delta_{\cG/\Gamma}(H) = H \otimes_{\cG^2,\textnormal{h}} 1 + 1 \otimes_{\cG^2,\textnormal{h}} H
            \\&
            \Delta_{\cG/\Gamma}(E) = E \otimes_{\cG^2,\textnormal{h}} \gamma + 1 \otimes_{\cG^2,\textnormal{h}} E
            \\&
            \Delta_{\cG/\Gamma}(F) = F \otimes_{\cG^2,\textnormal{h}} \gamma + 1 \otimes_{\cG^2,\textnormal{h}} F.
        \end{split}
    \end{equation}
    For instance, 
    \begin{equation}
        \begin{split}
            \Delta_{\cG/\Gamma}(E_{(12)}) = \,\,&E_{(11)} \otimes_{\cG^2,\textnormal{h}} \gamma_{(12)} + E_{(12)} \otimes_{\cG^2,\textnormal{h}} \gamma_{(22)} 
            \\&+ 1_{(11)} \otimes_{\cG^2,\textnormal{h}}  E_{(12)} + 1_{(12)} \otimes_{\cG^2,\textnormal{h}}  E_{(22)}.
        \end{split}\label{eq:deltaE12}
    \end{equation}
    On the source averaged elements, these formulas precisely reproduce the coproduct formula from \cite[Eq.\ (3.13)]{bertle_pomoni_zhang_zoubos_hidden}.

    \hidefromtoc
    \paragraph{Representation theory of \(R_{\kappa = 1}\).}
    \showintoc
    We now show that the spin chain states of Section \ref{sec:physics} form representations of \(R_{\kappa = 1}\), and that these decompose as for the XXX spin chain, with every multiplet of \(\fsl\) appearing once for each of the two gauge indices at which the chain can start. These include the multiplets whose degeneracy is lifted away from the orbifold point, which is the subject of Section \ref{sec:deformations}.

    Introduce a \(\Gamma\)-grading on \(V_1\) by \(|X| = \gamma\) and \(|Z|=e\), then \(W \coloneqq (V_1)_{\{1,2\}}\) has a basis given by one copy \(X_1,X_2,Z_1,Z_2\) of \(X\) and \(Z\) starting at 1 and 2, which correspond to the fields \(X_{12},X_{21},Z_1,Z_2\) of Section \ref{sec:physics} via \eqref{eq:notation_dictionary_fields} and which pictorially are given by
    \begin{equation}
    \xymatrix{\nb{1} \ar[r]^{X_{1}}& \nb{2}}, \, \xymatrix{\nb{2} \ar[r]^{X_{2}} & \nb{1}}, \,
    \xymatrix{\nb{1} \ar[r]^{Z_{1}} & \nb{1}},  \,\xymatrix{\nb{2} \ar[r]^{Z_{2}} & \nb{2}}.
    \end{equation}
    Observe that \(E_{(12)},E_{(21)}\) and \(F_{(11)},F_{(22)}\) act trivially on this representation, while e.g.\ \(E_{(11)}Z_1 = X_1\) and \(F_{(12)}X_1 = Z_1\). 
    
    From the general theory at the end of Section \ref{sec:construction}, we can deduce that the representation theory of \(\fsl\) essentially gets doubled for \(R_{\kappa = 1}\), since \(\Z_2\) acts transitively on \(I = \{1,2\}\). More precisely, the decomposition of \(W^{\otimes_\cG L}\) into irreducible subrepresentations can be recovered from the decomposition of \(V_1^{\otimes L}\) into irreducible subrepresentations and then putting it over the two sources 1 and 2 using the observation that for any 
    \be
        v_1 \otimes v_2 \otimes \dots \otimes v_L \in V_1^{\otimes L}
    \ee
    there exists precisely one vector in \((W^{\otimes_\cG L})_{1}\) and one vector in  \((W^{\otimes_\cG L})_{2}\) with the same underlying tensor factors. Notice, however, that these vectors get additional decorations from the transitions between \(1\) and \(2\) when passing through \(X\)'s. 
    
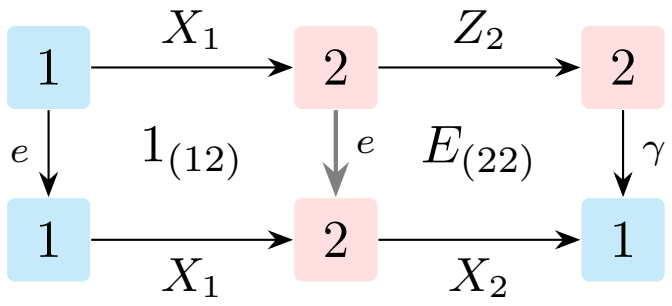
\begin{figure}[h!]
\centering
\begin{subfigure}{0.48\textwidth}
\centering
\begin{tikzpicture}[>=Stealth,scale=0.95,
    v1/.style={fill=\lcyan,minimum size=5.5mm,inner sep=0pt,rounded corners=1.5pt},
    v2/.style={fill=\lpink,minimum size=5.5mm,inner sep=0pt,rounded corners=1.5pt}]
  \node[v1] (a) at (0,1.2) {$1$}; \node[v1] (b) at (2.0,1.2) {$1$}; \node[v2] (g) at (4.0,1.2) {$2$};
  \node[v1] (c) at (0,0) {$1$};   \node[v2] (d) at (2.0,0) {$2$};   \node[v1] (h) at (4.0,0) {$1$};
  \draw[->] (a) -- node[above,font=\small] {$Z_1$} (b);
  \draw[->] (b) -- node[above,font=\small] {$X_1$} (g);
  \draw[->] (c) -- node[below,font=\small] {$X_1$} (d);
  \draw[->] (d) -- node[below,font=\small] {$X_2$} (h);
  \draw[->] (a) -- node[left,font=\scriptsize] {$e$} (c);
  \draw[->,thick,gray] (b) -- node[right,font=\scriptsize,pos=0.4,text=black] {$\gamma$} (d);
  \draw[->] (g) -- node[right,font=\scriptsize] {$\gamma$} (h);
  \node at (1.0,0.6) {$E_{(11)}$}; \node at (3.0,0.6) {$\gamma_{(12)}$};
\end{tikzpicture}
\caption{$E_{(11)}\otimes\gamma_{(12)}$: $Z_1X_1\mapsto X_1X_2$.}
\label{fig:middle-edge-a}
\end{subfigure}
\hfill
\begin{subfigure}{0.48\textwidth}
\centering
\begin{tikzpicture}[>=Stealth,scale=0.95,
    v1/.style={fill=\lcyan,minimum size=5.5mm,inner sep=0pt,rounded corners=1.5pt},
    v2/.style={fill=\lpink,minimum size=5.5mm,inner sep=0pt,rounded corners=1.5pt}]
  \node[v1] (a) at (0,1.2) {$1$}; \node[v2] (b) at (2.0,1.2) {$2$}; \node[v2] (g) at (4.0,1.2) {$2$};
  \node[v1] (c) at (0,0) {$1$};   \node[v2] (d) at (2.0,0) {$2$};   \node[v1] (h) at (4.0,0) {$1$};
  \draw[->] (a) -- node[above,font=\small] {$X_1$} (b);
  \draw[->] (b) -- node[above,font=\small] {$Z_2$} (g);
  \draw[->] (c) -- node[below,font=\small] {$X_1$} (d);
  \draw[->] (d) -- node[below,font=\small] {$X_2$} (h);
  \draw[->] (a) -- node[left,font=\scriptsize] {$e$} (c);
  \draw[->,thick,gray] (b) -- node[right,font=\scriptsize,pos=0.4,text=black] {$e$} (d);
  \draw[->] (g) -- node[right,font=\scriptsize] {$\gamma$} (h);
  \node at (1.0,0.6) {$1_{(12)}$}; \node at (3.0,0.6) {$E_{(22)}$};
\end{tikzpicture}
\caption{$1_{(12)}\otimes E_{(22)}$: $X_1Z_2\mapsto X_1X_2$.}
\label{fig:middle-edge-b}
\end{subfigure}
\caption{The two terms contributing to $\Delta_{\cG/\Gamma}(E_{(12)})$.}
\label{fig:middle-edge}
\end{figure}

    The explicit decomposition of \(W^{\otimes_\cG L}\) for \(L = 2,3\) is given in Table \ref{tab:short_multipletts_rep_kappa=1}. Notice that it indeed resembles Table \ref{tab:short_multipletts_sl2}.
Let us look closely at the example from equation \eqref{eq:deltaE12}. If we start with $Z_{1}X_{1}$ (Figure \ref{fig:middle-edge-a}), the term $E_{(11)} \otimes_{\cG^2,\textnormal{h}} \gamma_{(12)}$ contributes and gives $X_{1}X_{2}$. If we instead start with $X_1Z_2$ (Figure \ref{fig:middle-edge-b}), only the term $1_{(12)} \otimes_{\cG^2,\textnormal{h}}  E_{(22)}$ contributes and again leads to the expected $X_1X_2$.
The remaining two terms in \eqref{eq:deltaE12} are zero.

    \begin{table}
    \centering
    \begin{tabular}{|c|c|c|c|}
        \hline
         \(L\) & \(d\) & Basis at source 1 & Basis at source 2 \\\hline 
         2 & 3 & \(\begin{array}{c}X_{1}X_{2}\\X_{1}Z_2+Z_1X_{1}\\Z_1Z_1
         \end{array}\) & \(\begin{array}{c}X_{2}X_{1}\\X_{2}Z_1+Z_2X_{2}\\Z_2Z_2
         \end{array}\) \\ \hline 
         2 & 1 & \(X_{1}Z_2- Z_1X_{1}\) & \(X_{2}Z_1- Z_2X_{2}\)\\
         \hline
         3 & 4 & \(\begin{array}{c} 
         X_{1}X_{2}X_{1}
         \\ X_{1}X_{2}Z_1 + X_{1}Z_2X_{2} + Z_1X_{1}X_{2}
         \\ X_{1}Z_2Z_2 + Z_1X_{1}Z_2 + Z_1Z_1X_{1}
         \\ Z_1Z_1Z_1
         \end{array}\) & \(\begin{array}{c} 
         X_{2}X_{1}X_{2}
         \\ X_{2}X_{1}Z_2 +  X_{2}Z_1X_{1} + Z_2X_{2}X_{1}
         \\ X_{2}Z_1Z_1 + Z_2X_{2}Z_1 + Z_2Z_2X_{2}
         \\ Z_2Z_2Z_2
         \end{array}\)
         \\ \hline 3 & 2 & \(\begin{array}{c}
              X_1X_2Z_1 - X_1Z_2X_2
              \\ Z_1X_1Z_2 - Z_1Z_1X_1
         \end{array}\) & \(\begin{array}{c}
              X_2X_1Z_2 - X_2Z_1X_1
              \\ Z_2X_2Z_1 - Z_2Z_2X_2
         \end{array}\)
         \\ \hline 3& 2& \(\begin{array}{c}
              X_1Z_2X_2 - Z_1X_1X_2
              \\ X_1Z_2Z_2 - Z_1X_1Z_2
         \end{array}\) & \(\begin{array}{c}
              X_2Z_1X_1 - Z_2X_2X_1
              \\ X_2Z_1Z_1 - Z_2X_2Z_1
              \end{array}\)
         \\\hline 
    \end{tabular}
    \caption{Decomposition of \(W^{\otimes_{\cG} L}\) for \(L = 2,3\) into irreducible subrepresentations of \(R_{\kappa = 1}\) of dimension \(d + d\).}
    \label{tab:short_multipletts_rep_kappa=1}
\end{table}

\section{Deformations}\label{sec:deformations}

We now turn to deformations of \(R_{\kappa = 1}\) and their representation theory, with the aim of developing a quantum group approach to the spectrum of the Hamiltonian \(\mathcal{H}_{\kappa}^{(L)}\) of a chain of length \(L\) away from the orbifold point. Here and in the following, \(\mathcal{H}_{\kappa}^{(L)}\) denotes the one-loop Hamiltonian of the marginally deformed theory in the XZ-sector for an open chain of length \(L\) \cite{gadde_pomoni_rastelli_spin,pomoni_rabe_zoubos,bertle_pomoni_zhang_zoubos_hidden}, which we reviewed in Section \ref{sec:physics}; see \eqref{eq:H_kappa_physics}. In the present notation, it acts on \(W^{\otimes_\cG L}\) by
\be\label{eq:H_kappa}
    \mathcal{H}_{\kappa}^{(L)} = -\sum_{j = 1}^{L-1} e_{\kappa^s}^{(j,j+1)},
\ee
where \(e_{\kappa^s}^{(j,j+1)}\) acts on the \(j\)-th and \((j+1)\)-th tensor factor as \(e_\kappa\) if the \(j\)-th tensor factor has source \(1\) and as \(e_{\kappa^{-1}}\) if it has source \(2\), with respect to the bases \((X_1X_2,X_1Z_2,Z_1X_1,Z_1Z_1)\) and \((X_2X_1,X_2Z_1,Z_2X_2,Z_2Z_2)\) respectively. As a general reference, the eigenvalues and eigenvectors of \(\mathcal{H}_{\kappa}^{(L)}\) for \(L = 2,3\) are given in Table \ref{tab:short_multipletts}.

\paragraph{Structure of deformations.}
Let us note that we cannot expect a deformation for which the Hamiltonian \(\mathcal{H}_{\kappa}^{(L)}\) is invariant and which is flat in the sense that the dimensions of the irreducible representations are stable in the limit \(\kappa \to 1\). In fact, already for \(L = 3\) this is impossible since, as one can see for instance from Table \ref{tab:short_multipletts}, \(\mathcal{H}^{(3)}_{\kappa}\) has one-dimensional eigenspaces, while \(R_{\kappa = 1}\) has no one-dimensional subrepresentations of \(W^{\otimes_{\cG} 3}\).
Moreover, it was already pointed out in \cite{bertle_pomoni_zhang_zoubos_hidden} that the simple diagonal twist \(\kappa^{s/2} \otimes \kappa^{s/2}\) found there describes the protected states only, and that the coproduct on the remaining states is expected to depend on the representation and to be of a more complicated form. Hence, there is no reason to expect that a single simple twist of \(R_{\kappa = 1}\) describes the theory away from the orbifold point.

In this section, we therefore present three deformations of increasing complexity, which gradually move closer to the structure that is needed in order to describe the gauge theory. The first one (Section \ref{sec:triv}) is closely related to the diagonal twist of \cite{bertle_pomoni_zhang_zoubos_hidden} in a universal form. It does not see the quantum group structure of the Hamiltonian at all, but describes the protected states. The second one (Section \ref{sec:dyn}) replaces \(U(\fsl)\) by the two quantum groups \(U_\kappa(\fsl)\) and \(U_{\kappa^{-1}}(\fsl)\) which govern the two-site Hamiltonians at the two gauge indices. It is coassociative, but requires a tensor product different from the one of the gauge theory. The third one (Section \ref{sec:quasi}) keeps the tensor product of the gauge theory and gives up coassociativity instead: it is a non-diagonal twist of \(U_\kappa(\fsl)_{\cG/\Gamma}\), under which the Hamiltonian is invariant on two sites, and invariant up to an explicit nilpotent operator on longer chains. For each deformation we describe which part of the spectrum of \(\mathcal{H}^{(L)}_\kappa\) it captures and which part it misses.

\begin{table}
    \centering
    \renewcommand{\arraystretch}{1.5}
    \begin{tabular}{|c|c|c|}
        \hline
        \(L\) & Eigenvalue & Eigenvectors \\\hline
         2 & 0 & \(\begin{array}{c}X_{1}X_{2}\\\kappa^{-1} X_{1}Z_2+Z_1X_{1}\\Z_1Z_1
         \end{array}\) \\ \hline
         2 & \(\kappa + \kappa^{-1}\) & \(\kappa X_{1}Z_2-Z_1X_{1}\) \\
         \hline
         3 & 0 & \(\begin{array}{c}
         X_{1}X_{2}X_{1}
         \\ X_{1}X_{2}Z_1 + \kappa^{-1} X_{1}Z_2X_{2} + Z_1X_{1}X_{2}
         \\ \kappa^{-1} X_{1}Z_2Z_2 + Z_1X_{1}Z_2 + \kappa Z_1Z_1X_{1}
         \\ Z_1Z_1Z_1
         \end{array}\)
         \\ \hline 3 & \(\begin{array}{c}
               \kappa^{-1} \\
             \kappa + \kappa^{-1} -1
         \end{array}\) &  \(\begin{array}{c}
              X_{1}X_{2}Z_1 - Z_1X_{1}X_{2}  \\
              \kappa X_{1}Z_2Z_2 - (1-\kappa)\, Z_1X_{1}Z_2 - Z_1Z_1X_{1}
         \end{array}\)
         \\ \hline 3& \(\begin{array}{c}
              2 \kappa + \kappa^{-1}  \\
              \kappa + \kappa^{-1} + 1
         \end{array}\)& \(\begin{array}{c}
              X_{1}X_{2}Z_1 - 2\kappa X_{1}Z_2X_{2} + Z_1X_{1}X_{2}  \\
              \kappa X_{1}Z_2Z_2 - (1+\kappa) Z_1X_{1}Z_2 + Z_1Z_1X_{1}
         \end{array}\)
         \\\hline
    \end{tabular}
    \caption{Eigenvectors and eigenvalues for \(\mathcal{H}_{\kappa}^{(L)}\), \(L = 2,3\), at source \(1\). The corresponding data at source \(2\) is obtained by exchanging the indices \(1 \leftrightarrow 2\) and replacing \(\kappa\) by \(\kappa^{-1}\).}
    \label{tab:short_multipletts}
\end{table}

\subsection{The trivial deformation \(R_\kappa^{\textnormal{triv}}\) and the deformed fundamental representation}\label{sec:triv}
We begin with the simplest deformation, in which the algebra is not deformed at all and \(\kappa\) only enters through the action of \(\gamma\) on the fundamental representation. We will see below that this provides a universal formulation of the diagonal twist of \cite{bertle_pomoni_zhang_zoubos_hidden}. As explained above, it is designed to describe the protected states, and it is not expected to be a symmetry of \(\mathcal{H}_\kappa^{(L)}\).

Let us consider the trivial deformation 
\be
    R_\kappa^{\textnormal{triv}} = U(\fsl)_{\cG/\Gamma}\otimes \C(\kappa),
\ee
where all tensor products are now understood over the base field \(\C(\kappa)\) and (co-)multiplication is extended \(\C(\kappa)\)-linearly. 

For any \(\Z_2\)-graded representation \(M\) of \(\fg\) and any \(0 \neq p(\kappa) \in \C(\kappa)\), we can turn on the \(p(\kappa)\)-deformation of the \(\cG\)-graded representation \(M_I\) of \(U(\fsl)_{\cG/\Gamma}\) by putting
\be
    &\gamma(m_1) = p(\kappa)^{-1} m_2,&& \gamma(m_2) = p(\kappa) m_1,
\ee
for any homogeneous \(m \in M\). These rules define an \(R_{\kappa}^{\textnormal{triv}}\)-action on \(M_I(\kappa) = M_I \otimes \C(\kappa)\) and we shall denote the resulting representation of \(R_\kappa^{\textnormal{triv}}\) by \(M^{p(\kappa)}_I\). In particular, we write \(W^\kappa \coloneqq (V_1)^\kappa_I\) for the resulting representation for \(M = V_1\) and \(p(\kappa) = \kappa\). Observe that this definition is indeed admissible since it is compatible with \(\gamma^2 = e\) and since the other generators of \(R_\kappa^{\textnormal{triv}}\) all preserve the source.

Let us consider the decomposition of \(W^{\kappa} \otimes_{\cG} W^\kappa\) and \(W^{\kappa} \otimes_{\cG} W^\kappa \otimes_{\cG} W^\kappa\) into irreducible subrepresentations. We focus on the source 1 calculations. The source 2 ones are completely analogous. Since \(\gamma\) now additionally multiplies by \(\kappa^{-1}\) or \(\kappa\), the action of e.g.\ the raising operator \(E\) on  \(W^{\kappa} \otimes_{\cG} W^\kappa\) gets deformed to:
\be\label{eq:rep_deformed_E}
    &E (Z_1Z_1) = \kappa^{-1} X_1Z_2 + Z_1X_1, && E(Z_1X_1) = \kappa^{-1} X_1X_2\,,
    \\&E(X_1Z_2) = X_1X_2\,, && E(X_1X_2) = 0.
\ee
We can recognize that this is precisely how the twist deformed generators act on the BPS states in \cite{bertle_pomoni_zhang_zoubos_hidden}.

The resulting decomposition of \(W^{\kappa,\otimes_{\cG} L}\) for \(L = 2,3\) is now given in Table \ref{tab:short_multipletts_rep_deformed}. 
\begin{table}
    \centering
    \renewcommand{\arraystretch}{1.5}
    \begin{tabular}{|c|c|c|}
        \hline
         L & d & Basis \\\hline
         2 & 3 & \(\begin{array}{c}X_{1}X_{2}\\\kappa^{-1} X_{1}Z_2+Z_1X_{1}\\Z_1Z_1
         \end{array}\) \\ \hline
         2 & 1 & \(\kappa^{-1} X_{1}Z_2- Z_1X_{1}\) \\
         \hline
         3 & 4 & \(\begin{array}{c}
         X_{1}X_{2}X_{1}
         \\ X_{1}X_{2}Z_1 + \kappa^{-1} X_{1}Z_2X_{2} + Z_1X_{1}X_{2}
         \\ \kappa^{-1} X_{1}Z_2Z_2 + Z_1X_{1}Z_2 + \kappa Z_1Z_1X_{1}
         \\ Z_1Z_1Z_1
         \end{array}\)
         \\ \hline 3 & 2 & \(\begin{array}{c}
              \kappa X_1X_2Z_1 - X_1Z_2X_2
              \\ \kappa^{-1}Z_1X_1Z_2 - Z_1Z_1X_1
         \end{array}\)
         \\ \hline 3 & 2 & \(\begin{array}{c}
              \kappa^{-1} X_1Z_2X_2 - Z_1X_1X_2
              \\ \kappa^{-1}X_1Z_2Z_2 - Z_1X_1Z_2
         \end{array}\)
         \\\hline
    \end{tabular}
    \caption{Decomposition of \(W^{\kappa,\otimes_{\cG} L}\) for \(L = 2,3\) into irreducible subrepresentations at source \(1\).}
    \label{tab:short_multipletts_rep_deformed}
\end{table}
Let us for instance calculate that indeed:
\begin{equation}
    \begin{split}
        &E(\kappa^{-1} X_1Z_2-Z_1X_1) = \kappa^{-1} X_1X_2-\kappa^{-1} X_1X_2 = 0,
        \\&F(\kappa^{-1} X_1Z_2 - Z_1X_1) = Z_1Z_1 - Z_1Z_1 = 0, 
    \end{split}
\end{equation}
so the vector \(\kappa^{-1} X_1Z_2-Z_1X_1\) really spans a one-dimensional subrepresentation inside \(W^\kappa \otimes_{\cG} W^\kappa\).

Observe that the symmetric representations coincide with the eigenspaces of eigenvalue 0 in Table \ref{tab:short_multipletts}, i.e.\ with the protected states, as intended. On the other hand, already for \(L = 2\) the non-zero eigenspace, spanned by \(\kappa X_1Z_2 - Z_1X_1\), is different from the one-dimensional subrepresentation of \(W^\kappa\otimes_{\cG} W^\kappa\), spanned by \(\kappa^{-1}X_1Z_2 - Z_1X_1\). It is instead the one-dimensional subrepresentation for the opposite choice \(p(\kappa) = \kappa^{-1}\). This is the statement of \cite{bertle_pomoni_zhang_zoubos_hidden} that the twists for the symmetric and for the antisymmetric tensors are related by \(\kappa \leftrightarrow \kappa^{-1}\). No choice of \(p(\kappa)\) describes both at the same time. Hence, the deformation of the coproduct has to depend on the representation, which a deformation of this diagonal type cannot achieve.

    \paragraph{Trivialization of \(M_I^{p(\kappa)}\).}
    Actually, for any \(p(\kappa) \in \C(\kappa)\), we can identify \(M^{p(\kappa)}_I\) with \(M_I \otimes \C(\kappa)\) not only as \(\cG\)-graded vector spaces but also as \(R^{\textnormal{triv}}_\kappa\)-representations using the isomorphism
    \begin{equation}
        m_1 \mapsto m_1\,,\qquad m_2 \mapsto p(\kappa)^{-1}m_2
    \end{equation}
    for all homogeneous \(m \in M\). In particular, we can also obtain Table \ref{tab:short_multipletts_rep_deformed} from Table \ref{tab:short_multipletts_rep_kappa=1} by applying this isomorphism for \(M = V_1\), \(p(\kappa) = \kappa\) and rescaling.  
    
    \hidefromtoc
    \paragraph{Source-twisted coproduct.}
    \showintoc
    In \cite{bertle_pomoni_zhang_zoubos_hidden} the formulas \eqref{eq:rep_deformed_E} are obtained by twisting the original coproduct. As emphasized there, this twist was only defined on \(W\) and not universally. We can now make sense of it in a universal language. The resulting coproduct, however, turns out to differ slightly from the formulas above. Namely, it turns out that already this twisted coproduct is not coassociative.
    
    Recall that \(\kappa^{s}\) was defined as the multiplication by \(\kappa\) on source $1$ and by \(\kappa^{-1}\) on source $2$. In the algebra \(R_{\kappa}^{\textnormal{triv}}\), we may write 
    \be\label{eq:kappas}
        \kappa^{s} = \kappa(1_{(11)} + 1_{(12)}) + \kappa^{-1}(1_{(21)} + 1_{(22)}).
    \ee
    Observe that
    \be
        \Delta(\kappa^{s}) = \kappa^{s} \otimes_{\cG^2,\textnormal{h}} 1
    \ee
    since the same identity is true for the source projectors \(1_{[1]} = 1_{(11)} + 1_{(12)}\) and \(1_{[2]} = 1_{(21)} + 1_{(22)}\).

Consider
\be
    \mathcal{F} = \kappa^{s/2} \otimes_{\cG^2,\textnormal{h}} \kappa^{s/2},
\ee
where, formally speaking, taking the square root actually means that we pass to the quadratic extension \(R_{\kappa}^{\textnormal{triv}}[\kappa^{1/2}]\) and replace \(\kappa\) in \eqref{eq:kappas} by \(\kappa^{1/2}\). Conjugations by \(\cF\) will preserve tensors of \(R_\kappa^{\textnormal{triv}}\), so we do not mind this extension.
This element does not satisfy the twist cocycle condition, since the two expressions
\be
    &\mathcal{F}^{(12)}(\Delta \otimes 1)\mathcal{F} = \kappa^{s} \otimes_{\cG^2,\textnormal{h}} \kappa^{s/2} \otimes_{\cG^2,\textnormal{h}} \kappa^{s/2},
    \\&\mathcal{F}^{(23)}(1 \otimes \Delta)\mathcal{F} = \kappa^{s/2} \otimes_{\cG^2,\textnormal{h}} \kappa^{s} \otimes_{\cG^2,\textnormal{h}} \kappa^{s/2}
\ee
do not coincide.

Therefore, the twisted coproduct
\be
    \Delta_\cF(x) \coloneqq \cF \Delta(x) \cF^{-1} 
\ee
for \(x \in R_\kappa^{\textnormal{triv}}\) is not coassociative. Rather, it is coassociative up to conjugation by the 
coassociator
\be
    \Phi &= \mathcal{F}^{(23)}(1 \otimes \Delta)(\mathcal{F})(\mathcal{F}^{(12)}(\Delta \otimes 1)\mathcal{F})^{-1} = \kappa^{-s/2} \otimes_{\cG^2,\textnormal{h}} \kappa^{s/2} \otimes_{\cG^2,\textnormal{h}} 1 \\&= (1_{(11)} + 1_{(22)} + \kappa^{-s} (1_{(12)} + 1_{(21)})) \otimes_{\cG^2,\textnormal{h}} 1 \otimes_{\cG^2,\textnormal{h}} 1,
\ee
i.e.\ \((1 \otimes \Delta_\cF)\Delta_\cF(x) = \Phi\, (\Delta_\cF \otimes 1)\Delta_\cF(x)\, \Phi^{-1}\) holds.
The twisted coproduct \(\Delta_\cF\) is now given by 
\be
    &\Delta_\cF(\kappa^s) = \kappa^s \otimes_{\cG^2,\textnormal{h}} 1,
    \\&\Delta_\cF(\gamma) = \kappa^{s}\gamma \otimes_{\cG^2,\textnormal{h}} \kappa^{s}\gamma,
    \\&
    \Delta_\cF(E) = E \otimes_{\cG^2,\textnormal{h}}  \kappa^{s}\gamma + 1 \otimes_{\cG^2,\textnormal{h}} E,
    \\&\Delta_\cF(F) = F \otimes_{\cG^2,\textnormal{h}}  \kappa^{s}\gamma  + 1 \otimes_{\cG^2,\textnormal{h}} F,
    \\&
    \Delta_\cF(H) = H \otimes_{\cG^2,\textnormal{h}}  1 + 1 \otimes_{\cG^2,\textnormal{h}} H.
\ee
Here, \(\kappa^s\gamma=\gamma\kappa^{-s}\) maps \(m_1 \mapsto \kappa^{-1}m_2\) and \(m_2 \mapsto \kappa m_1\). This coincides with the coproduct from \cite{bertle_pomoni_zhang_zoubos_hidden} except on the operator \(\kappa^s\gamma\), where the above formulas would produce 
\begin{equation}
    \Delta_\cF(\kappa^s\gamma) = \kappa^{2s}\gamma \hot \kappa^s \gamma,    
\end{equation}
and it is this discrepancy that leads to the failure of coassociativity here. Nevertheless, the decomposition of the left ordered tensor products 
\be
    W^{\otimes_\cG L,\textnormal{left}} \coloneqq (\dots ((W \otimes_\cG W) \otimes_{\cG} W)\otimes_{\cG} \dots \otimes_{\cG} W) \otimes_{\cG} W
\ee
into finite-dimensional subrepresentations is the same as that of \(W^{\kappa,\otimes_\cG L}\).

In summary, in the language that we have developed in Section \ref{sec:construction}, the diagonal twist has a universal meaning, it is of quasi-Hopf type, and it describes the protected states. It does not, however, contain any information on the non-protected part of the spectrum, since the underlying ungraded algebra is still \(U(\fsl)\), whereas the two-site Hamiltonians \(-e_\kappa\) and \(-e_{\kappa^{-1}}\) are governed by the quantum groups \(U_\kappa(\fsl)\) and \(U_{\kappa^{-1}}(\fsl)\). The next step is therefore to deform the algebra itself.

\subsection{The dynamical coupling \(R_\kappa^{\textnormal{dyn}}\) of \(U_{\kappa}(\fsl)\) and \(U_{\kappa^{-1}}(\fsl)\)}\label{sec:dyn}

In the second step, we incorporate the local XXZ structure of the Hamiltonian. Since \(\mathcal{H}^{(L)}_\kappa\) acts as \(-e_\kappa\) at source \(1\) and as \(-e_{\kappa^{-1}}\) at source \(2\), a symmetry algebra should restrict to \(U_\kappa(\fsl)\) at source \(1\) and to \(U_{\kappa^{-1}}(\fsl)\) at source \(2\). In this subsection we construct the simplest \(\cG^2\)-graded Hopf algebra with this property. It is coassociative, and it is not obtained from \(R_{\kappa = 1}\) by a twist.
However, in order to make this construction multiplicative, it is necessary to change the tensor product structure. It turns out that ``trivializing'' the tensor product back to the one coming from gauge theory identifies the algebra with \(U_\kappa(\fsl)_{\cG/\Gamma}\). So this construction does not allow for the gauge theory tensor product and the \(\kappa \stackrel{\gamma}\leftrightarrow \kappa^{-1}\) structure to coexist at the same time.

\hidefromtoc
\paragraph{The object-graded Hopf algebra.}
Let us denote the generators of the algebras \(U_{\kappa}(\fg)\) and \(U_{\kappa^{-1}}(\fg)\) by \(\{E_1,F_1,K_1^{\pm 1}\}\) and \(\{E_2,F_2,K_2^{\pm 1}\}\) and consider both as Hopf algebras over the field \(\C(\kappa)\); see Section \ref{sec:sl2}. The defining relations are
\be
    &K_1E_1K_1^{-1} = \kappa^{2}E_1,&&K_1F_1K_1^{-1} = \kappa^{-2}F_1,&&[E_1,F_1] = \frac{K_1-K_1^{-1}}{\kappa - \kappa^{-1}},
    \\&K_2E_2K_2^{-1} = \kappa^{-2}E_2,&&K_2F_2K_2^{-1} = \kappa^{2}F_2,&&[E_2,F_2] = \frac{K_2-K_2^{-1}}{\kappa^{-1} - \kappa},
\ee
and the coproduct is given by
\be
    &\Delta(K_i) = K_i \otimes K_i,\\
    &\Delta(E_i) = E_i \otimes K_i + 1 \otimes E_i,\\
    &\Delta(F_i) = F_i \otimes 1 + K_i^{-1} \otimes F_i,
\ee
for \(i \in \{1,2\}\).

The assignment
\begin{equation}
    \gamma \colon U_{\kappa}(\fsl) \longrightarrow U_{\kappa^{-1}}(\fsl)\,,\qquad {\begin{matrix*}[l]E_1 \longmapsto E_2,\\ F_1 \longmapsto F_2,\\ K_1 \longmapsto K_2,\\ \kappa \longmapsto \kappa^{-1}
    \end{matrix*}}
\end{equation}
is a Hopf algebra isomorphism which is semi-linear with respect to the field automorphism \(\kappa \mapsto \kappa^{-1}\) of \(\C(\kappa)\). Consequently, we have an object graded weak Hopf algebra  
\begin{equation}\label{eq:object_graded_kappakappainv}
    \C \Z_2 \ltimes (U_{\kappa}(\fsl)_1 \oplus U_{\kappa^{-1}}(\fsl)_2).
\end{equation} 

\paragraph{Generators and relations.}
The object graded Hopf algebra from \eqref{eq:object_graded_kappakappainv} is naturally \((\Z_2 \times \Z_2)\)-graded by \(|E_i| = |F_i| = (e,\gamma)\), \(|K_i| = (e,e)\) and \(|\gamma| = (\gamma,\gamma)\). We can therefore attach to it an analogue of the previous \(\cG^2\)-graded Hopf algebra construction from Section \ref{sec:construction}, which is adjusted by the additional source data. 

Namely, consider now the \(\cG^2\)-graded algebra \(R_\kappa^{\textnormal{dyn}}\) generated by copies of \(p \in \C(\kappa), \gamma, E,F,K\) graded by the following squares  
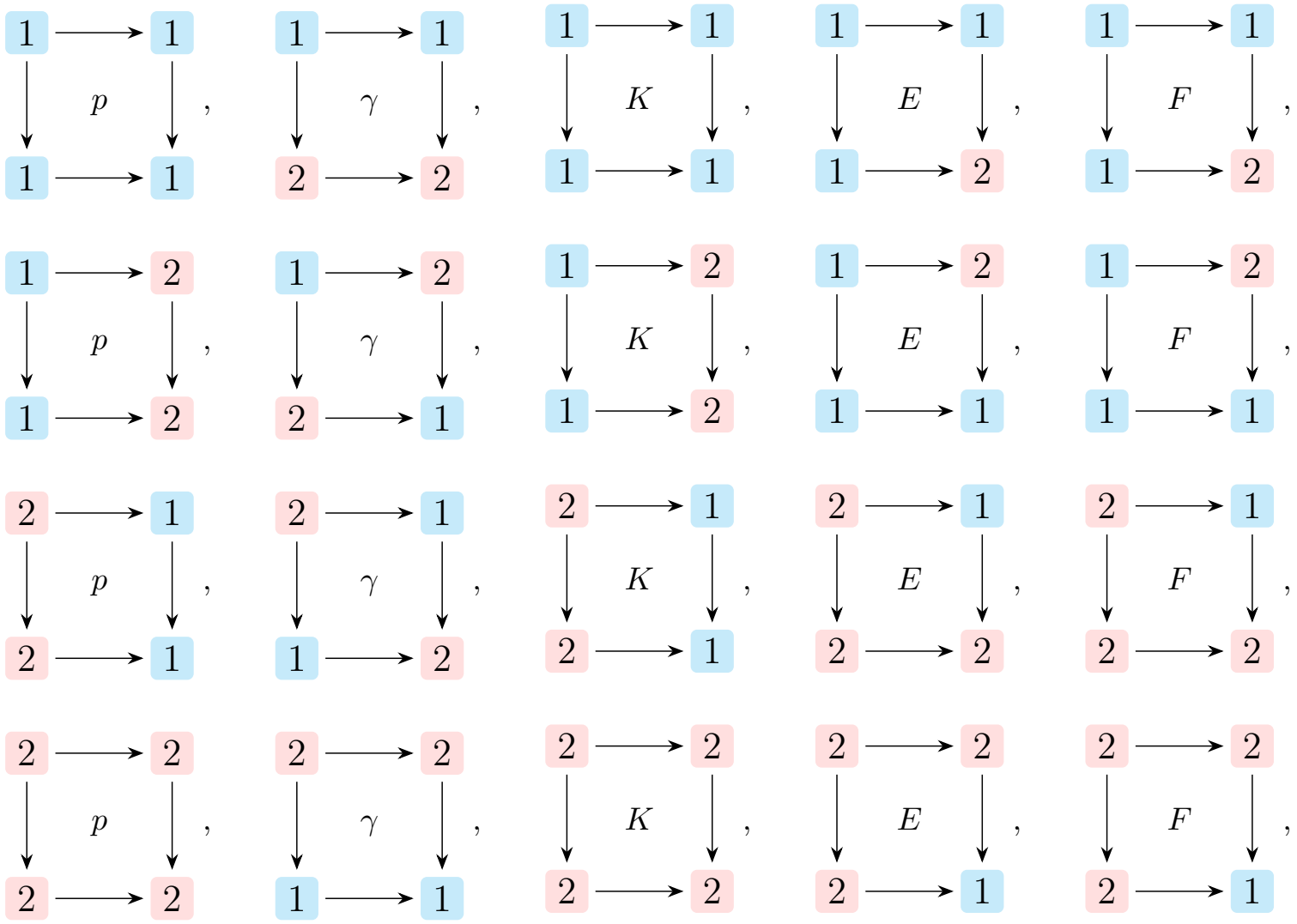
\begin{equation*}
\scalebox{0.7}{$
\begin{array}{ccccc}
\sq{1}{1}{1}{1}{p}\;,\quad & \sq{1}{1}{2}{2}{\gamma}\;,\quad & \sq{1}{1}{1}{1}{K}\;,\quad & \sq{1}{1}{1}{2}{E}\;,\quad & \sq{1}{1}{1}{2}{F}\;,\quad \\ \noalign{\vskip 14pt}
\sq{1}{2}{1}{2}{p}\;,\quad & \sq{1}{2}{2}{1}{\gamma}\;,\quad & \sq{1}{2}{1}{2}{K}\;,\quad & \sq{1}{2}{1}{1}{E}\;,\quad & \sq{1}{2}{1}{1}{F}\;,\quad \\ \noalign{\vskip 14pt}
\sq{2}{1}{2}{1}{p}\;,\quad & \sq{2}{1}{1}{2}{\gamma}\;,\quad & \sq{2}{1}{2}{1}{K}\;,\quad & \sq{2}{1}{2}{2}{E}\;,\quad & \sq{2}{1}{2}{2}{F}\;,\quad \\ \noalign{\vskip 14pt}
\sq{2}{2}{2}{2}{p}\;,\quad & \sq{2}{2}{1}{1}{\gamma}\;,\quad & \sq{2}{2}{2}{2}{K}\;,\quad & \sq{2}{2}{2}{1}{E}\;,\quad & \sq{2}{2}{2}{1}{F}\;,\quad
\end{array}$}
\end{equation*}
    where when a square starts with 1, the generators with index 1 are used, and when a square starts with 2, the generators with index 2 are used. 

    This is a Hopf algebroid \(A = R_\kappa^{\textnormal{dyn}}\) over \(\C(\kappa)^{\{1,2\}} = \C(\kappa)^2\). Physically, this base expresses that the coupling is not
a number but a function of the node as well, i.e.\ of \(\kappa\) at node \(1\) and
\(\kappa^{-1}\) at node \(2\). The modified tensor product below says
that a factor of \(\kappa\) turns into \(\kappa^{-1}\) when it is moved
through a bifundamental field. The source and target maps 
    \be
        s,t \colon \C(\kappa)^2 \to A
    \ee
    are defined by
    \be
        &s(p_1(\kappa),p_2(\kappa)) = p_1(\kappa)_{(11)} + p_1(\kappa)_{(12)} + p_2(\kappa^{-1})_{(21)} + p_2(\kappa^{-1})_{(22)},
        \\
        &t(p_1(\kappa),p_2(\kappa)) = p_1(\kappa)_{(11)} + p_2(\kappa)_{(12)} + p_1(\kappa^{-1})_{(21)} + p_2(\kappa^{-1})_{(22)}.
    \ee
    These are chosen such that \(t(p,p) = s(p,p)\) and we write 
    \be
        p(\kappa^{s}) = t(p,p) = s(p,p) = p(\kappa)_{(11)} + p(\kappa)_{(12)} + p(\kappa^{-1})_{(21)} + p(\kappa^{-1})_{(22)}
    \ee
    in accordance with Section \ref{sec:triv} and \cite{bertle_pomoni_zhang_zoubos_hidden}, where this notation is used for \(p(\kappa) = \kappa^{\pm 1}\). In the following, \(\otimes^s_{\cG^2,\textnormal{h}}\) and \(\otimes^s_{\cG}\) denote the tensor products using the bimodule structure induced by \(s\) and \(t\), i.e.\ 
    \be
         t(p_1,p_2)a \otimes_\bullet^s b = a \otimes_\bullet^s s(p_1,p_2)b.
    \ee
    They differ from the usual tensor products over \(\C(\kappa)\), as they are bilinear under rational functions of \(\kappa^s\): 
    \be
        p(\kappa^s)a \otimes_\bullet^s b = a \otimes_\bullet^s p(\kappa^s)b.
    \ee
    
    Using again the averaged generators 
    \be
        a = a_{(11)} + a_{(12)} + a_{(21)} + a_{(22)}
    \ee
    for \(a \in \{\gamma,K,E,F\}\), the relations can be read off from the graded components of \(\gamma^2 = 1\), \(\gamma a = a \gamma\) for \(a \in \{\kappa^s,E,F,K\}\), and 
    \be
        &KE K^{-1} = \kappa^{2s} E,&&KF K^{-1} = \kappa^{-2s} F,&& [E,F] = d(\kappa^{s}) (K-K^{-1}),
    \ee
    where 
    \be 
        d(\kappa) = \frac{1}{\kappa - \kappa^{-1}}.
    \ee

    \paragraph{The coproduct.}
    The coproduct can be read off from the graded components of 
    \begin{equation}
        \begin{split}
            &\Delta(p(\kappa^s)) = p(\kappa^s) \otimes^s_{\cG^2,\textnormal{h}} 1 = 1 \otimes^s_{\cG^2,\textnormal{h}} p(\kappa^s),\\
            &\Delta(\gamma) = \gamma \otimes^s_{\cG^2,\textnormal{h}} \gamma,\\
            &\Delta(K) = K \otimes^s_{\cG^2,\textnormal{h}} K,\\
            &\Delta(E) = E \otimes^s_{\cG^2,\textnormal{h}} K\gamma  + 1 \otimes^s_{\cG^2,\textnormal{h}} E,\\
            &\Delta(F) = F \otimes^s_{\cG^2,\textnormal{h}} \gamma  + K^{-1} \otimes^s_{\cG^2,\textnormal{h}} F.
        \end{split}
    \end{equation}
    The multiplicativity follows from 
    \be
        &\Delta(E) \Delta(F) - \Delta(F) \Delta(E) 
        \\&= (E \otimes_{\cG^2,\textnormal{h}}^s K\gamma + 1 \otimes^s_{\cG^2,\textnormal{h}} E) (F \otimes^s_{\cG^2,\textnormal{h}} \gamma + K^{-1} \otimes^s_{\cG^2,\textnormal{h}} F)
        \\&- (F \otimes^s_{\cG^2,\textnormal{h}} \gamma + K^{-1} \otimes^s_{\cG^2,\textnormal{h}} F) (E \otimes^s_{\cG^2,\textnormal{h}} K\gamma + 1 \otimes^s_{\cG^2,\textnormal{h}} E)
        \\& = [E,F] \otimes^s_{\cG^2,\textnormal{h}} K + EK^{-1} \otimes^s_{\cG^2,\textnormal{h}} K\gamma F + F \otimes^s_{\cG^2,\textnormal{h}} E \gamma 
        \\&- F \otimes^s_{\cG^2,\textnormal{h}} \gamma E - K^{-1}E \otimes^s_{\cG^2,\textnormal{h}} FK\gamma + K^{-1} \otimes^s_{\cG^2,\textnormal{h}} [E,F]
        \\& = d(\kappa^{s})(K - K^{-1}) \otimes^s_{\cG^2,\textnormal{h}} K + \kappa^{2s}K^{-1}E \otimes^s_{\cG^2,\textnormal{h}}  \kappa^{-2s} FK\gamma  
        \\&- K^{-1}E \otimes^s_{\cG^2,\textnormal{h}}  FK\gamma  + K^{-1} \otimes^s_{\cG^2,\textnormal{h}}  d(\kappa^{s})(K - K^{-1})
        \\&=d(\kappa^{s}) (K \otimes^s_{\cG^2,\textnormal{h}} K - K^{-1} \otimes^s_{\cG^2,\textnormal{h}} K^{-1})
        \\&=\Delta([E,F]),
    \ee
    where we used \(\gamma^2 = 1\), the fact that \(\gamma\) commutes with \(E\), \(F\) and \(K\), and the \(\kappa^s\)-bilinearity of \(\otimes^s_{\cG^2,\textnormal{h}}\). Similarly, we have
    \be
        &\Delta(K)\Delta(E)\Delta(K^{-1}) = \kappa^{2s}E \otimes^s_{\cG^2,\textnormal{h}} K\gamma + 1 \otimes^s_{\cG^2,\textnormal{h}} \kappa^{2s}E = \Delta(\kappa^{2s}E),
        \\&\Delta(K)\Delta(F)\Delta(K^{-1}) = \kappa^{-2s}F \otimes^s_{\cG^2,\textnormal{h}} \gamma + K^{-1} \otimes^s_{\cG^2,\textnormal{h}} \kappa^{-2s}F = \Delta(\kappa^{-2s}F),
    \ee
    again using \(\kappa^s\)-bilinearity of \(\otimes^s_{\cG^2,\textnormal{h}}\).

    \paragraph{Representation theory.}
    Consider the fundamental representations of \(U_{\kappa}(\fsl)\) and \(U_{\kappa^{-1}}(\fsl)\) respectively, and observe that the semi-linear map \(\gamma\) which identifies their standard bases intertwines these two. We equip them with the previous \(\Z_2\)-grading. Then we produce the groupoid-graded representation \(W\) as before. It is spanned by \(X_1,X_2,Z_1,Z_2\) over \(\C(\kappa)\).
    
    Let us note that 
    \be
        &v  \otimes^s_{\cG} X_1  \otimes^s_{\cG} p(\kappa^{-1}) w = v  \otimes^s_{\cG} X_1  \otimes^s_{\cG} p(\kappa^{s})w 
        \\&= v  \otimes^s_{\cG} p(\kappa^{s})X_1  \otimes^s_{\cG} w = v \otimes^s_{\cG} p(\kappa)X_1  \otimes^s_{\cG} w 
    \ee
    holds for any \(p \in \C(\kappa)\) and any \(v,w\) for which the expression is defined, where we note that \(w\) has source \(2\), where \(\kappa^s\) acts as \(\kappa^{-1}\), while \(X_1\) has source \(1\). A similar statement holds for \(X_2\). So if we move \(\kappa\) past \(X_i\), \(i \in \{1,2\}\), in the \(\otimes_{\cG}^s\)-tensor product, its power gets inverted.
    For instance, this implies
    \be
        K \cdot (X_1 \otimes_\cG^s X_2)  = \kappa X_1 \otimes^s_{\cG} \kappa^{-1} X_2 = \kappa^2 X_1 \otimes^s_\cG X_2.
    \ee
    In the following, we use the abbreviation \(v_1 \otimes_{\cG}^s v_2 \otimes_{\cG}^s \dots = v_1v_2\cdots\) for \(v_1,v_2,\dots \in \{X_1,X_2,Z_1,Z_2\}\) again, where one should now keep in mind that this dynamical tensor product is meant.
    
    Using the observations above and the coproduct formula, we can again calculate the decomposition of the double and threefold tensor product into irreducible subrepresentations, which is summarized in Table \ref{tab:short_multipletts_rep_kappakappainv}. We can observe that the bases look precisely like the bases for \(U_{\kappa}(\fg)\) from Table \ref{tab:short_multipletts_Uqsl2} at source 1 and as the ones for \(U_{\kappa^{-1}}(\fg)\) at source 2. In particular, the transition between sources 1 and 2 via \(X\)'s is precisely cancelled by the use of the dynamical tensor product \(\otimes_{\cG}^s\).
    \begin{table}
    \centering
    \begin{tabular}{|c|c|c|c|}
        \hline
         \(L\) & \(d\) & Basis at source 1 & Basis at source 2 \\\hline 
         2 & 3 & \(\begin{array}{c}X_{1}X_{2}\\\kappa^{-1}X_{1}Z_2+Z_1X_{1}\\Z_1Z_1
         \end{array}\) & \(\begin{array}{c}X_{2}X_{1}\\\kappa X_{2}Z_1+Z_2X_{2}\\Z_2Z_2
         \end{array}\) \\ \hline 
         2 & 1 & \(\kappa X_{1}Z_2- Z_1X_{1}\) & \(\kappa^{-1} X_{2}Z_1- Z_2X_{2}\)\\
         \hline
         3 & 4 & \(\begin{array}{c} 
         X_{1}X_{2}X_{1}
         \\ \kappa^{-1} X_{1}X_{2}Z_1 + X_{1}Z_2X_{2} + \kappa Z_1X_{1}X_{2}
         \\ \kappa^{-1} X_{1}Z_2Z_2 + Z_1X_{1}Z_2 + \kappa Z_1Z_1X_{1}
         \\ Z_1Z_1Z_1
         \end{array}\) & \(\begin{array}{c} 
         X_{2}X_{1}X_{2}
         \\ \kappa X_{2}X_{1}Z_2 +  X_{2}Z_1X_{1} + \kappa^{-1}Z_2X_{2}X_{1}
         \\ \kappa X_{2}Z_1Z_1 + Z_2X_{2}Z_1 + \kappa^{-1} Z_2Z_2X_{2}
         \\ Z_2Z_2Z_2
         \end{array}\)
         \\ \hline 3 & 2 & \(\begin{array}{c}
              \kappa X_1X_2Z_1 - X_1Z_2X_2
              \\ \kappa Z_1X_1Z_2 - Z_1Z_1X_1
         \end{array}\) & \(\begin{array}{c}
              \kappa^{-1}X_2X_1Z_2 - X_2Z_1X_1
              \\ \kappa^{-1}Z_2X_2Z_1 - Z_2Z_2X_2
         \end{array}\)
         \\ \hline 3& 2& \(\begin{array}{c}
              \kappa X_1Z_2X_2 - Z_1X_1X_2
              \\ \kappa X_1Z_2Z_2 - Z_1X_1Z_2
         \end{array}\) & \(\begin{array}{c}
              \kappa^{-1}X_2Z_1X_1 - Z_2X_2X_1
              \\ \kappa^{-1}X_2Z_1Z_1 - Z_2X_2Z_1
              \end{array}\)
         \\\hline 
    \end{tabular}
    \caption{Decomposition of \(W^{\otimes_{\cG}^s L}\) for \(L = 2,3\) into irreducible subrepresentations of dimension \(d + d\).}
    \label{tab:short_multipletts_rep_kappakappainv}
    \end{table}

    \paragraph{Explicit calculations.}
    Let us go through some of the calculations that go into Table \ref{tab:short_multipletts_rep_kappakappainv} at source 1 for convenience. The source two vectors are then obtained by applying \(\gamma\), for which one should keep in mind that it inverts the power of all \(\kappa\)'s. Keep also in mind that
    \be 
        &KX_1 = \kappa X_1, && \quad && KZ_1 = \kappa^{-1} Z_1,\\ 
        &KX_2 = \kappa^{-1} X_2, && \quad && KZ_2 = \kappa Z_2,\\
        &K\gamma X_1 = \kappa^{-1} X_2, && \quad && K\gamma Z_1 = \kappa Z_2,\\ 
        &K\gamma X_2 = \kappa X_1, && \quad && K\gamma Z_2 = \kappa^{-1} Z_1
    \ee
    hold.
    
    The non-trivial vector of the triplet for \(L = 2\) is given by
    \be
        &E(Z_1Z_1) = (\sigma^+ \otimes^s_{\cG^2,\textnormal{h}} \kappa^{\sigma^3}\gamma + 1 \otimes^s_{\cG^2,\textnormal{h}} \sigma^+)Z_1Z_1 =  X_1(\kappa Z_2) +  Z_1X_1
        \\&= \kappa^{-1}X_1Z_2 + Z_1X_1. 
    \ee
    The singlet should be annihilated by \(E\) and \(F\), which for \(E\) indeed follows from
    \be
        &E(\kappa X_1Z_2-Z_1X_1) = (\sigma^+ \otimes_{\cG^2,\textnormal{h}}^s \kappa^{\sigma^3}\gamma + 1 \otimes_{\cG^2,\textnormal{h}}^s \sigma^+)(\kappa X_1Z_2-Z_1X_1) 
        \\&= \kappa X_1X_2 - X_1(\kappa^{-1}X_2) = \kappa(X_1X_2 - X_1X_2) = 0
    \ee
    and similarly for \(F\).
    Furthermore, \(K\) should act as the identity, which indeed holds since
    \be
        K(\kappa X_1Z_2-Z_1X_1) &= (\kappa^{\sigma^3} \otimes_{\cG^2,\textnormal{h}}^s \kappa^{\sigma^3})(\kappa X_1Z_2-Z_1X_1) \\&= \kappa (\kappa X_1)(\kappa Z_2) - (\kappa^{-1}Z_1)(\kappa X_1) 
         = \kappa X_1Z_2-Z_1X_1.
    \ee

    Let us pass to \(L = 3\). 
    The symmetric representation is spanned by \(Z_1Z_1Z_1\), its image under \(E\),
    \begin{equation}
        \begin{split}
            &X_1(\kappa Z_2)(\kappa Z_2) + Z_1X_1(\kappa Z_2) + Z_1 Z_1 X_1
            \\& = \kappa^{-1} ( \kappa^{-1} X_1Z_2Z_2 + Z_1X_1Z_2 + \kappa Z_1Z_1X_1),
        \end{split}
    \end{equation}
    as well as \(X_1X_2X_1\) and its image under \(F\),
    \begin{equation}
        \begin{split}
        &(\kappa^{-1} X_1)(\kappa X_2)Z_1 +  (\kappa^{-1}X_1)Z_2X_2  + Z_1X_1X_2
        \\&=\kappa^{-1} (\kappa^{-1} X_1X_2Z_1 + X_1Z_2X_2 + \kappa Z_1X_1X_2).
        \end{split}
    \end{equation}
    The two-dimensional subrepresentations inside the triple tensor product can now be calculated using coassociativity. For instance, the first is spanned by
    \be
        &\kappa X_1X_2Z_1 - X_1Z_2X_2 = X_1(\kappa^{-1} X_2Z_1-Z_2X_2),
        \\&\kappa Z_1X_1Z_2 - Z_1Z_1X_1 = Z_1(\kappa X_1Z_2-Z_1X_1),
    \ee
    since the action of \(E\) and \(F\) on the last two tensor factors is trivial.

    \paragraph{The dynamically doubled XXZ spin chain.}
    If we consider the Hamiltonian \(\mathcal{H}_\kappa^{(L)}\) over the tensor product \(\otimes^s_{\cG}\), it is actually invariant under the action of \(R_{\kappa}^{\textnormal{dyn}}\). However, over this tensor product, \(\mathcal{H}_\kappa^{(L)}\) also turns essentially into a doubled XXZ spin chain, as we will make precise at the end of this subsection.
    
    More precisely, let \(e_{\kappa^s}\) be the operator on \(W \otimes^s_{\cG} W\) which acts as \(e_\kappa\) on the tensors of source \(1\) and as \(e_{\kappa^{-1}}\) on the tensors of source \(2\) with respect to the bases \((X_1X_2,X_1Z_2,Z_1X_1,Z_1Z_1)\) and \((X_2X_1,X_2Z_1,Z_2X_2,Z_2Z_2)\) respectively. Consider
    \be
        \mathcal{H}_{\textnormal{dyn}}^{(L)} \coloneqq -\sum_{j = 1}^{L-1} \left(\id^{\otimes_{\cG}^s (j-1)} \otimes_{\cG}^s e_{\kappa^{s}} \otimes_{\cG}^s \id^{\otimes^s_{\cG} (L- j-1)}\right)
    \ee
    on \(W^{\otimes_{\cG}^s L}\). Then the fact that
    \be
        \relax [e_{\kappa^{s}},\Delta(x)] = 0
    \ee
    holds for all \(x \in R_\kappa^{\textnormal{dyn}}\) implies that
    \be
        \relax [\mathcal{H}_{\textnormal{dyn}}^{(L)},\Delta^{(L)}(x)] = 0
    \ee
    by coassociativity. 

    However, since \(\mathcal{H}_{\textnormal{dyn}}^{(L)}\) uses the dynamical tensor product, it differs from the Hamiltonian \(\mathcal{H}_{\kappa}^{(L)}\) from \eqref{eq:H_kappa} we actually want to study, even though the two are given by formally identical expressions. For instance, on the last two tensor factors of \(X_1X_2Z_1\) both act with \(-e_{\kappa^{-1}}\), but
    \be
        X_1 \otimes^s_{\cG} (\kappa^{-1}X_2Z_1 - Z_2X_2) = \kappa X_1X_2Z_1 - X_1Z_2X_2,
    \ee
    whereas \(\mathcal{H}_{\kappa}^{(3)}\) produces \(\kappa^{-1} X_1X_2Z_1 - X_1Z_2X_2\).

    In summary, \(R_\kappa^{\textnormal{dyn}}\) captures the local structure of the Hamiltonian completely and for all states, not only for the protected ones, but it does so with respect to the \(\kappa\)-dynamical tensor product \(\otimes^s_{\cG}\), for which the parameter is fixed along the chain. In the gauge theory the parameter changes whenever one passes a field \(X\), and it is precisely this feature which makes the spectrum of \(\mathcal{H}^{(L)}_\kappa\) different from the one of the XXZ spin chain. In order to keep the tensor product of the gauge theory and achieve local Hopf symmetry, we have to give up coassociativity, in accordance with the expectation of \cite{bertle_pomoni_zhang_zoubos_hidden} that the symmetry away from the orbifold point is of quasi-Hopf type.

    \paragraph{Identification with \(U_\kappa(\fsl)_{\cG/\Gamma}\).}
    \showintoc  
    The fact that Table \ref{tab:short_multipletts_rep_kappakappainv} resembles just the decoupled representation theory of \(U_{\kappa}(\fsl)\) at 1 and \(U_{\kappa^{-1}}(\fsl)\) at 2 from Table \ref{tab:short_multipletts_Uqsl2} is no coincidence. From the general theory of Section \ref{sec:construction}, we know that the representation theory of \(U_{\kappa}(\fsl)_{\cG/\Gamma}\) would essentially be just the doubled representation theory of \(U_\kappa(\fsl)\), and, as we will now explain,  \(U_{\kappa}(\fsl)_{\cG/\Gamma}\) and \(R_\kappa^{\textnormal{dyn}}\) can in fact be identified by applying the semi-linear automorphism mapping \(\kappa\) to \(\kappa^{-1}\) precisely at source 2.

    In fact, the latter automorphism of \(\C(\kappa)^I \cong \C(\kappa)_1 \oplus \C(\kappa)_2\) induces an isomorphism of the subfields \(\phi \colon \C(\kappa) \to \C(\kappa^s)\) which identifies \(\otimes_{\cG^2,\textnormal{h}}\) with \(\otimes_{\cG^2,\textnormal{h}}^s\). From the generators and relations as well as the coproduct of \(R_\kappa^{\textnormal{dyn}}\), it is clear that mapping 
    the underlying \(U_\kappa(\fsl)\)-generators of \(R_\kappa^{\textnormal{dyn}}\) and \(U_{\kappa}(\fsl)_{\cG/\Gamma}\) onto each other defines a \(\phi\)-equivariant identification of \(\cG^2\)-graded Hopf algebras. 
   
    \subsection{The bar-twisted \(\cG^2\)-graded quasi-Hopf algebra \(R_\kappa^{\textnormal{quasi}}\)}\label{sec:quasi}

    In the third step we return to the tensor product \(\otimes_{\cG}\) of the gauge theory and construct a coproduct which makes at least \(\mathcal{H}_{\kappa}^{(2)}\) Hopf invariant, i.e.\ which makes \(e_\kappa\) invariant at source 1 and \(e_{\kappa^{-1}}\) invariant at source 2. This is achieved by a twist which, in contrast to the one of Section \ref{sec:triv}, is not diagonal, but built from the quasi-\(R\)-matrix of \(U_\kappa(\fsl)\). It is the most complex of the three deformations and the one closest to the gauge theory.

    \hidefromtoc
    \paragraph{The twist and the twisted \(\cG^2\)-graded quasi-Hopf algebra.}
    Let us start now with \(U_{\kappa}(\fg)_{\cG/\Gamma}\), i.e.\ the \(\cG^2\)-graded Hopf algebra obtained from \(U_\kappa(\fg)\) with the grading \(|E| = |F| = (e,\gamma)\), and \(|K| = (e,e)\), using the construction of Section \ref{sec:construction}. In contrast to the previous section, all tensor products in the following are now again the usual ones over \(\C(\kappa)\). 

    Let 
    \be\label{eq:Theta_groupoid}
        \Theta_{\cG/\Gamma} \coloneqq \sum_{(\Theta)}\rho_{\textnormal{right}}(\Theta_{(1)})\rho_{\textnormal{left}}(\Theta_{(2)}) = \sum_{n=0}^{\infty} \kappa^{\frac{n(n-1)}{2}} \frac{(\kappa - \kappa^{-1})^n}{[n]_\kappa!}\,  E^n \otimes_{\cG^2,\textnormal{h}} \gamma^n F^n
    \ee
    be the groupoid version of the quasi-\(R\)-matrix \(\Theta = \sum_{(\Theta)}\Theta_{(1)} \otimes \Theta_{(2)}\) and define the twist 
    \be
        T &\coloneqq (1_{(11)} + 1_{(12)}) \otimes_{\cG^2,\textnormal{h}} 1 + \Theta_{\cG/\Gamma}\, ((1_{(21)} + 1_{(22)}) \otimes_{\cG^2,\textnormal{h}} 1)
        \\&=(1_{(11)} + 1_{(12)}) \otimes_{\cG^2,\textnormal{h}} 1 + \sum_{n=0}^{\infty} \kappa^{\frac{n(n-1)}{2}} \frac{(\kappa - \kappa^{-1})^n}{[n]_\kappa!}  \left(E_{(21)}^n  + E_{(22)}^n\right) \otimes_{\cG^2,\textnormal{h}} \gamma^n F^n,
    \ee
    where we clarify that \(E_{(2j)}^n\), \(j \in \{1,2\}\), denotes the component of \(E^n\) whose source arrow is \((2j)\), not \((E_{(2j)})^n\), which would be 0 for \(n > 1\). In words, \(T\) is trivial on tensors of source \(1\) and coincides with \(\Theta_{\cG/\Gamma}\) on tensors of source \(2\). On \(W \otimes_{\cG} W\) we simply have 
    \be\label{eq:groupoid_theta_on_fundamental}
        \Theta_{\cG/\Gamma} = 1 + (\kappa - \kappa^{-1})E \otimes_{\cG^2,\textnormal{h}} \gamma F.
    \ee

    The \(\cG^2\)-graded quasi-Hopf algebra obtained by twisting with \(T\), i.e.\ \(U_\kappa(\fg)_{\cG/\Gamma}\) equipped with the coproduct 
    \be
        \Delta_T(x) \coloneqq T\Delta_{\cG/\Gamma}(x)T^{-1}\,,\qquad x\in  U_\kappa(\fg)_{\cG/\Gamma}
    \ee
    will be denoted by \(R^{\textnormal{quasi}}_\kappa\); see the last paragraph of Section \ref{sec:arrow_groupoids} for details on how this coproduct is understood. By Section \ref{sec:sl2},  \(\Delta_T(a_{[1]}) = \Delta_{\cG/\Gamma}(a_{[1]})\)  and \(\Delta_T(a_{[2]}) = \bD_{\cG/\Gamma}(a_{[2]})\)
    for any element \(a \in U_\kappa(\fsl)\). In particular, it commutes with \(e_\kappa\) at source \(1\) and with \(e_{\kappa^{-1}}\) at source \(2\), so that
    \be
        [\Delta_T(x),\mathcal{H}^{(2)}_{\kappa}] = 0
    \ee
    holds for all \(x \in R_\kappa^{\textnormal{quasi}}\).
    
    Let us note that this quasi-Hopf algebra is indeed far from being coassociative. Its left-ordered coproduct
    \be\label{eq:left_ordered_quasi_Hopf}
         \Delta_T^{(L),\textnormal{left}}(x) &= (\Delta_T \hot \id^{\otimes_{\cG^2,\textnormal{h}} (L-2)}) \Delta_T^{(L-1),\textnormal{left}}(x) = \dots 
         \\&= (\Delta_T \otimes_{\cG^2,\textnormal{h}} \id^{\otimes_{\cG^2,\textnormal{h}} (L-2)}) (\Delta_T \otimes_{\cG^2,\textnormal{h}} \id^{\otimes_{\cG^2,\textnormal{h}} (L-3)}) \dots \Delta_T(x)
    \ee
    is in fact \(\Delta^{(L)}_{\cG/\Gamma}\) and \(\bD^{(L)}_{\cG/\Gamma}\) at sources 1 and 2 respectively, while the right-ordered coproduct 
    \be\label{eq:right_ordered_quasi_Hopf}
         \Delta_T^{(L),\textnormal{right}}(x) &= (\id^{\otimes_{\cG^2,\textnormal{h}} (L-2)}\hot\Delta_T) \Delta_T^{(L-1),\textnormal{right}}(x) = \dots 
         \\&=(\id^{\otimes_{\cG^2,\textnormal{h}} (L-2)} \otimes_{\cG^2,\textnormal{h}} \Delta_T) (\id^{\otimes_{\cG^2,\textnormal{h}} (L-3)} \otimes_{\cG^2,\textnormal{h}} \Delta_T) \dots \Delta_T(x)
    \ee
    is very complicated. It switches between \(\Delta_{\cG/\Gamma}\) and \(\bD_{\cG/\Gamma}\) every time one passes a tensor factor of degree \(\gamma\).

    Let us note that the combination of \(\gamma\) with the bar-involution of Section \ref{sec:sl2} is compatible with \(\Delta_T\) and exchanges sources 1 and 2, so in the following, we can focus on source 1 calculations only since we recover the source 2 results through this symmetry.

    \paragraph{The coassociator.}
    The coassociator of \(R_\kappa^{\textnormal{quasi}}\) will be central in order to relate back to the Hamiltonian \(\mathcal{H}_\kappa^{(L)}\).
Physically, the failure of coassociativity means that the action of a
generator on three sites depends on whether sites \((12)\) or \((23)\)
are grouped first. Recall that the coassociator of a quasi-Hopf algebra compares the two ways in which the symmetry acts on three tensor factors, and we will see later that it will provide control over the difference between \(\mathcal{H}_\kappa^{(L)}\) and a (twisted) XXZ Hamiltonian.

    Since we are dealing with a \(\cG^2\)-graded quasi-Hopf algebra obtained by twisting, we can obtain the two orderings \eqref{eq:left_ordered_quasi_Hopf} and \eqref{eq:right_ordered_quasi_Hopf} of the coproduct from each other via conjugation
    \be
        \Delta_T^{(L),\textnormal{right}}(x) = \Phi^{(L)} \Delta_T^{(L),\textnormal{left}}(x) \Phi^{(L),-1}.
    \ee
    For instance, the usual coassociator is given by  
    \be\label{eq:coassociator_and_Theta}
        \Phi = \Phi^{(3)} &= (1_{(11)} + 1_{(22)}) \otimes_{\cG^2,\textnormal{h}} 1 \otimes_{\cG^2,\textnormal{h}} 1 
        \\&+ 1_{(12)} \otimes_{\cG^2,\textnormal{h}} \Theta_{\cG/\Gamma} + 1_{(21)} \otimes_{\cG^2,\textnormal{h}} \Theta_{\cG/\Gamma}^{-1}.
    \ee
    We will be interested in the general quantity \(\Phi^{(L)}\).

    By repeating calculations known for quasi-Hopf algebras in our \(\cG^2\)-graded setup, there are three convenient ways to describe the \(\Phi^{(L)}\) in general, where in the following we write \(\Delta =\Delta_{\cG/\Gamma}\), \(\Delta^{(1)} = \id\), \(\Delta^{(2)} = \Delta\), \(\Phi^{(2)} = 1\), and \(\overrightarrow{\prod}\) (resp.\ \(\overleftarrow{\prod}\)) denote the products in which the index increases (resp.\ decreases), from left to right: 
    \begin{enumerate}
        \item Immediately from the twist using the original untwisted coproduct by
        \be
            \Phi^{(L)} = T^{(L),\textnormal{right}} \cdot \left(T^{(L),\textnormal{left}}\right)^{-1}
        \ee
        for 
        \be
            &T^{(L),\textnormal{right}} = \overrightarrow{\prod_{k = 1}^{L-1}} \left(\id^{\otimes (L-k-1)} \otimes_{\cG^2,\textnormal{h}} (\id \otimes_{\cG^2,\textnormal{h}} \Delta^{(k)})(T)\right),
            \\&T^{(L),\textnormal{left}} = \overrightarrow{\prod_{k = 1}^{L-1}} \left((\Delta^{(k)}\otimes_{\cG^2,\textnormal{h}} \id)(T) \otimes_{\cG^2,\textnormal{h}} \id^{\otimes (L-k-1)}\right).
        \ee
        Indeed, one can easily show that the identities
        \be
            &\Delta_T^{(L),\textnormal{right}}(x) = T^{(L),\textnormal{right}}\Delta^{(L)}(x)(T^{(L),\textnormal{right}})^{-1},
            \\&\Delta_T^{(L),\textnormal{left}}(x) = T^{(L),\textnormal{left}}\Delta^{(L)}(x)(T^{(L),\textnormal{left}})^{-1}
        \ee
        hold by induction.
        
        \item From the coassociator \(\Phi\) as 
        \be
            \Phi^{(L)} = \overrightarrow{\prod_{k = 1}^{L-2}}\left(\Delta_T^{(k),\textnormal{left}} \otimes \id \otimes \Delta_T^{(L-k-1),\textnormal{right}}\right) \Phi.
        \ee
        \item Recursively from either
        \be
            \Phi^{(L)} &= \left((\id^{\otimes (L-2)} \otimes \Delta_T)\Phi^{(L-1)}\right) \left((\Delta_T^{(L-2),\textnormal{left}} \otimes \id \otimes \id)\Phi\right)
            \\&= \overleftarrow{\prod_{j = 1}^{L-2}} \left(1^{\otimes (j-1)} \otimes (\id \otimes \Delta_T^{(L-j-1),\textnormal{right}} \otimes \id)(\Phi)\right) (\Phi^{(L-1)} \otimes 1).
        \ee
    \end{enumerate}
        
    \paragraph{The twisted \(R\)-matrix and the quasi-Yang-Baxter equation.}
    By Section \ref{sec:construction}, the \(\cG^2\)-graded Hopf algebra \(U_\kappa(\fg)_{\cG/\Gamma}\) is, after adjoining \(\kappa^{1/2}\), quasi-triangular with the universal \(R\)-matrix
    \be
        R_{\cG/\Gamma} = \sum_{(R)}\rho_{\textnormal{right}}(R_{(1)})\rho_{\textnormal{left}}(R_{(2)}) = \mathcal{K}_{\cG/\Gamma}\Theta_{\cG/\Gamma},
    \ee
    where \(\mathcal{K}_{\cG/\Gamma} = \kappa^{H \otimes_{\cG^2,\textnormal{h}} H/2}\) and we used the \(R\)-matrix \(R\) of \(U_\kappa(\fg)\); see Section \ref{sec:sl2}. Note that \(R\) has indeed total degree \((e,e)\), since \(|E^n||F^n| = (e,\gamma^{2n}) = (e,e)\). 
    
    As for ordinary quasi-Hopf algebras \cite{drinfeld_quasi_hopf}, the twisted \(\cG^2\)-graded quasi-Hopf algebra \(R_\kappa^{\textnormal{quasi}}\) inherits this quasi-triangular structure. More precisely, \(R^{\textnormal{quasi}}_\kappa\) has the universal \(R\)-matrix
    \be\label{eq:R_T}
        R_T \coloneqq T^{21}R_{\cG/\Gamma}T^{-1} &= R_{\cG/\Gamma}\,((1_{(11)} + 1_{(12)}) \otimes_{\cG^2,\textnormal{h}} 1) 
        \\&+ \Theta^{21}_{\cG/\Gamma}\mathcal{K}_{\cG/\Gamma}\, ((1_{(21)} + 1_{(22)}) \otimes_{\cG^2,\textnormal{h}} 1).
    \ee
    Here, \(T^{21} = \beta_{\textnormal{h}} T \beta_{\textnormal{h}}\), where \(\beta_{\textnormal{h}}\) is the horizontal braiding of \(\Vect_{\cG^2/(\Gamma \times \Gamma)}\), is obtained from \(T\) by replacing \(\Theta_{\cG/\Gamma}\) with 
    \be
        \Theta^{21}_{\cG/\Gamma} \coloneqq \sum_{(\Theta)}\rho_{\textnormal{right}}(\Theta_{(2)})\rho_{\textnormal{left}}(\Theta_{(1)}) = \sum_{n=0}^{\infty} \kappa^{\frac{n(n-1)}{2}} \frac{(\kappa - \kappa^{-1})^n}{[n]_\kappa!}\,  F^n \otimes_{\cG^2,\textnormal{h}} \gamma^n E^n,
    \ee
    and we used that \(R_{\cG/\Gamma}\Theta_{\cG/\Gamma}^{-1} = \mathcal{K}_{\cG/\Gamma}\). In words, \(R_T\) is \(R_{\cG/\Gamma} = \mathcal{K}_{\cG/\Gamma}\Theta_{\cG/\Gamma}\) on tensors of source \(1\) and \(\Theta^{21}_{\cG/\Gamma}\mathcal{K}_{\cG/\Gamma}\) on tensors of source \(2\). The latter is precisely the groupoidification of the universal \(R\)-matrix of \(U_\kappa(\fsl)\) equipped with the bar-coproduct \(\bD\).
    
    In particular, we have that
    \be
        R_T\Delta_T(x) = \Delta_T^{\textnormal{op}}(x)R_T
    \ee
    holds for all \(x \in R^{\textnormal{quasi}}_\kappa\), where \(\Delta_T^{\textnormal{op}} = \beta_{\textnormal{h}}\circ\Delta_T\) is defined similarly to \(\Delta^{\textnormal{op}}_{\cG/\Gamma}\) in Eq.\ \eqref{eq:groupoid_opposite_coproduct}.
    
    Since \(\Delta_T\) is not coassociative, \(R_T\) should satisfy a version of the quasi-Yang-Baxter equation instead of the usual Yang-Baxter equation. This equation is most transparently formulated in terms of the braiding 
    \be
        \check{R}_T \coloneqq \beta_{\textnormal{h}} R_T
    \ee
    which commutes with \(\Delta_T\). 
    Namely, this tensor satisfies
    \be\label{eq:quasi_YBE}
        \check{R}_T^{(12)}\left(\Phi^{-1}\check{R}_T^{(23)}\Phi\right)\check{R}_T^{(12)} = \left(\Phi^{-1}\check{R}_T^{(23)}\Phi\right)\check{R}_T^{(12)}\left(\Phi^{-1}\check{R}_T^{(23)}\Phi\right),
    \ee
    which is the quasi-Yang-Baxter equation in its braid form. 
    Indeed, writing \(\check{R}_{\cG/\Gamma} = \beta_{\textnormal{h}} \circ R_{\cG/\Gamma}\) for the untwisted braiding and using that \(\check{R}_{\cG/\Gamma}\) commutes with the untwisted coproduct, we obtain
    \be
        &\check{R}_T^{(12)} = T^{(3),\textnormal{left}}\check{R}_{\cG/\Gamma}^{(12)}(T^{(3),\textnormal{left}})^{-1},
        \\&\check{R}_T^{(23)} = T^{(3),\textnormal{right}}\check{R}^{(23)}_{\cG/\Gamma}(T^{(3),\textnormal{right}})^{-1},
    \ee
    so that, by \(\Phi = T^{(3),\textnormal{right}}(T^{(3),\textnormal{left}})^{-1}\), the equation \eqref{eq:quasi_YBE} is the conjugate by \(T^{(3),\textnormal{left}}\) of the braid relation 
    \be
        \check{R}^{(12)}_{\cG/\Gamma}\check{R}^{(23)}_{\cG/\Gamma}\check{R}^{(12)}_{\cG/\Gamma} = \check{R}^{(23)}_{\cG/\Gamma}\check{R}^{(12)}_{\cG/\Gamma}\check{R}^{(23)}_{\cG/\Gamma}
    \ee
    or, equivalently, the Yang-Baxter equation of \(R_{\cG/\Gamma}\). 

    It would be possible to rewrite \eqref{eq:quasi_YBE} into the usual quasi-Yang-Baxter form; however, one has to be a bit careful since the braiding \(\beta^{(13)}_{\textnormal{h}}\) also acts by regrading on the middle tensor factor, so this expression becomes less useful. Indeed, we can think of this as mixing the quasi- and dynamical Yang-Baxter equation properties, and both are easier to deal with in the braid form.

    Let us make \(\check{R}_T\) explicit on \(W \otimes_{\cG} W\). There, \(\check{R} = \kappa^{1/2} + \kappa^{-1/2}e_\kappa\), and since \(\Theta e_\kappa \Theta^{-1} = e_{\kappa^{-1}}\) we obtain
    \be\label{eq:R_T_and_H_kappa}
        \check{R}_T = \kappa^{1/2} - \kappa^{-1/2} \mathcal{H}^{(2)}_{\kappa}.
    \ee
    Hence, the two-site Hamiltonian \(\mathcal{H}^{(2)}_{\kappa}\) is, up to normalization, the braiding of \(R^{\textnormal{quasi}}_\kappa\) in the same way as \(e_\kappa\) is the braiding of \(U_\kappa(\fsl)\). 
    In particular, \(\check{R}_T\) satisfies the Hecke relation 
    \be
        (\check{R}_T - \kappa^{1/2})(\check{R}_T + \kappa^{-3/2}) = 0.
    \ee
    On \(W^{\otimes_{\cG} 3}\) the operators \(\check{R}_T^{(12)}\) and \(\check{R}_T^{(23)}\), which by \eqref{eq:R_T_and_H_kappa} encode the two summands of \(\mathcal{H}^{(3)}_{\kappa}\), do not satisfy the braid relation at either source. Using \eqref{eq:quasi_YBE}, the braid relation is restored after conjugating one of them with the coassociator, which by \eqref{eq:coassociator_and_Theta} is non-trivial exactly on those tensors whose first factor is an \(X\).

    \paragraph{The coassociator twisted XXZ spin chain.}
    We now come to the application of \(R_\kappa^{\textnormal{quasi}}\) to the spin chain. The idea is to compare \(\mathcal{H}^{(L)}_\kappa\) with a Hamiltonian which is, by construction, invariant under the right ordered coproduct of \(R_\kappa^{\textnormal{quasi}}\) and whose spectrum is known.

    Let us consider the groupoidification of the XXZ spin chain (see Section \ref{sec:XXZ})
    \be
        \mathcal{H}^{(L)}_{\textnormal{XXZ},\cG} \coloneqq -\sum_{j = 1}^{L-1} \left(\id^{\otimes_{\cG^2,\textnormal{h}} (j-1)} \otimes_{\cG^2,\textnormal{h}}
        e_{\kappa,\cG} \otimes_{\cG^2,\textnormal{h}} \id^{\otimes_{\cG^2,\textnormal{h}} (L-j-1)}\right),
    \ee
    where \(e_{\kappa,\cG}\) acts on \(W \otimes_{\cG} W\) as \(e_\kappa\) at both sources. This Hamiltonian is invariant under \(U_{\kappa}(\fg)_{\cG/\Gamma}\).

    Consider the twisted Hamiltonian
    \be
        \mathcal{H}_{T}^{(L)} \coloneqq T^{(L),\textnormal{right}}\mathcal{H}^{(L)}_{\textnormal{XXZ},\cG}(T^{(L),\textnormal{right}})^{-1}.
    \ee
    Then, by construction, this is invariant under the right-ordered coproduct of \(R_\kappa^{\textnormal{quasi}}\), since
    \be
        [\mathcal{H}_T^{(L)},\Delta_T^{(L),\textnormal{right}}(x)] = T^{(L),\textnormal{right}}[\mathcal{H}_{\textnormal{XXZ},\cG}^{(L)},\Delta^{(L)}_{\cG/\Gamma}(x)] (T^{(L),\textnormal{right}})^{-1} = 0
    \ee
    holds for all \(x \in R_\kappa^{\textnormal{quasi}}\). Furthermore, since \(\mathcal{H}_T^{(L)}\) is obtained by conjugation from \(\mathcal{H}^{(L)}_{\textnormal{XXZ},\cG}\), these two Hamiltonians are isospectral. Therefore, all usual representation theoretic tools apply, since by the last paragraph of Section \ref{sec:construction}, the decomposition into simple objects for \(U_\kappa(\fg)_{\cG/\Gamma}\) can essentially be reduced to \(U_\kappa(\fg)\) where it is known.

    Note that on tensors of source \(1\) we have \(T^{(L),\textnormal{left}} = 1\) and therefore
    \be
        \mathcal{H}_{T}^{(L)} = \Phi^{(L)}\mathcal{H}^{(L)}_{\textnormal{XXZ},\cG}\Phi^{(L),-1}
    \ee
    holds at source 1. On tensors of source \(2\), the conjugate of \(\mathcal{H}^{(L)}_{\textnormal{XXZ},\cG}\) by \(T^{(L),\textnormal{left}}\) is the XXZ Hamiltonian with \(\kappa\) replaced by \(\kappa^{-1}\), and \(\mathcal{H}_T^{(L)}\) is the conjugate of the latter by \(\Phi^{(L)}\). This is consistent with the symmetry of \(R_\kappa^{\textnormal{quasi}}\) at source 1 and 2 obtained by applying \(\gamma\) and the bar-involution.

    The main advantage of this conjugated Hamiltonian is that it is closer to \(\mathcal{H}_{\kappa}^{(L)}\). Indeed, we hope that it will be feasible to calculate the spectrum of \(\mathcal{H}_{\kappa}^{(L)}\) through perturbation theory from the one of \(\mathcal{H}_{T}^{(L)}\). This is reasonable since, as we will show below, we have 
    \be\label{eq:H_kappa_decomposition}
        \mathcal{H}_{\kappa}^{(L)} = \mathcal{H}_{T}^{(L)} + D^{(L)},
    \ee
    where \(D^{(L)}\) is nilpotent for all \(L\). 
    
    \paragraph{Explicit formula for \(D^{(L)}\).}
    We will now discuss the properties of \(D^{(L)} = \mathcal{H}_{\kappa}^{(L)}-\mathcal{H}_{T}^{(L)}\) in more detail. Our main goal thereby is to understand why this operator is in fact nilpotent. To this end, we first deduce a recursive formula for \(D^{(L)}\). 
    Before we start let us note one technicality. In the following, we will use both \(\otimes_\cG\) and \(\hot\)-tensor products between operators on \(\cG\)-graded vector spaces. The former works between graded tensor products, while the latter has to be used between operators that change the grade. In particular, between graded operators, both symbols can be used interchangeably.

    Let us start with
    \be
        &\mathcal{H}^{(L)}_{\kappa} = -e_{\kappa^s} \otimes_\cG \id^{\otimes_\cG (L-2)} + \id \otimes_\cG \mathcal{H}^{(L-1)}_{\kappa}, &&&&\mathcal{H}^{(L)}_{\textnormal{XXZ},\cG} = -e_{\kappa,\cG} \otimes_\cG \id^{\otimes_\cG (L-2)} + \id \otimes_\cG \mathcal{H}^{(L-1)}_{\textnormal{XXZ},\cG}.
    \ee
    The product formula for \(T^{(L),\textnormal{right}}\) gives
    \be\label{eq:T_split}
        T^{(L),\textnormal{right}} = \left(\id \hot T^{(L-1),\textnormal{right}}\right)(\id \hot \Delta^{(L-1)})(T).
    \ee
    The second factor commutes with \(\id \otimes_\cG \mathcal{H}^{(L-1)}_{\textnormal{XXZ},\cG}\), since the XXZ Hamiltonian is invariant under the untwisted coproduct. Hence, 
    \be
        \mathcal{H}^{(L)}_{T} = -T^{(L),\textnormal{right}}(e_{\kappa,\cG} \hot \id^{\otimes_\cG (L-2)})(T^{(L),\textnormal{right}})^{-1} + \id \hot \mathcal{H}^{(L-1)}_{T},
    \ee
    and therefore the following convenient recursive formula
    \be\label{eq:D_recursion_formula}
        D^{(L)} &= \left(-e_{\kappa^s} \otimes_\cG \id^{\otimes_\cG (L-2)} + T^{(L),\textnormal{right}}(e \otimes_\cG \id^{\otimes_\cG (L-2)})(T^{(L),\textnormal{right}})^{-1}\right) + \id \otimes_\cG D^{(L-1)}
        \\&\eqqcolon \delta^{(L)} + \id \otimes_\cG D^{(L-1)}
    \ee
    holds. Inductively, we obtain  
    \be\label{eq:D_formula}
        D^{(L)} &= \sum_{k = 0}^{L-3} \id^{\hot k} \hot \delta^{(L-k)}. 
    \ee
    In the remainder of this section, we will derive an explicit formula for \(\delta^{(L)}\).
    
   Consider \(M \coloneqq W^{\otimes_{\cG} (L-2)}\) as a representation of \(R_\kappa^{\textnormal{quasi}}\) via the right-ordered coproduct, so that \(W^{\otimes_{\cG} L} = W \otimes_{\cG} W \otimes_{\cG} M\). Applying \eqref{eq:T_split} twice and using 
   \be
    \Phi = T^{(23)}(\id \hot \Delta)(T) (T^{(12)}(\Delta \hot \id)(T))^{-1}
   \ee
   we obtain
    \be
        &T^{(L),\textnormal{right}} =  \left(\id \hot T^{(L-1),\textnormal{right}}\right)(\id \hot \Delta^{(L-1)})(T)
        \\&=\left(\id \hot (\id \hot T^{(L-2),\textnormal{right}})(\id \hot \Delta^{(L-2)})(T)\right)(\id^{\hot 2} \hot \Delta^{(L-2)})((\id \hot \Delta)(T))
        \\&=\left(\id^{\hot 2}\hot T^{(L-2),\textnormal{right}}\right)(\id^{\hot 2} \hot \Delta^{(L-2)})(T^{(23)}(\id \hot \Delta)(T))
        \\&=\left(\id^{\hot 2} \hot T^{(L-2),\textnormal{right}}\right)(\id^{\hot 2} \hot \Delta^{(L-2)})\big(\Phi T^{(12)}(\Delta \hot \id)(T)\big).
    \ee
    Conjugating \(e \otimes_\cG \id^{\otimes_\cG (L-2)}\) with this expression and using the facts that:
    \begin{itemize}
        \item The image of \((\Delta \hot \id)(T)\) commutes with \(e_{\kappa,\cG} \otimes_\cG \id^{\otimes_\cG (L-2)}\), since \(e\) is invariant under the untwisted coproduct;

        \item Conjugation by \(T \otimes 1\) turns \(e \otimes \id\) into \(e_{\kappa^s} \otimes_\cG \id^{\otimes_\cG (L-2)}\);

        \item The operator \(e_{\kappa^s} \otimes_\cG \id^{\otimes_\cG (L-2)}\) commutes with \(\id^{\hot 2} \hot T^{(L-2),\textnormal{right}}\), because it does not change the source of the last \((L-2)\) tensor factors;
    \end{itemize}
    we are left with
    \be\label{eq:first_term_Phi}
        T^{(L),\textnormal{right}}(e_{\kappa,\cG} \otimes_\cG \id^{\otimes_\cG (L-2)})(T^{(L),\textnormal{right}})^{-1} = \Phi_{W \otimes_{\cG} W \otimes_{\cG} M} (e_{\kappa^s} \otimes_\cG \id^{\otimes_\cG (L-2)}) \Phi^{-1}_{W \otimes_{\cG} W \otimes_{\cG} M},
    \ee
    since 
    \be
        &(\id^{\hot 2} \hot T^{(L-2),\textnormal{right}})(\id^{\hot 2} \hot \Delta^{(L-2)})(\Phi)(\id^{\hot 2} \hot T^{(L-2),\textnormal{right}})^{-1}
        \\&= (\id^{\hot 2} \hot \Delta_T^{(L-2),\textnormal{right}})(\Phi)
    \ee
    is precisely the action of \(\Phi\) on \(W \otimes_{\cG} W \otimes_{\cG} M\), since we act on \(M\) with the right-ordered coproduct.
    
    By \eqref{eq:coassociator_and_Theta}, we have 
    \be\label{eq:Phi_W}
        \Phi_{W \otimes_{\cG} W \otimes_{\cG} M} &= (1_{(11)} + 1_{(22)}) \otimes_\cG 1 \otimes_\cG 1 + 1_{(12)} \otimes_{\cG} \Theta_{W \otimes_\cG M} + 1_{(21)} \otimes_\cG \Theta_{W \otimes_\cG M}^{-1}
        \\&= 1 + (\kappa - \kappa^{-1})(1_{(12)} \otimes_{\cG} (E_W \hot \gamma_M F_M) - 1_{(21)} \otimes_\cG (E_W \hot \gamma_M F_M))
        \\&\eqqcolon 1 + N 
    \ee
    where \(\Theta_{W \otimes_\cG M}\) denotes the action of \(\Theta_{\cG/\Gamma}\) on \(W \otimes_{\cG} M\) and we used that \(E^2 = 0\) holds on \(W\).
    
    It is easy to see that \((e_{\kappa^s} \otimes_{\cG} \id^{\otimes_\cG (L-2)})N = 0\), since the image of \(N\) in the first two tensor factors is always of the form \(XX\).
    Consequently, 
    \be\label{eq:Dprime}
        \delta^{(L)} &= -e_{\kappa^s} \otimes_{\cG} \id^{\otimes_\cG (L-2)} + \Phi_{W \otimes_{\cG} W \otimes_{\cG} M} (e_{\kappa^s} \otimes_\cG \id^{\otimes_\cG (L-2)}) \Phi^{-1}_{W \otimes_{\cG} W \otimes_{\cG} M} 
        \\& = 
        N(e_{\kappa^s} \otimes_{\cG} \id^{\otimes_\cG (L-2)})
        \\& = (\kappa - \kappa^{-1})(E_{(11)} \hot \gamma_{(12)} - \kappa 1_{(12)} \hot E_{(22)}) \hot \gamma_MF_M 
        \\&- (\kappa - \kappa^{-1})(E_{(22)} \hot \gamma_{(21)} - \kappa^{-1} 1_{(21)} \hot E_{(11)}) \hot \gamma_M F_M.
    \ee
    
    \paragraph{Nilpotency of \(D^{(L)}\).}\label{sec:nilpotency}
    Let us use the recursive formula \eqref{eq:D_recursion_formula} to prove that \(D^{(L)}\) is nilpotent by induction. 
    In particular, the base case is satisfied since \(D^{(2)} = 0\).
    
    Let us first notice that 
    \be
        &\delta^{(L)}\left(W^{\otimes_\cG L}\right) \subseteq \mathfrak{X}\otimes_\cG \mathfrak{X} \otimes_\cG W^{\otimes_{\cG} (L-2)},
        \\&\delta^{(L)}\left(\mathfrak{X}\otimes_\cG \mathfrak{X} \otimes_\cG W^{\otimes_{\cG} (L-2)}\right) = \{0\}
    \ee
    holds, where \(\mathfrak{X} \coloneqq  \C X_1 \oplus \C {X}_2\). 
    
    Therefore, \be\label{eq:D_first_tensor_factor}
        D^{(L)}(vw) \in v D^{(L-1)}(w) + \mathfrak{X} \otimes_{\cG} \mathfrak{X} \otimes_\cG W^{\otimes_\cG (L-2)}
    \ee
    for any \(v \in W, w \in W^{\otimes_\cG (L-1)}\).
    In particular, 
    \be
        D^{(L)}(\mathfrak{X} \otimes_\cG W^{\otimes_\cG (L-1)}) \subseteq \mathfrak{X} \otimes_\cG W^{\otimes_\cG (L-1)}.
    \ee
    Consequently, we also have 
    \be\label{eq:D_on_XX}
        D^{(L)}(XX' w') = XD^{(L-1)}(X'w') \in \mathfrak{X} \otimes_\cG \mathfrak{X} \otimes_\cG W^{\otimes_{\cG}(L-2)}
    \ee
    for all \(X, X' \in \mathfrak{X}\) and \(w' \in W^{\otimes_\cG (L-2)}\). 
    Combined, we see that 
    \be
        &D^{(L),n}(vw) \in v D^{(L-1),n}(w) + \mathfrak{X} \otimes_\cG \mathfrak{X} \otimes_\cG W^{\otimes_\cG (L-2)},
        \\& D^{(L),n}(XX^\prime w^\prime) = XD^{(L-1),n}(X^\prime w^\prime) \in \mathfrak{X} \otimes_\cG \mathfrak{X} \otimes_\cG W^{\otimes_\cG (L-2)}
    \ee
    hold for all \(n \in \mathbb{N}\). 

    By the induction hypothesis, there is an \(m > 0\) such that \(D^{(L-1),m} = 0\). Therefore, 
    \be
        D^{(L),2m}(W^{\otimes_\cG L}) &\subseteq D^{(L),m}(W \otimes_\cG D^{(L-1),m}(W^{\otimes_\cG (L-1)}) + \mathfrak{X} \otimes_\cG \mathfrak{X} \otimes_\cG W^{\otimes_\cG (L-2)})
        \\& = D^{(L),m}(\mathfrak{X} \otimes_\cG \mathfrak{X} \otimes_\cG W^{\otimes_\cG (L-2)}) 
        \\&\subseteq \mathfrak{X} \otimes_\cG D^{(L-1),m}(\mathfrak{X} \otimes_\cG W^{\otimes_\cG (L-2)}) = \{0\}.
    \ee
    We conclude that \(D^{(L),2m} = 0\).

    \paragraph{Explicit calculation of \(D^{(3)}\).}
    \showintoc
    Let us illustrate the nilpotency of \(D^{(L)}\) explicitly for \(L = 3\). We focus on the source 1 calculations, where in the following \(e\) is simply understood as \(e_{\kappa}\) acting only on source 1 elements and \(\overline{e}\) is \(e_{\kappa^{-1}}\) acting only on source 2 elements. In this case, we have that 
    \be
        \mathcal{H}_{\kappa,1}^{(3)} = -(e \otimes_\cG 1 + 1_{(11)} \otimes_\cG e + 1_{(12)} \otimes_\cG \bar{e}),
    \ee
    since the second and third tensor factors have source \(1\) if the first tensor factor is a \(Z\) and source \(2\) if it is an \(X\). On the other hand, using \eqref{eq:coassociator_and_Theta} and \(\Theta e \Theta^{-1} = \bar{e}\), 
    \be
        \mathcal{H}_{T,1}^{(3)} &= -(1_{(11)} \otimes_\cG 1 \otimes_\cG 1 + 1_{(12)} \otimes_\cG \Theta)(e \otimes_\cG 1 + 1 \otimes_\cG e)(1_{(11)} \otimes_\cG 1 \otimes_\cG 1 + 1_{(12)} \otimes_\cG \Theta)^{-1}
        \\&= -(e \otimes_\cG 1 + 1_{(11)} \otimes_\cG e + 1_{(12)} \otimes_\cG \bar{e}) - D^{(3)}_1.
    \ee
    Therefore, 
    \be
        D^{(3)}_1 = -e \otimes_\cG 1 &+ (1_{(11)} \otimes_\cG 1 \otimes_\cG 1 + 1_{(12)} \otimes_\cG \Theta)(e \otimes_\cG 1)(1_{(11)} \otimes_\cG 1 \otimes_\cG 1 + 1_{(12)} \otimes_\cG \Theta)^{-1}.
    \ee

We have that 
\be
    e \otimes 1 = -\begin{pmatrix}
    0 & 0 & 0 & 0 & 0 & 0 & 0 & 0 \\
    0 & \kappa & -1 & 0 & 0 & 0 & 0 & 0 \\
    0 & -1 & \kappa^{-1} & 0 & 0 & 0 & 0 & 0 \\
    0 & 0 & 0 & 0 & 0 & 0 & 0 & 0 \\
    0 & 0 & 0 & 0 & 0 & 0 & 0 & 0 \\
    0 & 0 & 0 & 0 & 0 & \kappa & -1 & 0 \\
    0 & 0 & 0 & 0 & 0 & -1 & \kappa^{-1} & 0 \\
    0 & 0 & 0 & 0 & 0 & 0 & 0 & 0
\end{pmatrix}
\ee
in the basis \((XXX,XZX,ZXX,ZZX,XXZ,XZZ,ZXZ,ZZZ)\), where we suppressed the indices, which are determined by the source \(1\),
and 
\be
    1_{(11)} \otimes (1 \otimes 1) + 1_{(12)} \otimes \Theta = \begin{pmatrix}
    1 & 0 & 0 & 0 & 0 & 0 & 0 & 0 \\
    0 & 1 & 0 & 0 & 0 & 0 & 0 & 0 \\
    0 & 0 & 1 & 0 & 0 & 0 & 0 & 0 \\
    0 & 0 & 0 & 1 & 0 & 0 & 0 & 0 \\
    0 & \kappa-\kappa^{-1} & 0 & 0 & 1 & 0 & 0 & 0 \\
    0 & 0 & 0 & 0 & 0 & 1 & 0 & 0 \\
    0 & 0 & 0 & 0 & 0 & 0 & 1 & 0 \\
    0 & 0 & 0 & 0 & 0 & 0 & 0 & 1
\end{pmatrix},
\ee
since \(\Theta\) maps \(X_1Z_2X_2\) to \(X_1Z_2X_2 + (\kappa - \kappa^{-1})X_1X_2Z_1\) and fixes all other basis vectors starting with \(X_1\). With these expressions, one can calculate 
\be
    D^{(3)}_1 = \begin{pmatrix}
    0 & 0 & 0 & 0 & 0 & 0 & 0 & 0 \\
    0 & 0 & 0 & 0 & 0 & 0 & 0 & 0 \\
    0 & 0 & 0 & 0 & 0 & 0 & 0 & 0 \\
    0 & 0 & 0 & 0 & 0 & 0 & 0 & 0 \\
    0 & 1-\kappa^2 & \kappa-\kappa^{-1} & 0 & 0 & 0 & 0 & 0 \\
    0 & 0 & 0 & 0 & 0 & 0 & 0 & 0 \\
    0 & 0 & 0 & 0 & 0 & 0 & 0 & 0 \\
    0 & 0 & 0 & 0 & 0 & 0 & 0 & 0
\end{pmatrix},
\ee
i.e.\ \(D^{(3)}_1\) maps \(X_1Z_2X_2 \mapsto (1-\kappa^2)X_1X_2Z_1\) and \(Z_1X_1X_2 \mapsto (\kappa - \kappa^{-1})X_1X_2Z_1\) and annihilates all other basis vectors, so \(D^{(3),2}_1 = 0\).

\section*{Acknowledgements}

We are very grateful to J.\ Ani\'{c}, G.\ Arutyunov, G.\ Felder, S.\ Lentner, I.\ Runkel, C.\ Schweigert, and K.\ Zoubos for insightful discussions. We also thank J.\ Ani\'{c} and G.\ Felder for sharing a copy of their paper \cite{Anic2026May} before publication. 
ALR and EP are supported
by ERC-2021-CoG - BrokenSymmetries 101044226. They as well as RA and PR have benefited from the SFB 1624 – “Higher structures, moduli spaces and integrability” – 506632645, as well as the German
Research Foundation DFG under Germany’s Excellence Strategy – EXC 2121 Quantum
Universe – 390833306. PR was funded by the Deutsche Forschungsgemeinschaft (DFG, German Research Foundation) – 460391856.

We used Claude (Anthropic) for proof-reading the text and checking references. The authors take full responsibility for the content of this paper.

\bibliographystyle{amsalpha}
\bibliography{literatur}

@article{minahan_zarembo,
  author = {Minahan, J. A. and Zarembo, K.},
  title = {The {B}ethe ansatz for {$\mathcal{N}=4$} super {Y}ang-{M}ills},
  journal = {JHEP},
  volume = {03},
  year = {2003},
  pages = {013},
  eprint = {hep-th/0212208},
  archivePrefix = {arXiv}
}

@article{beisert_review,
  author = {Beisert, N. and others},
  title = {Review of {AdS/CFT} Integrability: An Overview},
  journal = {Lett. Math. Phys.},
  volume = {99},
  year = {2012},
  pages = {3--32},
  eprint = {1012.3982},
  archivePrefix = {arXiv}
}

@article{kachru_silverstein,
  author = {Kachru, S. and Silverstein, E.},
  title = {4-{D} conformal theories and strings on orbifolds},
  journal = {Phys. Rev. Lett.},
  volume = {80},
  year = {1998},
  pages = {4855--4858},
  eprint = {hep-th/9802183},
  archivePrefix = {arXiv}
}

@article{lawrence_nekrasov_vafa,
  author = {Lawrence, A. E. and Nekrasov, N. and Vafa, C.},
  title = {On conformal field theories in four dimensions},
  journal = {Nucl. Phys. B},
  volume = {533},
  year = {1998},
  pages = {199--209},
  eprint = {hep-th/9803015},
  archivePrefix = {arXiv}
}

@article{beisert_roiban_orbifold,
  author = {Beisert, N. and Roiban, R.},
  title = {The {B}ethe ansatz for {$\mathbb{Z}_S$} orbifolds of {$\mathcal{N}=4$} super {Y}ang-{M}ills theory},
  journal = {JHEP},
  volume = {11},
  year = {2005},
  pages = {037},
  eprint = {hep-th/0510209},
  archivePrefix = {arXiv}
}

@article{gadde_pomoni_rastelli_veneziano,
    author  = {Gadde, A. and Pomoni, E. and Rastelli, L.},
    title   = {{The Veneziano limit of $\mathcal{N}=2$ superconformal QCD: towards the string dual of $\mathcal{N}=2$ $SU(N_c)$ SYM with $N_f=2N_c$}},
    note = {arXiv:0912.4918},
    year    = {2009},
    eprint  = {0912.4918}
}

@article{gadde_pomoni_rastelli_spin,
  author = {Gadde, A. and Pomoni, E. and Rastelli, L.},
  title = {Spin chains in {$\mathcal{N}=2$} superconformal theories: from the {$\mathbb{Z}_2$} quiver to superconformal {QCD}},
  journal = {JHEP},
  volume = {06},
  year = {2012},
  pages = {107},
  eprint = {1006.0015},
  archivePrefix = {arXiv}
}

@article{liendo_pomoni_rastelli,
  author = {Liendo, P. and Pomoni, E. and Rastelli, L.},
  title = {{The complete one-loop dilation operator of {$\mathcal{N}=2$} superconformal {QCD}}},
  journal = {JHEP},
  volume = {07},
  year = {2012},
  pages = {003},
  eprint = {1105.3972},
  archivePrefix = {arXiv}
}

@article{pomoni_review,
  author = {Pomoni, E.},
  title = {4{D} {$\mathcal{N}=2$} {SCFT}s and spin chains},
  journal = {J. Phys. A},
  volume = {53},
  year = {2020},
  pages = {283005},
  eprint = {1912.00870},
  archivePrefix = {arXiv}
}

@article{pomoni_rabe_zoubos,
  author = {Pomoni, E. and Rabe, R. and Zoubos, K.},
  title = {Dynamical spin chains in 4{D} {$\mathcal{N}=2$} {SCFT}s},
  journal = {JHEP},
  volume = {08},
  year = {2021},
  pages = {127},
  eprint = {2106.08449},
  archivePrefix = {arXiv}
}

@article{bozkurt_nieto_pomoni_I,
  author = {Bozkurt, D. N. and Nieto Garc{\'\i}a, J. M. and Pomoni, E.},
  title = {Long-range to the rescue of {Y}ang-{B}axter},
  journal = {Nucl. Phys. B},
  volume = {1030},
  year = {2026},
  pages = {117598},
  eprint = {2408.03365},
  archivePrefix = {arXiv}
}

@article{bozkurt_nieto_kong_pomoni_II,
    author = {Bozkurt, D. N. and Nieto Garc{\'\i}a, J. M. and Kong, Z. and Pomoni, E.},
    title = {Long-range to the rescue of {Y}ang-{B}axter {II}},
    journal= {Nucl. Phys. B},
    volume = {1031},
    year = {2026},
    pages = {117659},
    eprint = {2507.08934},
    archivePrefix = {arXiv},
    primaryClass = {hep-th}
 }

@article{bath_zoubos,
  author = {Bath, J. and Zoubos, K.},
  title = {Spin chains for {ADE} quiver theories},
  journal = {SciPost Phys.},
  volume = {21},
  year = {2026},
  pages = {091},
  eprint = {2602.22065},
  archivePrefix = {arXiv}
}

@article{klabbers_pomoni_retore_ryan_zoubos,
  author  = {Klabbers, R. and Pomoni, E. and Retore, A. L. and Ryan, P. and Zoubos, K.},
  title   = {{Dynamical Temperley-Lieb algebras from Quiver CFTs}},
  note = {arXiv:2611.26285},
  year    = {2026},
  eprint  = {2611.26285}
}

@article{temperley_lieb,
  author = {Temperley, H. N. V. and Lieb, E. H.},
  title = {Relations between the `percolation' and `colouring' problem and other graph-theoretical problems associated with regular planar lattices: some exact results for the `percolation' problem},
  journal = {Proc. Roy. Soc. Lond. A},
  volume = {322},
  year = {1971},
  pages = {251--280}
}

@article{pasquier_saleur,
  author = {Pasquier, V. and Saleur, H.},
  title = {Common structures between finite systems and conformal field theories through quantum groups},
  journal = {Nucl. Phys. B},
  volume = {330},
  year = {1990},
  pages = {523--556}
}

@incollection{felder_elliptic,
  author = {Felder, G.},
  title = {Elliptic quantum groups},
  booktitle = {XIth International Congress of Mathematical Physics (Paris, 1994)},
  publisher = {Int. Press, Cambridge, MA},
  year = {1995},
  pages = {211--218},
  eprint = {hep-th/9412207},
  archivePrefix = {arXiv}
}

@article{felder_ren,
  author = {Felder, G. and Ren, M.},
  title = {Quantum groups for restricted {SOS} models},
  journal = {SIGMA},
  volume = {17},
  year = {2021},
  pages = {005},
  eprint = {2010.01060},
  archivePrefix = {arXiv}
}

@article{bohm_nill_szlachanyi,
  author = {B{\"o}hm, G. and Nill, F. and Szlach{\'a}nyi, K.},
  title = {Weak {H}opf algebras. {I}. {I}ntegral theory and {$C^*$}-structure},
  journal = {J. Algebra},
  volume = {221},
  year = {1999},
  pages = {385--438},
  eprint = {math/9805116},
  archivePrefix = {arXiv}
}

@incollection{hayashi_face,
  author = {Hayashi, T.},
  title = {A brief introduction to face algebras},
  booktitle = {New trends in {H}opf algebra theory},
  series = {Contemp. Math.},
  volume = {267},
  publisher = {Amer. Math. Soc.},
  year = {2000},
  pages = {161--176}
}

@article{lu_hopf_algebroids,
  author = {Lu, J.-H.},
  title = {Hopf algebroids and quantum groupoids},
  journal = {Internat. J. Math.},
  volume = {7},
  year = {1996},
  pages = {47--70},
  eprint = {q-alg/9505024},
  archivePrefix = {arXiv}
}

@article{andruskiewitsch_natale_double,
  author = {Andruskiewitsch, N. and Natale, S.},
  title = {Double categories and quantum groupoids},
  journal = {Publ. Mat. Urug.},
  volume = {10},
  year = {2005},
  pages = {11--51},
  eprint = {math/0308228},
  archivePrefix = {arXiv}
}

@article{andruskiewitsch_natale_tensor,
  author = {Andruskiewitsch, N. and Natale, S.},
  title = {Tensor categories attached to double groupoids},
  journal = {Adv. Math.},
  volume = {200},
  year = {2006},
  pages = {539--583},
  eprint = {math/0408045},
  archivePrefix = {arXiv}
}

@article{drinfeld_quasi_hopf,
  author = {Drinfeld, V. G.},
  title = {Quasi-{H}opf algebras},
  journal = {Leningrad Math. J.},
  volume = {1},
  year = {1990},
  pages = {1419--1457}
}

@article{dlamini_zoubos_quasi_hopf,
  author = {Dlamini, H. and Zoubos, K.},
  title = {Marginal deformations and quasi-{H}opf algebras},
  journal = {J. Phys. A},
  volume = {52},
  year = {2019},
  pages = {375402},
  eprint = {1902.08166},
  archivePrefix = {arXiv}
}

@article{mansson_zoubos,
  author = {M{\aa}nsson, T. and Zoubos, K.},
  title = {Quantum symmetries and marginal deformations},
  journal = {JHEP},
  volume = {10},
  year = {2010},
  pages = {043},
  eprint = {0811.3755},
  archivePrefix = {arXiv}
}

@article{brown_groupoids,
  author = {Brown, R.},
  title = {From groups to groupoids: a brief survey},
  journal = {Bull. London Math. Soc.},
  volume = {19},
  year = {1987},
  pages = {113--134}
}

@article{weinstein_groupoids,
  author = {Weinstein, A.},
  title = {Groupoids: unifying internal and external symmetry},
  journal = {Notices Amer. Math. Soc.},
  volume = {43},
  year = {1996},
  pages = {744--752},
  eprint = {math/9602220},
  archivePrefix = {arXiv}
}

@book{lusztig_book,
  author = {Lusztig, G.},
  title = {Introduction to quantum groups},
  series = {Progress in Mathematics},
  volume = {110},
  publisher = {Birkh{\"a}user},
  address = {Boston},
  year = {1993}
}

@book{kassel_book,
  author = {Kassel, C.},
  title = {Quantum groups},
  series = {Graduate Texts in Mathematics},
  volume = {155},
  publisher = {Springer},
  address = {New York},
  year = {1995}
}

@book{chari_pressley,
	title="{A Guide to Quantum Groups}",
	author="Chari, V. and Pressley, A.",
	year="1995",
	publisher="Cambridge University Press"
}

@article{Galindo2024Sep,
	author  = {Galindo, C. and Lentner, S. and M{\"o}ller, S.},
	title   = {{Computing $G$-Crossed Extensions and Orbifolds of Vertex Operator Algebras}},
	note = {arXiv:2409.16357},
	year    = {2024},
	month   = sep,
	eprint  = {2409.16357},
	doi     = {10.48550/arXiv.2409.16357}
}

@article{Anic2026May,
	author  = {Ani{\'c}, J. and Felder, G.},
	title   = {{Restricted quantum groups as graded Hopf algebras}},
	note = {arXiv:2605.15909},
	year    = {2026},
	eprint  = {2605.15909},
	doi     = {10.48550/arXiv.2605.15909}
}

@article{bertle_pomoni_zhang_zoubos_hidden,
    author = "Bertle, H. and Pomoni, E. and Zhang, X. and Zoubos, K.",
    title = "{Hidden symmetries of 4D $ \mathcal{N} $ = 2 gauge theories}",
    journal = "JHEP",
    volume = "02",
    pages = "205",
    year = "2025"
}

@article{xu2001quantum,
  title="{Quantum groupoids}",
  author={Xu, P.},
  journal={Commun. Math. Phys.},
  volume={216},
  pages={539--581},
  year={2001},
  publisher={Springer}
}

@article{mantegazza_pomoni_skrzypek,
    author        = "Mantegazza, F. and Pomoni, E. and Skrzypek, T.",
    title         = "{Conformal manifolds of $\mathcal{N}=1$ orbifold theories - Part I: Marginal deformations and the one-loop spectrum}",
    note   = "arXiv:2611.25021",
    eprint        = "2611.25021",
    archivePrefix = "arXiv",
    year          = "2026",
    primaryClass  = "hep-th"
}

\end{document}